\documentclass[aps,prd,11pt,amsmath,amssymb,superscriptaddress,colorlinks=true,linkcolor=Blue,citecolor=teal,urlcolor=cyan,nofootinbib]{revtex4-2}
\usepackage{graphicx}
\usepackage{orcidlink}
\usepackage{setspace}
\usepackage{import}
\usepackage{wrapfig}
\usepackage{textcomp}
\usepackage{amsfonts}
\usepackage{calc}
\usepackage{mathrsfs}
\usepackage{wasysym}
\usepackage{array}
\usepackage{tensor}
\usepackage{color}
\usepackage{bm}
\usepackage{booktabs}
\usepackage[scr=boondoxo,scrscaled=1.05]{mathalfa}
\usepackage[dvipsnames]{xcolor}
\usepackage[normalem]{ulem}
\usepackage[utf8]{inputenc}
\usepackage{amsthm}
\usepackage{caption}
\usepackage{subcaption}
\usepackage{tabularx}
\usepackage{mathtools}
\usepackage{etoolbox}
\usepackage{upgreek}

\usepackage{amsmath}
\usepackage{amssymb}
\usepackage{mathtools}
\usepackage{xcolor}

\usepackage{hyperref}
\usepackage{cleveref}
\usepackage{natbib}
\usepackage{tensor}
\usepackage{siunitx}

\newcommand{\dd}{\text{d}}

\newcommand{\mth}{\text{\thorn}}
\newcommand{\mdh}{\text{\dh}}

\newcommand{\q}{q}								%

\newcommand{\rmin}{r_\mathrm{min}}
\newcommand{\rmax}{r_\mathrm{max}}

\newcommand{\rstar}{r_{*}}						%

\newcommand{\beq}{\begin{equation}}
\newcommand{\eeq}{\end{equation}}

\newcommand{\scB}{\mathcal{B}}
\newcommand{\scC}{\mathcal{C}}
\newcommand{\scD}{\mathcal{D}}
\newcommand{\scE}{\mathcal{E}}

\newcommand{\scL}{\mathcal{L}}

\newcommand{\scN}{\mathcal{N}}
\newcommand{\scO}{\mathcal{O}}

\newcommand{\scQ}{\mathcal{Q}}
\newcommand{\scR}{\mathcal{R}}
\newcommand{\scS}{\mathcal{S}}

\newcommand{\scY}{\mathcal{Y}}
\newcommand{\scZ}{\mathcal{Z}}

\newcommand{\scLz}{\mathcal{L}_z}

\newcommand{\hL}[0]{h^\text{L}}
\newcommand{\hOne}[0]{h^{(1)}}
\newcommand{\hTwo}[0]{h^{(2)}}

\newcommand{\hAAB}[0]{h^\text{AAB}}

\newcommand{\Hodge}[0]{{}^\star}

\newcommand{\gammall}{\gamma_{\ell;\ell m }^{a\omega}}

\begin{document}

\title{Gravitational self-force in Lorenz gauge on Kerr spacetime: \\ Precessing and eccentric bound orbits}

\author{Kevin Cunningham\,\orcidlink{0000-0002-1094-2267}}
\affiliation{School of Mathematical Sciences, University of Southampton, 
Southampton, United Kingdom}
\affiliation{School of Mathematics and Statistics, University College Dublin, Belfield, Dublin 4, Ireland.}

\author{Sam R.~Dolan\,\orcidlink{0000-0002-4672-6523}}
\affiliation{Consortium for Fundamental Physics, School of Mathematics and Statistics, University of Sheffield, Hicks Building, Hounsfield Road, Sheffield S3 7RH, United Kingdom.}

\author{Barry Wardell\,\orcidlink{0000-0001-6176-9006}}
\affiliation{School of Mathematics and Statistics, University College Dublin, Belfield, Dublin 4, Ireland.}

\date{\the\day~\ifcase\month\or January\or February\or March\or April\or May\or June\or July\or August\or September\or October\or November\or December\fi~\the\year}

\begin{abstract} 
We implement a newly-formulated metric reconstruction procedure to calculate, for the first time, the Lorenz-gauge metric perturbation generated by a compact body on a generic (eccentric, precessing) orbit in Kerr spacetime. We then calculate the gravitational self-force acting on the body, both in the time domain and across the phase-space torus, for three example orbits. The results are validated against (gauge-invariant) fluxes and redshift corrections in the literature. The successful implementation uses a novel improvement to the method of partial annihilators; a new procedure for handling the static modes and completion pieces using continuity conditions on the geodesic worldline; and careful handling of nearly-resonant modes and high-order mode sums. The calculated first-order metric perturbation is a suitable input for (anticipated) calculations of second-order self-force on generic orbits, necessary for post-adiabatic waveform modelling for LISA.
\end{abstract}

\maketitle

\section{Introduction}
Gravitational-wave astronomy became an observational science in 2015~\cite{LIGOScientific:2016aoc}, and it will enter a new epoch in the mid-2030s with the launch of the first space-based detectors. The Laser Interferometer Space Antenna (LISA)~\cite{LISA:2024hlh} (and the proposed TianQin/Taiji~\cite{Gong:2021gvw, Hu:2024vvu} and DECIGO~\cite{Kawamura:2020pcg} satellites) will escape the terrestrial constraint of seismic noise to probe gravitational waves at lower frequencies. In parallel, a third generation of ground-based detectors, namely the Einstein Telescope~\cite{ET:2025xjr} and Cosmic Explorer~\cite{Hall:2022dik}, will seek gravitational sources across cosmic history up to the early Universe. 

A key target for LISA is the detection of Extreme Mass Ratio Inspirals (EMRIs): unequal binary systems in which the primary is significantly more massive than the secondary, $M \gg \mu$. Typically, an EMRI forms in a galactic core when a stellar-mass compact object (e.g., $\mu \sim 10 - 10^4 M_{\odot}$) is scattered into tightly bound orbit of a super-massive black hole ($M \sim 10^{7} M_{\odot}$). These systems spend hundreds of orbital cycles emitting gravitational waves in the milli-Hertz range, exactly where LISA is most sensitive. Over  long observation windows, EMRIs are expected to build up significant signal-to-noise ratios (SNRs), making them sensitive probes of the `strong-field' structure of Kerr spacetime, and of black hole environments. In order to extract the full scientific value of these signals,the community needs extremely accurate waveform modelling, \textit{i.e.}, to within one radian of phase over the entire lifetime of the signal~\cite{Hinderer:2008dm,WavWG}. This challenge is made more difficult (and more interesting) by the expectation that orbits around a spinning black hole will remain significantly non-circular and non-planar all the way up until the capture of the secondary~\cite{LISA:2022yao}; and that EMRIs will pass through orbital resonances~\cite{Flanagan:2010cd, Lynch:2024ohd}.

A leading approach to modelling EMRIs -- and more recently, Intermediate Mass Ratio Inspirals (IMRIs)~\cite{vandeMeent:2020xgc} -- involves the application of black-hole perturbation theory via a multiscale expansion. At leading order in the mass ratio, $\epsilon = \mu/M$, the secondary follows a worldline on the background spacetime of the primary that is displaced from a geodesic by a so-called self-force, $F_\mu \propto \mathcal{O}(M \epsilon^2)$. A long-standing goal of the \emph{gravitational self-force programme}, initiated in the 1990s~\cite{Mino:1996nk, Quinn:1996am}, has been to calculate the first-order self-force for a secondary on a \emph{generic} (i.e.~non-circular and non-planar) geodesic bound to a Kerr black hole \emph{in Lorenz gauge} (see Refs.~\cite{vandeMeent:2016pee, vandeMeent:2017bcc} for pioneering results in a radiation gauge). In this paper we reach that Lorenz-gauge landmark and we lay the foundation for self-force calculations through \emph{second order} in the mass ratio for generic orbits. 

\begin{figure}
    \begin{center}
        \begin{subfigure}{.49\textwidth}
            \centering
            \includegraphics[width=\linewidth]{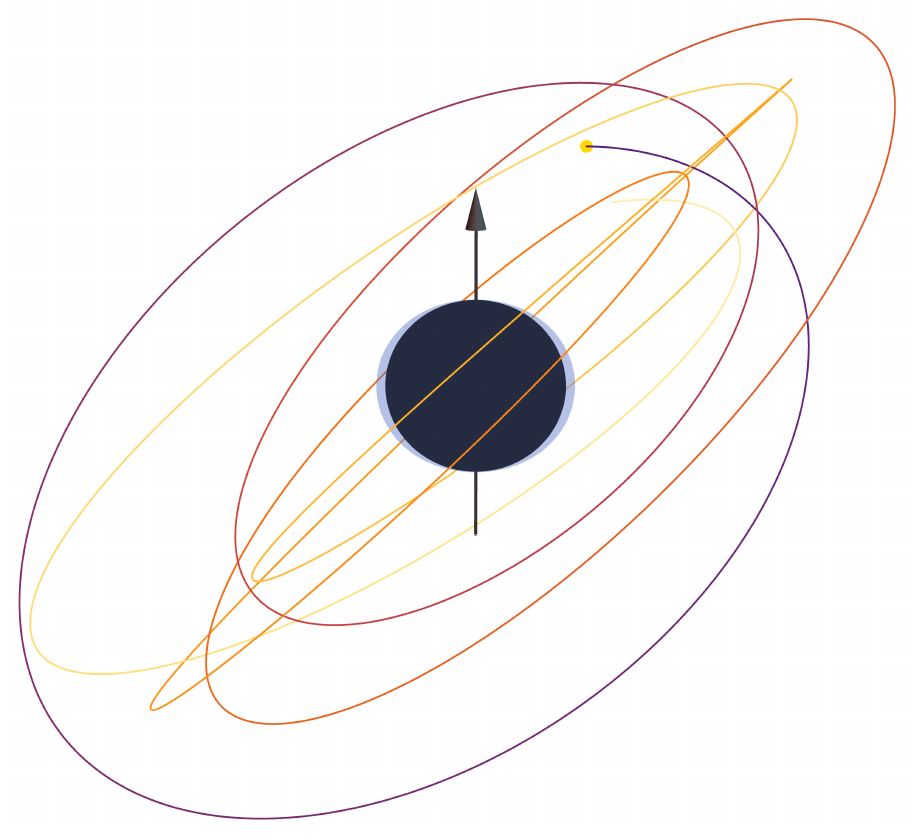}
            \label{fig:orbitA}
        \end{subfigure}%
        \begin{subfigure}{.49\textwidth}
            \centering
            \includegraphics[width=\linewidth]{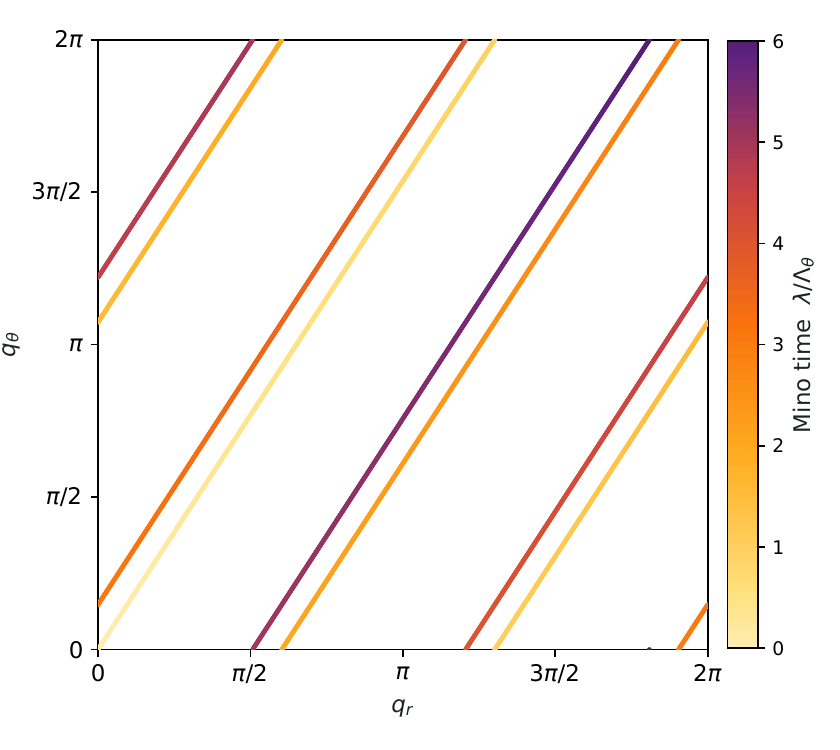}
            \label{fig:orbitB}
        \end{subfigure}    
    \end{center}
    \caption{\emph{Left:} An example of one of the generic geodesics considered in this paper. The orbital parameters are $a=0.6M$, $p=8M$, $e = 0.3$, $x=0.7$. The orientation of the central black hole is denoted by a grey arrow. The shaded region around the black hole represents the ergosphere. The secondary is depicted in yellow, and follows the trajectory, with early times depicted in pale yellow, and evolving to dark purple.
    \emph{Right:} The same geodesic mapped to a trajectory on the torus in angle variables $(q_r, q_\theta)$. 
    }
    \label{fig:orbit2}
\end{figure}

A generic geodesic is specified by a trio of parameters, such as its orbital parameters $(p, e, x)$ (see equations.~\eqref{eq:pe}--\eqref{eq:x}) or its fundamental frequencies $(\Omega_r, \Omega_\theta, \Omega_\phi)$. An $r-\theta$ resonance occurs when the ratio of frequencies $\Omega_r / \Omega_\phi$ passes through a (low-order) rational number. A bound geodesic can be mapped to action-angle variables, with the angles $(q_r, q_\theta)$ lying on a 2D torus \cite{Schmidt:2002qk}. A resonant geodesic maps on to a closed trajectory through phase space; otherwise, the trajectory explores the entire torus. The trajectory and the torus are illustrated in figure~\ref{fig:orbit2}. In our proof-of-principle calculation we compute the metric perturbation and the self-force on a small selection of generic geodesics,  not just for some range of times $(t_{\rm min}, t_{\rm max})$ (as in figures~\ref{fig:force_vs_time_.1}--\ref{fig:force_vs_time_.3}) but also across the entire torus (as in figures~\ref{fig:ForceTorus_.1}--\ref{fig:ForceTorus_.3}). As we shall show, the Lorenz-gauge metric reconstruction scheme in the frequency-domain of Refs.~\cite{Dolan:2021ijg, Dolan:2023enf, Wardell:2024yoi} (described below) is well-suited to this task.

In a %
small mass ratio expansion, one can write the metric as
\begin{equation}
    g^{\rm exact}_{\mu\nu} = g_{\mu\nu} + \epsilon\; h^{(1)}_{\mu\nu} +\epsilon^2\; h^{(2)}_{\mu\nu} + \scO(\epsilon^3),
\end{equation}
where $g_{\mu\nu}$ is the metric describing a vacuum black hole spacetime (the primary). Instead of solving the full non-linear Einstein field equation, $G_{\mu\nu}[g^{\rm exact}] = 8\pi  T_{\mu\nu}$, 
we may solve the linearised Einstein field equations on the background spacetime set by the primary. At leading order the linearised equations are
\begin{equation}
    \scE[h]_{\mu\nu} =-\frac{1}{2} \left[\square \hat{h}_{\mu\nu} + 2 \tensor{R}{^\alpha_\mu^\beta_\nu}\hat{h}_{\alpha\beta} + g_{\mu\nu}\nabla_\sigma Z^\sigma - 2\nabla_{(\mu} Z_{\nu)}\right]= 8\pi T_{\mu\nu} \,, \label{eq:LEE}
\end{equation}
where $Z_\alpha \equiv \nabla_\beta \tensor{\hat{h}}{^\beta_\alpha}$, the trace-reversed metric perturbation is $\hat{h}_{\mu\nu} \equiv h_{\mu\nu} - \frac{1}{2}g_{\mu\nu}h$ (omitting the $(1)$ label for brevity), and $\nabla_\mu$ denotes the covariant derivative on the background spacetime, so that $\square \equiv g^{\mu \nu} \nabla_\mu \nabla_\nu$. There is substantial \emph{gauge freedom} in equation~\eqref{eq:LEE}, because any metric perturbation derived from a gauge vector ($h_{\mu \nu}^{\rm{gauge}} = 2 \nabla_{(\mu} \xi_{\nu)}$) is automatically in the kernel of $\mathcal{E}$.

In order to model EMRI signals accurately enough to extract the most information from LISA's data stream, it is necessary to model inspirals through second-order in the mass ratio expansion. The second-order perturbation is sourced by quadratic combinations of the first order perturbation. Schematically, 
$
    \scE[\hTwo]_{\mu\nu} = \delta^{(2)}G[\hOne,\hOne]
$.
As a necessary first step in second-order modelling, we require an accurate solution for the first-order metric perturbation $h^{(1)}_{\mu \nu}$ everywhere in spacetime. In addition, $h^{(1)}_{\mu \nu}$ should be in a well-behaved \emph{gauge}, in which any divergences in $h_{\mu \nu}$ (e.g.~that due to the point-particle representation of the secondary) are well-characterised and can be easily regularised~\cite{Detweiler:2002mi} or subtracted analytically. 

Even after linearisation, solving the field equations on Kerr spacetime is a non-trivial problem. Whereas the Schwarzschild spacetime is spherically symmetric, the Kerr spacetime is only axially symmetric (though it also possesses so-called \emph{hidden symmetry}~\cite{Cariglia:2014ysa}). A consequence of this is that trying a naive separation of variables for the metric perturbation on the Kerr background leads to a coupled set of equations, with coupling between angular $(l,m)$ modes as well as coupling between components of the metric perturbation. This coupling limits the efficiency of any numerical implementation. That said, with a \emph{partial} separation of variables into $m$-modes only, the special case of circular orbits has been successfully treated (in the $(r,\theta)$ domain) with time-domain~\cite{Dolan:2011dx,Dolan:2012jg,Isoyama:2014mja} and (more accurate) frequency-domain~\cite{Osburn:2022bby,Vu:2026ypc,Nishimura:2026nvh,Cownden:2026msq} approaches.

In \emph{metric reconstruction} schemes, the metric perturbation is constructed from differential operators acting on (one or more) \emph{scalar} variables that satisfy decoupled and \emph{fully-separable} equations, thus reducing the problem to solving ODEs and summing over harmonic ($lm$) modes and ($nk$) frequency modes (at least for generic orbits). A foundation was laid by Teukolsky \cite{Teukolsky:1972my}, who showed that the (gauge-invariant) Weyl scalars of maximal spin-weight, $\psi_0$ and $\psi_4$, satisfy decoupled PDEs which then admit a full separation of variables. The CCK reconstruction scheme \cite{Cohen:1974cm, Chrzanowski:1975wv, Kegeles:1979an, Wald:1978vm} built upon this, by forming a (vacuum) metric perturbation from a Hertz potential, which in turn derives from a Weyl scalar (see e.g.~\cite{Pound:2021qin} for a review). The CCK scheme works well in vacuum ($T_{\mu \nu} = 0$), but issues arise in the presence of sources ($T_{\mu \nu} \neq 0$). For \emph{pointlike} sources, matching together CCK vacuum solutions leads to an extended string-like gauge singularity in the metric perturbation (either emanating from the particle to the horizon or infinity, or around the sphere at the particle radius $r_p$~\cite{Barack:2001ph,Ori:2002uv,Keidl:2010pm,Pound:2013faa}). 

Recent years have seen much activity on metric reconstruction schemes in the presence of sources ($T_{\mu \nu} \neq 0$), partially motivated by self-force applications, and there has been rapid progress in both theory and implementation~\cite{Green:2019nam,Loutrel:2020wbw,Ripley:2020xby,Toomani:2021jlo,Franchini:2023xhd,Bourg:2024vre, Hollands:2024iqp, Nasipak:2025tby, Li:2026rkf, Lam:2026qgz, Casals:2026man, Gray:2026kuk, Mei:2026oem}.  For example, the GHZ scheme~\cite{Green:2019nam, Toomani:2021jlo} builds on CCK reconstruction by introducing a `corrector tensor' that is governed by transport equations on null rays; so far, the GHZ method has been implemented for circular orbits on Schwarzschild spacetime~\cite{Bourg:2024vre}.

In this paper, we work with the \emph{Lorenz gauge}, defined by $Z_\mu = 0$. All existing self-force calculations at second-order~\cite{Pound:2019lzj, Wardell:2021fyy, Albertini:2022rfe} have been done with first-order metric perturbations initially prepared in the Lorenz gauge~\cite{Barack:2010tm,  Hopper:2012ty, Akcay:2013wfa}. The Lorenz gauge metric is regular except on the secondary's worldline; its components diverge in a symmetric fashion, in proportion to the reciprocal of the proper distance to the worldline. Lorenz-gauge perturbations are regularised using techniques that are now standard in the self-force community. The asymptotic behaviour of the Lorenz gauge in the far-field is also well understood, and this is important for second order calculations where the source is a non-compact quadratic combination of metric perturbations. The Lorenz gauge is also uniquely suited to the modelling of EMRI environments, since the condition $Z_\mu = 0$ reduces the order of certain equations describing the coupling between gravitational fields and environmental fields~\cite{Dyson:2025dlj,Li:2026foy}.

The calculation presented here builds on the method developed over three recent papers \cite{Dolan:2021ijg, Dolan:2023enf, Wardell:2024yoi} by two of the present authors together with Kavanagh (in \cite{Dolan:2021ijg, Dolan:2023enf, Wardell:2024yoi}) and Durkan (in \cite{Dolan:2023enf}). In the first paper \cite{Dolan:2021ijg}, it was shown how vacuum CCK perturbations may be transformed from radiation gauge to Lorenz gauge, and also how other vacuum Lorenz-gauge perturbations, including the trace piece, are derived from gauge vectors. In the second paper \cite{Dolan:2023enf}, it was shown that a full solution for the special case of a secondary on a circular orbit could be constructed by ``glueing'' Lorenz-gauge vacuum perturbations (and certain completion pieces) at the radius of the circular orbit. While this scheme works very well, it made use of `jump conditions' at a \emph{fixed} radius $r=r_0$ to determine unknown coefficients, requiring the inversion of large matrices. In the third paper \cite{Wardell:2024yoi}, a general method for Lorenz-gauge metric reconstruction was presented. In essence, this method converts into Lorenz gauge the so-called `AAB solution' \cite{Aksteiner:2016pjt} -- a solution of the linearized Einstein equation in the presence of a general conserved source $T_{\mu \nu}$ -- by which process all of its distributional features on the worldline are removed. A subtlety is that the AAB solution can only yield the \emph{non-static} part of the metric perturbation. To obtain the static part here we resort to a pragmatic use of jump conditions at the position of the particle, adapted to generic orbits.

The calculation is performed in the frequency domain, which allows a full separation of variables. We employ the method of Extended Homogeneous Solutions \cite{Barack:2008ms, Hopper:2010uv} to extend vacuum solutions into the libration region explored by the geodesic. The main computational expense for generic orbits is in the calculation of a very large number of modes, because sums must be taken not only over angular modes ($\ell$ and $m$) but also over discrete frequencies $\omega_{mnk} = m \Omega_{\phi} + n \Omega_{r} + k\Omega_{\theta}$ where $\ell, m, n, k \in \mathbb{Z}$. 

\subsubsection{Conventions:} 
In this work we adopt the ``mostly positive'' metric signature, $(-,+,+,+)$. connection coefficients are defined by $\tensor{\Gamma}{^\lambda_{\mu\nu}} = \frac{1}{2}g^{\lambda\sigma}\left(\partial_\mu g_{\nu\sigma} + \partial_{\nu} g_{\mu\sigma} -\partial_\sigma g_{\mu\nu}\right)$. The Riemann tensor is $\tensor{R}{^\tau_{\lambda\mu\nu}} = \partial_{\mu}\Gamma^\tau_{\lambda\nu} - \partial_{\nu}\Gamma^\tau_{\lambda\mu} + \Gamma^\tau_{\sigma\mu} \Gamma^\sigma_{\lambda\nu} - \Gamma^\tau_{\sigma\nu} \Gamma^\sigma_{\lambda\mu}$, the Ricci tensor and scalar are $R_{\mu\nu} = \tensor{R}{^\tau_{\mu\tau\nu}}$, and $R = \tensor{R}{^\mu_\mu}$. The Einstein field equations are $G_{\mu\nu} = R_{\mu\nu} - \frac{1}{2}g_{\mu\nu}R = 8 \pi T_{\mu\nu}$. We adopt geometrised units $G=1=c$. Greek letters are used for spacetime indices, while Latin letters are used for tetrad indices. Symmetrisation is denoted by round brackets around indices, \textit{e.g.} $T_{(\alpha\beta)} = \frac{1}{2}(T_{\alpha\beta} + T_{\beta\alpha})$, while square brackets denote antisymmetrisation, \textit{e.g.} $T_{[\alpha\beta]} = \frac{1}{2}(T_{\alpha\beta} - T_{\beta\alpha})$. Vertical bars are used to exclude indices from symmetrisation, \textit{e.g.} $T_{(\alpha|\gamma|\beta)} = \frac{1}{2}(T_{\alpha\gamma\beta} + T_{\beta\gamma\alpha})$. Trace reversal is denoted by a caret, \textit{e.g.} $\hat{h}_{\mu\nu} = h_{\mu\nu} - \frac{1}{2}g_{\mu\nu}h$, and the adjoint of an operator is denoted by a dagger, \textit{e.g.} $\int_V \phi\;\Theta\;\psi \sqrt{-g}\; \dd ^4 x = \int_V \psi\;\Theta^\dagger\;\phi \sqrt{-g}\; \dd ^4 x$. In this notation, any minus signs accrued during integration by parts are absorbed into the adjointed operator.

\subsubsection{Organisation}
In section~\ref{sec:Geodesics} we introduce the notation needed to discuss geodesic orbits in Kerr spacetime, and to take advantage of the periodic structure of such orbits to simplify later calculations.
In section~\ref{sec:ReconstructionSection} we briefly review the gauge transformation from AAB gauge to Lorenz, first introduced in reference~\cite{Wardell:2015ada}. We then describe our approach to calculating all the fields that go into the reconstruction scheme, including the non-compactly sourced  $\kappa$ fields. We also discuss the extension of the static calculation in reference~\cite{Dolan:2023enf} from circular to generic orbits. Section~\ref{sec:validation} describes the numerical checks we implement to assess the correctness and accuracy of our code by showing we reproduce the correct behaviour at the worldline, obey the Lorenz gauge condition. In section~\ref{sec:results} we present our results, showing that we can produce and regularise the self-force, and that we can calculate redshifts that are consistent with the literature~\cite{Nasipak:2019hxh}. In section~\ref{sec:conclusion} we present our conclusions and outline future directions. In our appendices we~(\ref{App:Geodesics}) give more information on the way we calculate geodesic quantities,~(\ref{App:GHP}) describe our GHP notation,~(\ref{App:Teukolsky}) describe our Green's function approach to solving the sourced Teukolsky equation,~(\ref{app:jumps}) define analytical jumps in the metric perturbation at the worldline,~(\ref{app:completion-details}) gives details of the completion pieces building on reference~\cite{Dolan:2023enf}, and~(\ref{app:kappa_procedure}) describe how we compute the homogeneous solutions to the partial annihilators method.

\section{Kerr spacetime and geodesics}\label{sec:Geodesics}
At zeroth order in $\epsilon$, the motion of a compact body about a spinning black hole is described by a geodesic in a Kerr metric,
\begin{multline}
    \dd s^2 = g_{\mu\nu}^\text{Kerr}\dd x^\mu \dd x^\nu =\\ -\left(1- \frac{2 M r}{\Sigma}\right)\dd t^2 + \frac{\Sigma}{\Delta}\dd r^2 + \Sigma \;\dd \theta^2 + \left(r^2+a^2+\frac{2Mra^2\sin^2\theta}{\Sigma}\right)\sin^2\theta \;\dd \phi^2 - \frac{4 Mr a \sin^2\theta}{\Sigma}\;\dd t \;\dd \phi,
\end{multline}
where $a = J/M$, $J$ is the angular momentum of the Kerr black hole, and $M$ is its mass. The quantities $\Delta$ and $\Sigma$ take their usual values 
\begin{equation}
	\Delta= r^2- 2Mr+a^2 = (r-r_+)(r-r_-) \,,\qquad	\Sigma = r^2 + a^2 \cos^2\theta,
\end{equation}
where $r_\pm = M\pm \sqrt{M^2-a^2},$ are the locations of the Kerr horizons. We can write the inverse metric in terms of the Kinnersley null tetrad,
\begin{equation}
    g^{\mu\nu} = 2 \left[- l^{(\mu} n^{\nu)} + m^{(\mu}\bar{m}^{\nu)}\right],
\end{equation}
which is aligned with the Principal Null Directions of the spacetime. In Boyer-Lindquist co-ordinates, the Kinnersley tetrad is given by 
\begin{alignat}{2}
    \mathbf{l} &= \frac{1}{\Delta}\{r^2+a^2,\Delta,0,a\}, &
    \mathbf{m} &= \frac{1}{\sqrt 2\bar\zeta}\Bigl\{i a \sin\theta,0,1,\frac{i}{\sin\theta}\Bigr\}, \\
    \mathbf{n} &= \frac{1}{2\Sigma}\{r^2+a^2,-\Delta,0,a\}, \quad &    
    \bar{\mathbf{m}} &= \frac{1}{\sqrt 2 \zeta}\Bigl\{-i a \sin\theta,0,1,-\frac{i}{\sin\theta}\Bigr\} ,
\end{alignat}
such that the only non-zero inner products are $\mathbf{l} \cdot \mathbf{n} = -1 = - \mathbf{m} \cdot \bar{\mathbf{m}}$ (where $\mathbf{a} \cdot \mathbf{b} \equiv g_{\mu \nu} a^\mu b^\nu$). For later use, we also define the rescaled Kinnerlsey tetrad used in reference~\cite{Dolan:2023enf},
\begin{equation}\label{eq:DolanTetrad}
    l^\alpha = l_+^\alpha,\quad n^\alpha = -\frac{\Delta}{2\Sigma}l_-^\alpha,\quad m^\alpha = \frac{1}{\sqrt{2}\bar\zeta}m_+^\alpha,\quad \bar{m}^\alpha = \frac{1}{\sqrt{2}\zeta}m_-^\alpha,
\end{equation}
noting that $l_{\pm}^r = m_{\pm}^\theta = 1$ and $l_{\pm}^\theta = m_{\pm}^r = 0$. 

A test body in Kerr spacetime moves along a geodesic $x^\mu_p(\tau) = \{t_p, r_p, \theta_p, \phi_p\}$, and so its four-velocity $u^\mu \equiv dx^\mu / d\tau$ satisfies the geodesic equation $u^\nu \nabla_\nu u^\mu = 0$. Geodesics on Kerr spacetime have four constants of motion: the specific energy $\scE = -u_t$, the $z$-component of the specific angular momentum $\scLz = u_\phi$, the Carter constant $\scQ$ \cite{Carter1968-tp} and the timelike normalisation $\mathbf{u} \cdot \mathbf{u} = -1$. In Appendix~\ref{App:Geodesics} we discuss the separability of the geodesic equations in Mino time, and the fundamental frequencies; this is key to calculations in sections~\ref{sec:Teukolsky_summary}, ~\ref{sec:NumericalKappa}, and~\ref{App:Teukolsky}.

At this stage we also introduce quantities to parametrise the family of Kerr geodesics. These are the semi-latus rectum, $p$, the eccentricity, $e$, and the inclination, $x$:
\begin{equation}\label{eq:pe}
	p = \frac{2 \rmin\rmax}{\rmax+\rmin}, \qquad e = \frac{\rmax - \rmin}{\rmax + \rmin},
\end{equation}
and
\begin{equation}\label{eq:x}
	x = \cos(\theta_\text{inc}) = \cos\left(\frac{\pi}{2}-\theta_\text{min}\;\text{sign}(\scLz)\right).
\end{equation}
An orbit can also be described by it orbital co-ordinate time frequencies $\{\Omega_r, \Omega_\theta,\Omega_\phi\}$, or Mino time frequencies $\{\Upsilon_r, \Upsilon_\theta,\Upsilon_\phi\}$. The two sets of frequencies are related by $\Omega_b = \Upsilon_b/\Upsilon_t$, where $b$ is to be replaced by any of $\{r,\theta,\phi\}$. We can also define periods $T_b = \Omega_b/2\pi$, $\Lambda_b = 2\pi/\Upsilon_b$ in co-ordinate time and Mino time respectively. Details on where these quantities come from, and the conventions we use are given in appendix~\ref{App:Geodesics}.

In this work we use the \texttt{KerrGeodesics} package of the \texttt{Black Hole Perturbation Toolkit} to compute the geodesic trajectories, and their fundamental frequencies. 

\section{The metric reconstruction scheme}\label{sec:ReconstructionSection}
In this section we shall briefly review the gauge transformation from AAB to Lorenz gauge, as laid out in reference~\cite{Wardell:2024yoi}. We then describe our approach to solving the Teukolsky equation, and how this extends to the  fields of spin weight 0 and $\pm1$ which are used to construct the gauge vector. Special attention is given to the (spin-weight-0) $\kappa$ field because of its non-compact source. We give an overview of our approach to calculating the static sector, which is not \textit{a priori} covered by the approach laid out in reference~\cite{Wardell:2024yoi}. Finally, we lay out our approach to convergence and precision at the end of the section.

\subsection{Transformation from AAB to Lorenz gauge}\label{sec:WKD}
The starting point of the Wardell \textit{et al.}~\cite{Wardell:2024yoi} reconstruction procedure is the AAB solution,
\begin{equation}\label{eq:hAAB}
    \hAAB_{\mu\nu} = \frac{4}{3}\left(\scS_4^\dagger\zeta^4\psi_0 - \scS_0^\dagger\zeta^4\psi_4\right)_{\mu\nu} + 8\pi(\scN T)_{\mu\nu},
\end{equation}
where $\psi_0$ and $\psi_4$ are the Weyl scalars (satisfying spin-2 Teukolsky equations), $(\scN T)$ is the AAB corrector tensor~\cite{Aksteiner:2016pjt}, given explicitly in GHP form in Appendix B.10 of~\cite{Wardell:2024yoi}, and $T_{\mu\nu}$ is the stress-energy that sources the metric perturbation (satisfying $\nabla_\mu T^{\mu \nu} = 0$). The operator $\scN$ is a second order differential operator, and anti-self adjoint, $\scN  = -\scN^\dagger$. This ``built-in'' corrector tensor $\scN T$ 
is the key feature of this solution that enables us to compute a Lorenz-gauge solution for non-vacuum perturbations merely by finding the appropriate gauge transformation (from AAB gauge to Lorenz gauge). Appendix~\ref{App:GHP} gives further details of the operators in the GHP formalism.

The AAB solution is trace free, $\hAAB \equiv \hAAB_{\mu\nu}g^{\mu\nu}= 0$ and satisfies
\begin{equation}
    \label{eq:DoubleDivhAAB}
    \nabla^\beta\nabla^\alpha \hAAB_{\alpha\beta} = 8\pi \nabla^\beta \nabla^\alpha(\scN T)_{\alpha\beta} = -8\pi M \pounds_\varpi (g_{\mu \nu} T^{\mu \nu}),
\end{equation}
where $\varpi^\alpha$ is the timelike Killing vector of Kerr spacetime. In Boyer-Lindquist coordinates, the Lie derivative $\pounds_\varpi$ is simply a partial derivative, $\partial_t$, because $\varpi^\alpha = \delta^\alpha_{(t)}$. 

The most important property of the AAB solution is that it satisfies the sourced linearised Einstein equation, up to a time derivative. That is,
\begin{equation}\label{eq:AAB EFE}
    \scE[\hAAB]_{\alpha\beta} = 8\pi M\partial_t T_{\alpha\beta}.
\end{equation}
Conveniently, the time derivative $\partial_t$ (equivalently, the Lie derivative $\pounds_\varpi$) commutes with the field operator $\scE$, and with all other relevant operators. Moreover, in the frequency-domain all modes have harmonic time-dependence, and so the time-derivative reduces to an algebraic factor ($-i \omega$). The only drawback here is that this reconstruction procedure cannot recover any \emph{static} ($\omega = 0$) feature of the metric perturbation, and this sector must be considered separately. 

In order to construct the AAB perturbation, we first need to calculate the usual Weyl scalars ($\psi_0$ and $\psi_4$) by solving separable Teukolsky equations \cite{Teukolsky:1972my, Pound:2021qin} (see Sec.~\ref{sec:Teukolsky_summary} for details),
\begin{equation}
    \label{eq:WeylScalars}
    \scO \psi_0 = \scS_0 T,\quad\quad \scO \zeta^4 \psi_4 = \zeta^4\scS_4 T.
\end{equation}
The remaining task is to transform to Lorenz gauge, following the prescription in \cite{Wardell:2024yoi}. This transformation involves the calculation of further scalar variables, $\{h^L, \kappa, \phi_2,\phi_0,  \chi \}$, as summarised below.

In Lorenz gauge, the trace $h^L$ satisfies a decoupled, sourced equation. In order to enforce that our metric perturbation has the correct trace, we solve
\begin{equation}
    \label{eq:Trace_pieces}
    \square h^L = 16\pi (g_{\mu\nu}T^{\mu\nu}),\quad\quad\square \kappa = \frac{1}{2}\partial_t h^L ,
\end{equation}
where $\kappa$ is an auxiliary scalar (of spin-weight zero) that is needed in the metric reconstruction. 
In order to ensure that our perturbation does in fact satisfy the Lorenz gauge condition, and to enforce the correct distributional behaviour on the worldline, we must also calculate
\begin{equation}
    \label{eq:WKD_pieces}
    \scO \phi_0 = \scS_0 (J^T-J^{\rm DKW,T}),\quad\quad \scO \zeta^2\phi_2 = \zeta^2\scS_2 (J^T-J^{\rm DKW,T}),\quad\quad\square \chi = \scS_\chi T,      
\end{equation}
where $\phi_0$ and $\phi_2$ are Maxwell-like scalars of spin-weight $\pm 1$, $\chi$ is an auxiliary scalar of spin-weight 0, and $\scS_{0/2}$ are operators which act on the four-current source of the Teukolsky-Maxwell equation~\cite{Torres:2022, German:2024}. They are given in GHP form in Appendix B.2 of~\cite{Wardell:2024yoi}. The pseudo-four-current, $J^T_\alpha$ is given by
\begin{equation}
    J^T_\alpha = \nabla^\beta(\scN T)_{\alpha\beta}-8\pi \left[\nabla_\beta(\tensor{f}{_\alpha^\beta}T) - g_{\alpha t} T\right],
\end{equation}
where $T$ is the trace of the stress-energy, and $f_{\alpha\beta}$ is the closed conformal Killing-Yano tensor of Kerr spacetime (see Appendix~\ref{App:GHP}). The DKW,T piece contributes only distributional terms on the worldline, and as such can be left out of our later extended homogeneous solution approach. The full source can be seen in equation (57) of~\cite{Wardell:2024yoi}.
The scalar field source is given by equation (60$f$) of~\cite{Wardell:2024yoi}.  

The sources in equations~\eqref{eq:WeylScalars} and~\eqref{eq:WKD_pieces} are written as an operator acting on the stress-energy tensor, and can be expressed in terms of GHP operators. Thus we can obtain their adjoints, and solve equations~\eqref{eq:WeylScalars},~\eqref{eq:WKD_pieces} using the Green's function techniques described in appendix~\ref{App:Teukolsky}. The fields in equation~\eqref{eq:Trace_pieces} form a coupled system. The trace is, up to a factor of 4, equal to the scalar field in the Klein-Gordon equation that is well studied by the self-force community as a toy problem on the way to the full gravitational self-force problem~\cite{Warburton:2010eq, Nasipak:2019hxh}, and also in the context of massless scalar fields coupled to gravity~\cite{Spiers:2023cva}.

Notably, the only scalar whose source term has support away from the worldline is $\kappa$. In previous works this field was absorbed into the $\chi$ field~\cite{Dolan:2023enf,Leather:2026gnc}, because they appear in the gauge vector in the same way. We have chosen to separate these out in this work to reflect the fact that they arise in the procedure in distinct ways, and because $\kappa$ is solved using sufficiently novel techniques to deserve its own discussion. In reference~\cite{Dolan:2023enf} only the \textit{particular} solution to the radial equation for $\kappa$ was calculated, and the matching procedure fixed the homogeneous parts. A variation of this matching procedure was used on eccentric and spherical orbits~\cite{Cunningham_2026} to calculate $\kappa$. This procedure scales poorly when considering generic orbits in Kerr, and so we do not rely on continuity to recover $\kappa$ in this work. Instead we draw on experience from calculations in Schwarzschild. The $\kappa$ field is analogous to the $M_{2af}$ field that arose in the Lorenz gauge metric reconstruction process on Schwarzschild spacetime~\cite{Berndtson:2007gsc,Durkan:2022fvm}. In that case they applied the method of partial annihilators to solve the problem\footnote{In fact, in Appendix E.2 of~\cite{Dolan:2023enf}, the authors propose doing exactly this, and lay out notation needed, but it was never implemented.}~\cite{Hopper:2012ty,Durkan:2022fvm,Dolan:2023enf,Berndtson:2007gsc}. However, previous implementations of that method missed a simplification that leads to an elegant notation, and speeds up numerical calculations dramatically. In addition, it allows us to easily deal with the mode coupling that occurs in the Kerr problem that does not arise on a spherically-symmetric background spacetime. 
	
\subsection{Solving the Teukolsky equation}\label{sec:Teukolsky_summary}
The inhomogeneous Teukolsky equation has played a vital role in the study of black hole perturbation theory, especially in the  gravitational self-force context.
The Teukolsky formalism has allowed us to model the behaviour of inspirals in Kerr spacetime to adiabatic order, and to extract waveforms from these systems~\cite{German:2024,Drasco:2005kz,Nasipak:2022xjh,Hughes:1999bq,Warburton:2010eq,Warburton:2011hp,Warburton:2014bya,Torres:2022}.
Our starting point is the Teukolsky equation
\begin{equation}
	\label{eq:teukolskysimplest}
	\mathcal{O}\Psi(x) = \mathcal{S}T(x),%
\end{equation}
where $\scO$ is the Teukolsky operator, given in equation~\ref{eq:GHPTeukolsky}, and $\mathcal{S}$ is a differential operator acting on the stress-energy tensor. The source operator and spin-weight are left generic, as this procedure applies to any of equations~\eqref{eq:WeylScalars} and~\eqref{eq:WKD_pieces}.
As is usual for self-force calculations, the source is modelled as a point particle:
\begin{equation}
	T^{\alpha\beta} = \mu\int u^\alpha u^\beta\frac{\delta^{(4)}(x-x_p(\tau))}{\sqrt{-g}} \dd \tau=  \mu\frac{u^\alpha u^\beta}{u^t\sqrt{-g}}\delta(r-r_p(t))\delta(\theta-\theta_p(t))\delta(\phi-\phi_p(t)),
\end{equation}
where $\mu$ is the mass of the smaller, secondary black hole.

The solution to the Teukolsky equation~\eqref{eq:teukolskysimplest} can be written in terms of a Green's function, as
\begin{subequations}\label{eq:greensfunctionstartingpoint}
\begin{align}
	\Psi(x) &= \int G_s(x,x')\mathcal{S} T(x')\sqrt{-g(x')}d^4x' \,, \\ 
    &= \int  (\mathcal{S}^\dagger G_s(x,x'))_{\mu\nu} \; T^{\mu\nu} \sqrt{-g(x')}d^4x',
\end{align}
\end{subequations}
where $\mathcal{S}$ is acting on primed integration variables. We find that the second form is most convenient to work with. Here $G_s$ satisfies 
\begin{equation}
	\mathcal{O} G_s(x,x') = \delta^{(4)}(x-x') = \frac{1}{\sqrt{-g(x')}}\prod_{i=1}^4\delta(x^i - x'^i),
\end{equation}
where $\scO$ is acting on the unprimed co-ordinate. In this case $s$ simply labels the spin-weight of the Teukolsky equation solved by $G_s$.
We discuss the numerical evaluation of the integral in equation~\eqref{eq:greensfunctionstartingpoint} in appendix~\ref{App:Teukolsky}. As usual, we can write the solution in terms of extended homogeneous solutions (EHS) as
\begin{align}
    \Psi(x) &= \Psi^\text{Up}(x)\Theta[r-r_p(t)] + \Psi^\text{In}(x)\Theta[r_p(t)-r] \,, \\
    \Psi^\text{Up/In}(x) &=  \int \sum_{\ell m} {}_{s}\psi^\text{Up/In}_{\ell m \omega}(r) {}_sS_{\ell m}^{a\omega}(\theta, \phi)e^{-i \omega t} \dd \omega \,,
\end{align}
where the radial function can be written as
\begin{equation}
    {}_s\psi^\text{Up/In}_{\ell m \omega}(r) = {}_sZ^\text{Up/In}_{\ell m \omega}{}_sR^\text{Up/In}_{\ell m \omega}(r) \,,
\end{equation}
and the functions ${}_sR^\text{Up/In}_{\ell m \omega}(r)$ are solutions of the homogeneous Teukolsky equation,
\begin{equation}\label{eq:TeukolskyRadial}
    \Delta^{-s}\frac{\dd \;\;}{\dd r}\left(\Delta^{s+1}\frac{\dd \;\; }{\dd r}\tensor[_s]{R}{_{\ell m \omega}}(r)\right) + \left(\frac{K^2- 2 i s(r-M)K}{\Delta}+ 4 i s \omega r - \tensor[_s]{\lambda}{_{\ell m \omega}}\right)\tensor[_s]{R}{_{\ell m \omega}}(r) = 0, 
\end{equation}
where $K = (r^2+a^2)\omega - ma$. The ``In'' and ``Up'' solutions satisfy physical outgoing boundary conditions at the future horizon and at future null infinity, respectively. Their  weighting coefficients, ${}_sZ^\text{Up/In}_{\ell m \omega}$, are obtained by numerically solving the integral over the source given in equations~(\ref{eq:Z_def}-\ref{eq:Z_int}). Because we are dealing with periodic orbits, we know that the spectrum discretizes, that is 
\begin{equation}\label{eq:amplitudes}
    {}_sZ_{\ell m \omega} = \sum_{nk} {}_sZ_{\ell m n k}\delta(\omega - m\Omega_\phi -n \Omega_r - k\Omega_\theta).
\end{equation}
The angular function, $S_{\ell m}^{a\omega}(\theta,\phi)= S_{\ell m}^{a\omega}(\theta,0)e^{i m \phi}$, satisfies the spheroidal harmonic equation,
\begin{equation}
    \left[\frac{1}{\sin\theta}\frac{\dd\;}{\dd\theta}\left(\sin\theta\frac{\dd \;}{\dd \theta}\right)- a^2\omega^2 \sin^2\theta - \frac{(m+s\cos\theta)^2}{\sin^2\theta}- 2 a s \omega\cos\theta + s + 2 m a \omega +{}_s\lambda_{\ell m}^{a\omega}\right]{}_sS_{\ell m}^{a \omega}(\theta)=0.
\end{equation}
The \texttt{Black Hole Perturbation Toolkit}~\cite{BHPToolkit} includes codes to calculate the homogeneous solutions to equation~\eqref{eq:TeukolskyRadial} and the amplitudes for the sourced case, \emph{i.e.} equation~\eqref{eq:amplitudes} for the spin-weight $\pm 2$ Weyl scalars~\cite{BHPT_Teukolsky}. The other fields, $\{\phi_0,\phi_2,\chi, h^L\}$ were adapted from existing calculations for spin-weight $\pm1$ electromagnetic fields, and spin-weight 0 scalar fields using the techniques described above. Numerical implementations of the spin-weighted spheroidal harmonics are available through the toolkit as well~\cite{BHPT_SWSH}.

\subsection{Calculation of the spin-0 function $\kappa$}
\label{sec:NumericalKappa}
The auxiliary fields so far have all had compactly supported sources. To be specific, they have all had sources involving Dirac-Delta functions and
derivatives of Dirac-Delta functions. This makes it straightforward to solve their governing equations as we did in section~\ref{sec:Teukolsky_summary}. By contrast, the $\kappa$ field 
is sourced everywhere on the background spacetime. This compels us to develop some more sophisticated techniques to solve the coupled equations in Eq.~\eqref{eq:Trace_pieces}. 

The first step is to decompose both $h^L$ and $\kappa$ onto a spheroidal harmonic basis in the frequency domain (and since everything in this section regards scalar fields, we can drop the spin-weight label $s$ on the harmonics and eigenvalues without risk of confusion), 
    \begin{equation}
        \kappa(t,r,\theta,\phi) = \int\sum_{\ell m} \kappa_{\ell m\omega}(r)S_{\ell m}^{a\omega}(\theta,\phi)e^{- i \omega t} \dd \omega,
    \end{equation}   
    \begin{equation}
        h^L(t,r,\theta,\phi) = \int\sum_{\ell m} h^L_{\ell m\omega}(r)S_{\ell m}^{a\omega}(\theta,\phi)e^{- i \omega t} \dd \omega,
    \end{equation}
    \begin{equation}
        16\pi \Sigma T(t,r,\theta,\phi) = \int\sum_{\ell m} T_{\ell m \omega}(r)S_{\ell m}^{a\omega}(\theta,\phi) e^{-i \omega t} \dd \omega \,.
    \end{equation}
    This allows us to identify the radial parts of  equations~\eqref{eq:Trace_pieces} as
    \begin{equation}\label{eq:kappa_generic_j}
       \scR_{\ell m \omega}\kappa_{\ell m\omega}= -\frac{i\omega}{2} \sum_{j} \left(r^2\delta_{\ell j} + a^2 \gamma_{j;\ell m}^{a\omega}\right) h^L_{j m\omega}, \qquad \scR_{\ell m \omega}h^L_{\ell m\omega}= T_{\ell m \omega} \,,
    \end{equation}
    where the radial derivative operator, $\scR$, is given by
    \begin{equation}
        \scR_{\ell m \omega} = \frac{\dd }{\dd r}\left(\Delta\frac{\dd}{\dd r}\right) + \left(\frac{K^2}{\Delta}- \tensor{\lambda}{}_{\ell m}^{a\omega}\right),
    \end{equation}
    the coupling coefficient is given by
    \begin{equation}\label{eq:gamma_coupling}
        \gamma_{j ;\ell m}^{a\omega} = \oint \bar{S}_{\ell m}^{a\omega}(\theta,\phi) \cos^2\theta S_{j m}^{a\omega}(\theta,\phi)\dd \Omega,
    \end{equation}
    and the source is
    \begin{equation}
    T_{\ell m \omega}=8\int \Sigma(r,\theta) T(t,r,\theta,\phi)\; \bar{S}_{\ell m \omega}(\theta,\phi)e^{+i \omega t}\dd\Omega \dd t.
\end{equation}
We can further decompose the radial $\kappa$ function into a ``diagonal'' piece and ``off-diagonal''  $j$-modes by separately considering the $j=\ell$ and $j\neq\ell$ terms in equation~\eqref{eq:kappa_generic_j} 
\begin{equation}\label{eq:final_kappa}
    \kappa_{\ell m \omega}(r) = \kappa^{(0)}_{\ell m \omega}(r)  + \sum_{j\neq\ell} \kappa^{(a)}_{j;\ell m \omega}(r).
\end{equation}
which then satisfy the equations
\begin{equation}\label{eq:kappa_split_j}
    \scR_{\ell m\omega}\kappa^{(0)}_{\ell m\omega}= -\frac{i\omega}{2}  (r^2+a^2 \gamma_{\ell;\ell m}^{a\omega})h^L_{\ell m\omega},\qquad \scR_{\ell m\omega}\kappa^{(a)}_{j;\ell m\omega}= -\frac{i\omega}{2}  a^2 \gamma_{j;\ell m}^{a\omega}h^L_{j m\omega}.
\end{equation} 
This split is motivated by simplifications we can make to the ``off-diagonal'' case in the following sections.
Variation of parameters proves undesirable in this calculation, as it leads to  unwieldy, unbounded integrals over all $r$.
Instead, we shall apply the method of partial annihilators, which was first used in the self-force context by Hopper \textit{et al.}~\cite{Hopper:2012ty}.
The idea behind the method of partial annihilators is that one can simplify an inhomogeneous differential equation by finding a differential operator that simplifies the equation's source. The trade-off is that one must now solve a higher order differential equation. In this case we have a diagonal and off-diagonal equation, which can be most efficiently solved by considering them separately.
\begin{align}
    \scR_{\ell m \omega}\frac{1}{r^2+a^2\gamma_{\ell;\ell m }^{a\omega}}\scR_{\ell m \omega} \kappa^{(0)}_{\ell m \omega} &= -\frac{i \omega}{2} T_{\ell m \omega} \,, \\ 
    \scR_{j m \omega}\scR_{\ell m \omega} \kappa^{(a)}_{j;\ell m \omega} &= -\frac{ i \omega a^2\gamma_{j;\ell m}^{a\omega}}{2} T_{j m \omega} \,.
\end{align}
Now that both equations have compact sources, variation of parameters becomes a feasible approach once again.

\subsubsection{Homogeneous solutions}
A fourth -order ODE has four independent homogeneous solutions: two with the correct \textit{outgoing} behaviour at future null infinity, and two more with the correct \textit{ingoing} behaviour at the future horizon. In previous applications of the partial annihilators method, the homogeneous solutions were calculated by directly solving the homogeneous fourth-order equation numerically. Here we will show that a suitable choice of basis substantially reduces the amount of numerical work that is necessary. In both the diagonal and off-diagonal cases above, a homogeneous solution to the second-order equation is automatically a solution to the fourth-order equation. Let us denote these solutions by $h^\pm_{\ell m \omega}(r)$, such that
\begin{equation}\label{eq:HomoEquation}
    \scR_{\ell m \omega} h^\pm_{\ell m \omega}=0.
\end{equation}
The other pair of homogeneous solutions to the fourth order equation are $\kappa^{(0)\pm}_{\ell m\omega}$ in the diagonal case, and $\kappa^{(a)\pm}_{j;\ell m\omega}$ in the off-diagonal case. These satisfy
\begin{equation}\label{eq:sourcedEquation}
\scR_{\ell m\omega}\kappa^{(0)\pm}_{\ell m\omega}= (r^2+a^2\gamma_{\ell;\ell m}^{a\omega}) h^\pm_{\ell m\omega},\qquad \scR_{\ell m\omega}\kappa^{(a)\pm}_{j;\ell m\omega}= h^\pm_{j m\omega},
\end{equation}
respectively. That is, the particular solutions to the second-order equations are homogeneous solutions to the fourth-order equation. The latter equation has a analytical particular solution that can be written in terms of the trace field,
\begin{equation}
    \label{eq:jneqlmodes}
    \kappa^{(a)\pm}_{j ;\ell m\omega} = \frac{h^\pm_{j m\omega}}{\tensor{\lambda}{}_{j m}^{a\omega} - \tensor{\lambda}{}_{\ell m}^{a\omega}},\qquad j\neq  \ell.
\end{equation}
This leaves the case of the diagonal fields ($j=\ell$) which are found  numerically; the numerical approach builds on the work done in reference~\cite{Dolan:2023enf}, and is covered in appendix~\ref{app:kappa_procedure}.

To simplify the variation of parameters integrals, a preliminary step is to calculate
\begin{gather}
    \label{eq:ConstantWronskian}
    \Delta(r)(h^-_{\ell m \omega}\partial_r h^+_{\ell m \omega} - h^+_{\ell m \omega}\partial_r h^-_{\ell m \omega} )= \Delta(r) W_{\ell m\omega}(r) = \hat{W}_{\ell m \omega},\\
    \label{eq:NewWronskian0}
    \frac{\dd\;\,}{\dd r}\left[\Delta(r) (h^\pm_{\ell m \omega} \partial_r \kappa^{(0)\mp}_{\ell m \omega} - \kappa^{(0)\mp}_{\ell m \omega} \partial_r h^\pm_{\ell m \omega})\right] = (r^2+a^2\gamma_{\ell;\ell m}^{a\omega}) h^+_{\ell m \omega}h^-_{\ell m \omega},%
\end{gather}
where we recognise the Wronskian of the second order ODE in equation~\eqref{eq:ConstantWronskian}, and we note that $\hat W$ is \textit{constant}. 
Equation~\eqref{eq:NewWronskian0} allows us to introduce a similar constant for the new fields:
\begin{gather}
\label{eq:NewConstant0}
    \Delta(r) (h^-_{\ell m \omega} \partial_r \kappa^{(0)+}_{\ell m \omega} - \kappa^{(0)+}_{\ell m \omega} \partial_r h^-_{\ell m \omega} -h^+_{\ell m \omega} \partial_r \kappa^{(0)-}_{\ell m \omega} + \kappa^{(0)-}_{\ell m \omega} \partial_r h^+_{\ell m \omega})  = \scC^{(0)}_{\ell m \omega},
\end{gather}
With this in mind, and armed a with a basis of homogeneous solutions to the fourth order ODEs, we find the general solutions to the diagonal and off-diagonal modes separately.
\subsubsection{The diagonal piece}
The Wronskian for a fourth order ODE in this case is:
\begin{equation}\label{eq:4thOrderWronskian}
    W^{(0)}_{\ell m \omega} = \det 
    \begin{pmatrix}
        h^- & \kappa^{(0)-} & h^+ & \kappa^{(0)+}\\
        \partial_r h^- & \partial_r\kappa^{(0)-} & \partial_r h^+ & \partial_r \kappa^{(0)+}\\
        \partial^2_r h^- & \partial^2_r \kappa^{(0)-} & \partial^2_r h^+ & \partial^2_r \kappa^{(0)+}\\
        \partial^3_r h^- & \partial^3_r \kappa^{(0)-} & \partial^3_r h^+ & \partial^3_r \kappa^{(0)+}
    \end{pmatrix}.
\end{equation}
By using the defining equations of $h^\pm$ and $\kappa^{(0)\pm}$ to reduce higher derivatives, it follows that this can be written in terms of the second-order constant Wronskian of the second-order system, that is
\begin{equation}
    W^{(0)}_{\ell m \omega} = -\left(\frac{r^2+a^2\gammall}{\Delta(r)^2}\hat{W}_{\ell m \omega}\right)^2.
\end{equation}
Because partial annihilators make the source   bounded and periodic we can use the method of extended homogeneous solutions to express our solution as a linear combination of homogeneous solutions depending on whether a field point is above or below the particle position.
\begin{equation}\label{eq:kappa_diag}
    \kappa^{(0)}_{\ell m\omega}(r) = -\frac{i \omega}{2}
    \begin{cases}
        Z^{(0)+}_{\ell m\omega}\kappa^{(0)+}_{\ell m\omega}(r) + Z^{(h)+}_{\ell m\omega}h^+_{\ell m\omega}(r),\quad r>r_p \,,\\
        Z^{(0)-}_{\ell m\omega}\kappa^{(0)-}_{\ell m\omega}(r) + Z^{(h)-}_{\ell m\omega}h^-_{\ell m\omega}(r),\quad r<r_p \,,
    \end{cases} 
\end{equation}
where the value of each constant coefficient is obtained by carrying out the variation of parameters integrals:
\begin{equation}
    Z^\phi_{\ell m \omega} = \int^r \frac{W^\phi_{\ell m \omega}}{W^{(0)}_{\ell m \omega}}\frac{r^2+a^2\gammall}{\Delta(r)^2}T_{\ell m\omega}dr =-\int^r \frac{W^\phi_{\ell m \omega}}{\hat{W}^2_{\ell m \omega}}\frac{\Delta(r)^2}{r^2+a^2\gammall}T_{\ell m\omega}dr \,.
\end{equation}
Each $W^\phi_{\ell m \omega}$ is given by the taking the determinant of a submatrix constructed from equation~\eqref{eq:4thOrderWronskian} by removing the bottom row, and the column corresponding to the field replacing $\phi$ according to Cramer's rule. Explicitly, these are
\begin{equation}
    W_{\ell m \omega}^{h^-} = -\det 
    \begin{pmatrix}
        \kappa^{(0)-} & h^+ & \kappa^{(0)+}\\
        \partial_r\kappa^{(0)-} & \partial_r h^+ & \partial_r \kappa^{(0)+}\\
        \partial^2_r \kappa^{(0)-} & \partial^2_r h^+ & \partial^2_r \kappa^{(0)+}
    \end{pmatrix} = \frac{r^2+a^2\gammall}{\Delta(r)^2}\left[\hat{W}_{\ell m \omega}\kappa^{(0)+}_{\ell m \omega}-\scC^{(0)}_{\ell m \omega} h^+_{\ell m \omega} \right] \,,
\end{equation}
\begin{equation}
    W_{\ell m \omega}^{\kappa^-} = \det 
    \begin{pmatrix}
        h^- &  h^+ & \kappa^{(0)+}\\
        \partial_r h^-  & \partial_r h^+ & \partial_r \kappa^{(0)+}\\
        \partial^2_r h^-  & \partial^2_r h^+ & \partial^2_r \kappa^{(0)+}
    \end{pmatrix} = \frac{r^2+a^2\gammall}{ \Delta(r)^2}\hat{W}_{\ell m \omega} h^+_{\ell m \omega} \,,
\end{equation}
\begin{equation}
    W_{\ell m \omega}^{h^+} = -\det 
    \begin{pmatrix}
        h^- & \kappa^{(0)-} &  \kappa^{(0)+}\\
        \partial_r h^- & \partial_r\kappa^{(0)-} & \partial_r \kappa^{(0)+}\\
        \partial^2_r h^- & \partial^2_r \kappa^{(0)-} & \partial^2_r \kappa^{(0)+}
    \end{pmatrix} = -\frac{r^2+a^2\gammall}{\Delta(r)^2}\left[\hat{W}_{\ell m \omega}\kappa^{(0)-}_{\ell m \omega}-\scC^{(0)}_{\ell m \omega} h^-_{\ell m \omega} \right] \,,
\end{equation}
and
\begin{equation}
    W_{\ell m \omega}^{\kappa^+} = \det 
    \begin{pmatrix}
        h^- & \kappa^{(0)-} & h^+ \\
        \partial_r h^- & \partial_r\kappa^{(0)-} & \partial_r h^+ \\
        \partial^2_r h^- & \partial^2_r \kappa^{(0)-} & \partial^2_r h^+ 
    \end{pmatrix}= -\frac{r^2+a^2\gammall}{ \Delta(r)^2}\hat{W}_{\ell m \omega} h^-_{\ell m \omega} \,.
\end{equation}
The determinants are simplified by using the homogeneous equations to replace second derivatives of a field with the field itself and its first derivative, and by using identity~\eqref{eq:NewConstant0} to replace leftover quadratic combinations of terms with the constant $\scC^{(0)}_{\ell m \omega}$. 
Putting this all together yields
\begin{align}
    \label{eq:TraceIntegral1}
    Z^{(0)\pm}_{\ell m \omega} &= \frac{1}{\hat{W}_{\ell m \omega}}\int_{r_\text{min}}^{r_\text{max}} h^\mp_{\ell m \omega}T_{\ell m \omega}dr \,, \\
     \label{eq:TraceIntegral2}
    Z^{(h)^\pm}_{\ell m \omega} &= \frac{1}{\hat{W}_{\ell m \omega}}\left[\int_{r_\text{min}}^{r_\text{max}} \kappa^{(0)\mp}_{\ell m \omega}T_{\ell m \omega} \dd r- \scC^{(0)}_{\ell m \omega}Z^{(0)\pm}_{\ell m \omega}\right] \,.
\end{align}
\subsubsection{The off-diagonal pieces}
In this case the Wronskian depends on both $j$ and $\ell (\neq j)$. It is
\begin{equation}
    W^{(a)}_{j;\ell m \omega} = -\frac{\hat{W}_{j m \omega}\hat{W}_{\ell m \omega}}{\Delta(r)^4}.
\end{equation}
The resulting solution is
\begin{equation}\label{eq:kappa_off_diag}
    \kappa^{(a)}_{j;\ell m\omega}(r) = -\frac{i \omega a^2 \gamma_{j;\ell m}^{a\omega}}{2}
    \begin{cases}
        Z^{(a)+}_{j;\ell m\omega}\kappa^{(a)+}_{j;\ell m\omega}(r) + Z^{(h)+}_{j;\ell m\omega}h^+_{\ell m\omega}(r),\quad r>r_p \,,\\
        Z^{(a)-}_{j;\ell m\omega}\kappa^{(a)-}_{j;\ell m\omega}(r) + Z^{(h)-}_{j;\ell m\omega}h^-_{\ell m\omega}(r),\quad r<r_p \,.
    \end{cases} 
\end{equation}
For all values of $j$,
\begin{gather}
    Z^{(a)\pm}_{j;\ell m \omega} =\frac{1}{\hat{W}_{j m \omega}}\int_{r_\text{min}}^{r_\text{max}} h^\mp_{jm\omega}T_{jm\omega}\dd r = Z^{(0)\pm}_{jm\omega} \,.
\end{gather}
These integrals do not depend directly on $\ell$, and they are effectively the same as equations~\eqref{eq:TraceIntegral1},~\eqref{eq:TraceIntegral2}, reducing the number of integrations that we have to perform.
However, for the remaining coefficients, we need to put in a little more thought. These are
\begin{gather}
    Z^{(h)\pm}_{j;\ell m \omega} = -\frac{1}{\hat{W}_{\ell m\omega}}\frac{1}{\lambda_{jm}^{a\omega}-\lambda_{\ell m}^{a\omega}}\int h^\mp_{\ell m\omega}T_{jm\omega} dr \,.
\end{gather}
For generic orbits, each coefficient represents a double integral over the source. If we have to evaluate an entire set of $j$ modes for every single $\ell$ mode this procedure would be slow. However, Nasipak \emph{et al.}~\cite{Nasipak:2019hxh} showed that this double integral can be split into the product of two single integrals. These parts can be evaluated while calculating the ``diagonal'' components of $\kappa$, and then used after the fact to construct the ``off-diagonal'' components. That is,
\begin{equation}
    Z^{(h)\pm}_{j;\ell m \omega} = -\sum_{nk} \delta(\omega-\omega_{mnk})\frac{16\pi}{\Upsilon_t}\frac{\mu}{\hat{W}_{\ell m\omega}}\frac{e^{-i(m \phi_0- \omega_{mnk}t_0)}}{\lambda_{jm}^{a\omega}-\lambda_{\ell m}^{a\omega}}\left[I^{(1)\pm}_{\ell m\omega} I^{(2)}_{j m \omega} + I^{(3)\pm}_{\ell m \omega} I^{(4)}_{j m \omega}\right],
\end{equation}
where %
\begin{align}
    I^{(1)\pm}_{\ell m\omega} &= \frac{1}{\Lambda_r}\int_{0}^{\Lambda_r} r_p(\lambda_r)^2 h^\mp_{\ell m \omega}(r_p(\lambda_r))e^{i[\omega \Delta t_r(\lambda_r)-m \Delta \phi_r(\lambda_r) + n \Upsilon_r \lambda_r]}\dd \lambda_r \,, \\
    I^{(2)}_{j m\omega} &= \frac{1}{\Lambda_\theta}\int_{0}^{\Lambda_\theta}  S_{j m}^{a\omega}(\theta_p(\lambda_\theta))e^{i[\omega \Delta t_\theta(\lambda_\theta)-m \Delta \phi_\theta(\lambda_\theta) + k \Upsilon_\theta \lambda_\theta]}\dd \lambda_\theta \,, \\
    I^{(3)\pm}_{\ell m\omega} &=  \frac{1}{\Lambda_r}\int_{0}^{\Lambda_r} h^\mp_{\ell m \omega}(r_p(\lambda_r))e^{i[\omega \Delta t_r(\lambda_r)-m \Delta \phi_r(\lambda_r) + n \Upsilon_r \lambda_r]}\dd \lambda_r \,, \\
    I^{(4)}_{j m\omega} &=  \frac{a^2}{\Lambda_\theta}\int_{0}^{\Lambda_\theta} \cos^2(\theta_p(\lambda_\theta)) S_{j m}^{a\omega}(\theta_p(\lambda_\theta))e^{i[\omega \Delta t_\theta(\lambda_\theta)-m \Delta \phi_\theta(\lambda_\theta) + k \Upsilon_\theta \lambda_\theta]}\dd \lambda_\theta \,.
\end{align}
Descriptions of the phase pieces, $\Delta t_r$, $\Delta t_\theta$, $\Delta \phi_r$, and $\Delta\phi_\theta$, are given in appendix~\ref{App:Geodesics}. 
Since the fourth-order equation has the same periodic source as the other Teukolsky fields, the frequency integral here also reduces to a discrete sum, 
\begin{equation}
    Z^{(0)}_{\ell m \omega} = \sum_{nk} Z^{(0)}_{\ell m n k} \delta(\omega - \omega_{mnk}),
\end{equation}
and likewise for the $Z^{(a)}$, $Z^{(h)}$ quantities.
\subsection{Reconstruction procedure}\label{sec:Reconstruction}
Reconstruction is done following the procedure laid out in reference~\cite{Dolan:2023enf}. The only difference in this case is that the frequency in the circular case, $\omega_m = m\Omega_\phi$, is promoted to $\omega_{mnk} = m\Omega_\phi + n\Omega_r + k\Omega_\theta$, and we need to repeat the procedure for a set of $nk$ modes for every $m$ mode. The benefit of this reconstruction is that it also deals with the projection of the metric perturbation from spheroidal to spherical harmonics, and leaves the metric in a separable form.
The metric components are obtained on the rescaled null tetrad, \textit{i.e.} equation~\eqref{eq:DolanTetrad}, with prefactors ensuring separability and regularity. We define
\begin{align}
    H_{(i)} &= \left\{ h_{l_+l_+},\;h_{l_-l_-},\;h_{m_+m_+},\;h_{m_-m_-},\;\bar\zeta h_{l_+m_+},\;\zeta h_{l_+m_-},\;\zeta h_{l_-m_+},\;\bar\zeta h_{l_-m_-},\;\Delta\Sigma h_{l_+l_-},\;h^L \right\} \\
    &=\left\{ h_{ll},\;\frac{4\Sigma^2}{\Delta^2}h_{nn},\;2\bar\zeta^2h_{mm},\;2\zeta^2h_{\bar m \bar m},\;\sqrt{2}\bar\zeta^2 h_{lm},\;\sqrt{2}\zeta^2 h_{l\bar m}, \right. \nonumber \\
    & \quad \quad \quad \quad \quad \quad  \left.
    \frac{-2 \sqrt{2}\Sigma^2}{\Delta} h_{nm},\;\frac{-2 \sqrt{2}\Sigma^2}{\Delta} h_{n\bar m},\;-2\Sigma^2 h_{ln},\;h^L \right\}
\end{align}
where each $H_{(i)}$ can be separated as
\begin{align}
    H_{(i)}(t,r,\theta,\phi) &= \sum_{lm} h_{(i)}^{lm}(t,r)\;\tensor[_{s_i}]{Y}{_{lm}}(\theta,\phi) \,, \\
	 h_{(i)}^{lm}(t,r) &= \sum_{nk} \left(h_{(i)lmnk}^{\text{Up}}(r)\Theta[r-r_p(t)]+ h_{(i)lmnk}^{\text{In}}(r)\Theta[r_p(t)-r]\right)e^{-i \omega_{mnk}t} \,,
\end{align}
where the spin-weights are $s_i = \{0,0,2,-2,1,-1,1,-1,0,0\}$,
as determined by counting the number of $m_\pm$ legs of a component ($s_i$ starts at zero, and is increased by one for every $m_+$ tetrad leg of the component, and decreased by one for every $m_-$ tetrad leg).
The radial piece of the metric perturbation is given in the notation of reference~\cite{Leather:2026gnc} by
\begin{equation}\label{eq:Reconstruction}
    \Vec{h}_{(i)mnk}^{\text{Up/In}}(r) = \sum_F\sum_{j=0}^{j^\text{max}_F} \mathcal{J}^{a \omega_{mnk}}_{(i), Fj}(r)\; \partial^{j}_r\Vec{F}^{\text{Up/In}}_{mnk}(r)
\end{equation}
Here, $\Vec{h}_{(i)mnk} = \{h_{(i)l_{\min}mnk},...,h_{(i)l_{\max}mnk}\}$ is a vector of spherical $l$ modes, and similarly, each $\Vec{F}$ is a vector of spheroidal $\ell$-modes of each of the fields $\{\psi_4, \psi_0, \phi_2,\phi_0, h^L, \chi, \kappa\}$. The $\mathcal{J}$ matrices include the function factors needed for reconstruction, the projection from spheroidal to spherical modes, and the angular coupling that arises as a consequence of that projection. These are given in reference~\cite{Dolan:2023enf}\footnote{In that work whether one takes the top or bottom sign of an instance of $\pm$ depends on whether $l+m$ is even or odd. Once orbital inclination is involved, it is the parity of $l+m+k$ that becomes important.}. The reconstruction involves up to four derivatives of the $|s|=2$ fields ($j^\text{max}_F=4$), and two derivatives of all the other fields ($j^\text{max}_F=2$). In practice we avoid computing the fields $\psi_0$ and $\phi_0$ directly, by resorting to the radial Teukolsky-Starobinsky identity to obtain them from $\psi_4$ and $\phi_2$. That is,
\begin{equation}
    {}_1\phi_{\ell m \omega}(r) = \frac{2}{\scB_{\ell m \omega}}\, \mathcal{D}^2_{0}[ {}_{-1}\phi_{\ell m \omega}(r)] \,,\qquad
    {}_2\psi_{\ell m \omega}(r) = \frac{4}{\scC_{\ell m \omega}}\, \mathcal{D}^4_{0}[ {}_{-2}\psi_{\ell m \omega}(r)] \,,
\end{equation}
where the operator $\scD_n$ is given by $\scD_n:= \partial_r - i \frac{K}{\Delta} + n \frac{\partial_r\Delta}{\Delta}$ and the Teukolsky-Starobinsky constants are given by 
\begin{align}
	\scB_{\ell m \omega}^2 &= \left(\tensor[_1]{\lambda}{}_{\ell m }^\text{Ch}\right)^2 + 4 a m\omega - 4(a \omega)^2 \,, \\
	\scC_{\ell m\omega} &= \scD_{\ell m \omega} + (-1)^{\ell+m+k}12 i M \omega \,, \\
	\scD_{\ell m \omega}^2 &= \left(\tensor[_2]{\lambda}{}_{\ell m }^\text{Ch}\right)^2\left(\tensor[_2]{\lambda}{}_{\ell m }^\text{Ch}-2\right)^2 + 8 a \omega(m - a\omega)\left(\tensor[_2]{\lambda}{}_{\ell m }^\text{Ch}-2\right)\left(5\tensor[_2]{\lambda}{}_{\ell m }^\text{Ch}-4\right) \nonumber \\
    & \quad \quad \quad \quad +48 (a \omega)^2\left[2 \left(\tensor[_2]{\lambda}{}_{\ell m }^\text{Ch}-2\right) + 3\left(m -a \omega\right)^2\right] \,,
\end{align}
and the Chandrasekhar eigenvalue is defined as
\begin{equation}
	\tensor[_s]{\lambda}{}_{\ell m }^\text{Ch} = \tensor[_s]{\lambda}{}^{a\omega}_{\ell m } + s^2 +s = \tensor[_{-s}]{\lambda}{}^{a\omega}_{\ell m} + (-s)^2 +(-s).
\end{equation}

\subsubsection{Fitting the static modes}\label{sec:static}

The AAB solution, which is the starting point for this work, is not, in fact, a metric perturbation, but the \textit{time derivative} of a metric perturbation. Thus, we cannot reconstruct the static contributions to the metric perturbation. In particular, this means that we will always be missing modes with $m=n=k=0$. Resonant orbits, where $\omega=0$ while $m,n,k$ are not all zero, are a special case, that we leave as an avenue for future work. The same issue was encountered in Ref.~~\cite{Dolan:2023enf}, and handled by using a static set of (vacuum) Lorenz-gauge modes.
They start by constructing a vacuum radiation gauge metric perturbation, and applying a gauge transformation to go to Lorenz gauge, and another to add the correct Lorenz gauge trace. They look to fix as much of the residual gauge and completion freedom as possible by requiring:
\begin{enumerate}
	\item The correct trace, and Weyl scalars are recovered from the metric perturbation;
	\item The perturbation should remain $C^0$ on the sphere set by $r=r_p$ (except at the particle);
	\item The perturbation is regular at the horizon and at infinity;
    \item That the spacetime should have the correct mass and spin at infinity .
\end{enumerate}
In fact, all four conditions cannot be satisfied simultaneously \cite{Dolan:2023enf}, but they can be used to inform the behaviour of the completion pieces we add. 

\begin{figure}
    \includegraphics[width=1\linewidth]{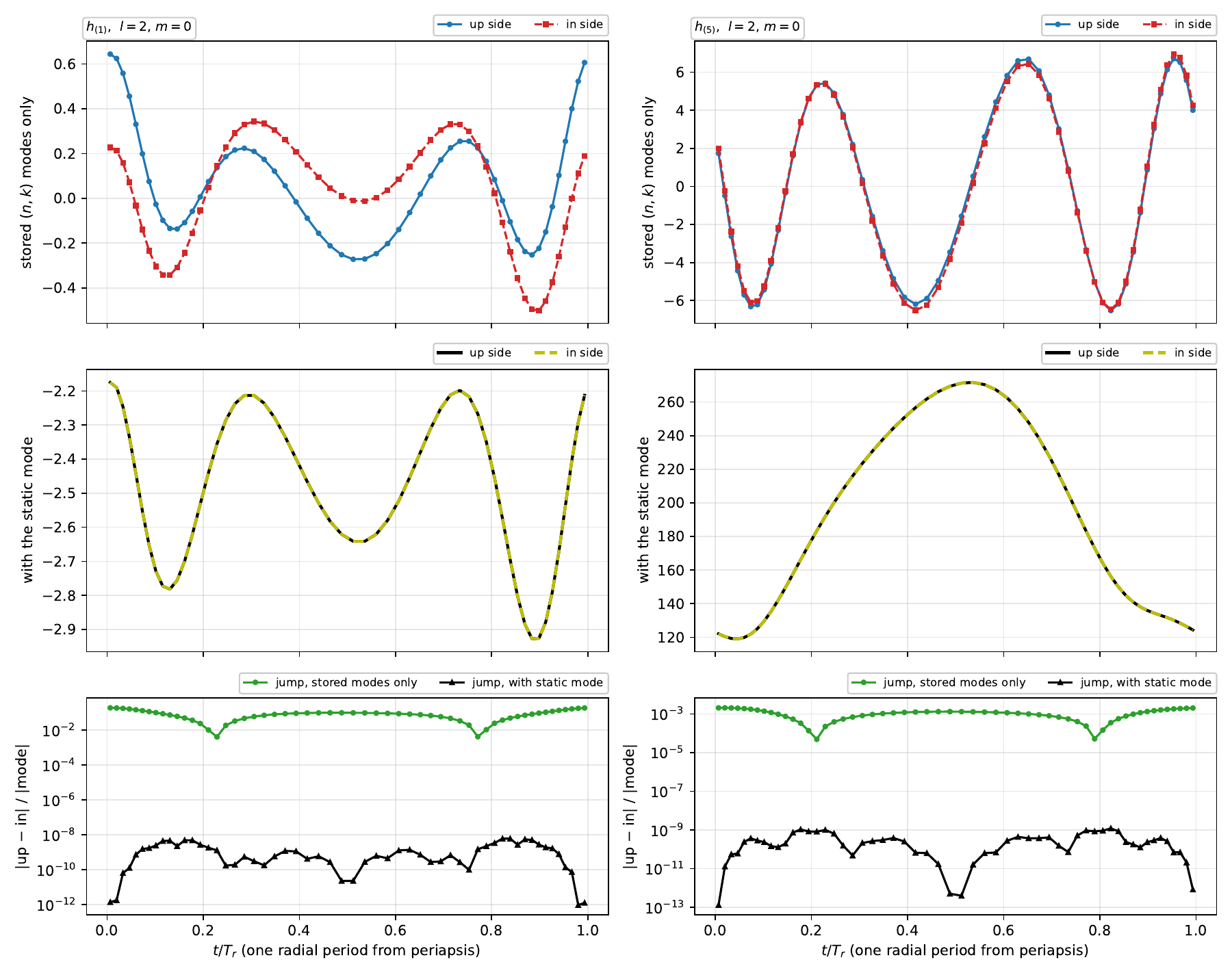}
    \caption{The top panels shows the ``Up'' (solid blue) and ``In'' (dashed red) pieces of the $l=2$, $m=0$ mode at the particle with the $m=n=k=0$ mode omitted. The middle panels show the full ``Up'' (solid black) and ``In'' (dashed yellow) pieces, including static and completion contributions. The bottom panels show the error relative to the size of the full mode at the worldline. The left column displays the behaviour of the $h_{l_+l_+}$ metric component, which was included in the fit, and $\bar\zeta h_{l_+m_+}$, which was held back for verification.}
    \label{fig:m0_jumps}
\end{figure}

Dolan \textit{et al.} \cite{Dolan:2023enf} construct a metric perturbation
\begin{equation}
	h^{l \rm , \omega=0}_{\mu\nu} = h^{l, \; s=2}_{\mu\nu} + h^{l \rm , Trace}_{\mu\nu} + h^{l, \;s=0}_{\mu\nu} + h^{l\rm , Comp.}_{\mu\nu},
\end{equation}
where the spin-2 piece is constructed from an ingoing radiation gauge solution with a gauge vector transforming it to Lorenz gauge, the spin-0 piece introduces the correct Lorenz gauge trace, and includes scalar gauge pieces, and the completion pieces cover behaviour that cannot be reconstructed from Weyl scalars, as well as gauge freedom.
That is, the spin $2$ contribution can be written as
\begin{equation}
	h^{s=2}_{\mu\nu} = h^{\rm IRG}_{\mu\nu} - 2\nabla_{(\mu}\xi^{s=2}_{\nu)},
\end{equation}
with the exact expression for the gauge vector given in section (4.1.1) of reference~\cite{Dolan:2023enf}. The next term reintroduces the correct trace piece
\begin{equation}
	h^{\rm Trace}_{\mu\nu} =  - 2\nabla_{(\mu}\xi^\text{Trace}_{\nu)},%
\end{equation}
where the trace gauge vector can be written 
\begin{equation}
    \xi^{\rm Trace}_\alpha = \nabla_\alpha \tilde\kappa + \nabla^\beta \mathfrak B_{\alpha\beta} 
\end{equation}
where $\square \tilde \kappa = \frac{1}{2} h^L$ , and $\mathfrak B_{\mu\nu} = \mathfrak B_{[\mu\nu]}$ is a two-form, with $\mathfrak B_{r\theta}= -\mathfrak B_{\theta r} =\mathfrak B/\Sigma$, and all other entries zero. Section (4.1.2) of reference~\cite{Dolan:2023enf} gives details on how to calculate the \textit{particular} parts of $\tilde \kappa$ and $\mathfrak{B}$. This leaves a residual homogeneous behaviour is dealt with by including a vacuum scalar field, $\Phi$, which satisfies $\square \Phi =0$. This field can be written as
\begin{equation}\label{eq:Phi-static}
    \Phi = \sum_{l}\Phi_l(r)Y_{l0}(\theta,\phi), \qquad \Phi_l(r) = 
    \begin{cases}
        c^{\rm Up}_l{}_0R^{\rm Up}_{\ell 00}(r), \qquad &r>r_{\rm max},\\
        c^{\rm In}_l{}_0R^{\rm In}_{\ell 00}(r), \qquad &r<r_{\rm min}
    \end{cases},
\end{equation}
where the $c^{\rm Up/In}$ coefficients will be determined at the end of this section. This piece enters the perturbation as
\begin{equation}
	h^{s=0}_{\mu\nu} =  -2 \nabla_{(\mu}\nabla_{\nu)}\Phi.
\end{equation}
Finally we have completion pieces,
\begin{equation}
	h^{\rm Comp.}_{\mu\nu} = \sum_{\Lambda} h^{(\Lambda)}_{\mu\nu},
\end{equation}
where $\Lambda$ runs over the set $\{B,C,D,E,F,G\}$. The completion pieces, which includes modes carrying mass and angular momentum, are described in section 4.2 of reference~\cite{Dolan:2023enf}, and they are given explicitly in Table 3 of the same work. (N.B.~The $(A)$ piece is not linearly independent of the other pieces, so it is omitted here; the $y$ and $z$ scalars in the completion pieces are considered in Appendix \ref{app:completion-details}). Each completion piece can be written as 
\begin{equation}
    h^{(\Lambda)}_{\mu\nu} = \left(c^{\rm Up}_{(\Lambda)} \;\Theta[r-r_p(t)] + c^{\rm In}_{(\Lambda)}\;\Theta[r_p(t)-r]\right)h^{(\Lambda)}_{\mu\nu},
\end{equation}
and we can define jumps in the field in terms of the coefficients
\begin{equation}
    \Delta c_{\Lambda} =c^{\rm Up}_{(\Lambda)}-c^{\rm In}_{(\Lambda)} \, .
\end{equation}
The jumps in the $(E)$ and $(G)$ pieces are fully determined:
\begin{align}
    \Delta c_E = \scE, \quad &\quad \Delta c_G = (\scLz - a \scE)/M,
\end{align}
For each completion label $\Lambda$ we specify one or the other of the $c^{\rm Up/In}_\Lambda$ coefficients, depending on which regularity conditions we impose at the horizon or infinity. The other coefficient in the pair ($c^{\rm In/Up}_\Lambda$) is determined from the jumps, two of which are known ($\Delta c_E$ and $\Delta c_G$, above), and four of which are found by numerical fitting ($\Delta c_{B}$, $\Delta c_{C}$, $\Delta c_{D}$ and $\Delta c_{F}$; see below).
To achieve an asymptotically flat solution which is also regular at the horizon, we set certain $c_{\Lambda}^{\rm Up}$ coefficients  to zero. At the horizon, the $(B)$ piece is regular, and two further regular solutions can be constructed from linear combinations of the $(C)$, $(D)$, $(E)$, $(G)$ pieces, and the $(C)$, $(E)$, $(G)$ pieces. These conditions mean\footnote{We note that our $c^\text{In}_C$ coefficient differs from the expression given in equation~(185) of reference~\cite{Dolan:2023enf}. This is due to an alternative choice for the homogeneous part of the scalar $y$; we give more details in appendix~\ref{app:completion-details}.}:
    \begin{equation}
        \begin{aligned}
            c^{\rm In}_C =&\, r_+^2\left[-2M\,\Delta c_D + a\,(r_+ - r_-)\,\Delta c_F\right], \qquad&   c^{\rm Up}_B &=0,\\[6pt]
            c^{\rm In}_E =& - M \Delta c_D, &   c^{\rm Up}_D &=0,\\
            c^{\rm In}_G =& - a \Delta c_D - \frac{r_+(r_+-r_-)^2}{r_++r_-}\Delta c_F, &  c^{\rm Up}_F &=0. 
        \end{aligned}
        \label{eq:regularity}
    \end{equation}
    This choice results in a boundary-regular metric perturbation in Lorenz gauge that is analogous to the Berndtson solution in the Schwarzschild case \cite{Berndtson:2007gsc}. Reference~\cite{Leather:2026gnc} describes a standard procedure for applying a mass and angular-momentum shift to a Berndtson-type solution to obtain a metric perturbation which can be used in \emph{second-order} self-force calculations.
This leaves us needing to fit $\Delta c_{\Lambda}$ for $\Lambda\in\{B,C,D,F\}$, as well as weighting coefficients $c^{\rm Up/In}_l$ for the scalar modes \eqref{eq:Phi-static} for each $l$ mode. The $s=2$ and trace pieces are fixed by their sourced behaviour.
In the setup of reference~\cite{Dolan:2023enf}, this was done by imposing continuity at the particle worldline. This is not trivial for generic orbits. Instead, what we do is to sample the continuity violation of an $(l,m=0)$ mode without static contributions over a libration. This tells us what the jump in the static metric perturbation must be to achieve continuity in the full perturbation. The continuity violation can be written as
\begin{equation}
    \Delta h^{l}_{(i)}(t) = \sum_{\omega\neq 0} \left(h_{(i)}^{\text{Up, }lmnk}(r_p(t)) - h_{(i)}^{\text{In, }lmnk}(r_p(t))\right)e^{-i \omega_{mnk} t} \,.
\end{equation}
Figure~\ref{fig:m0_jumps} gives an example of this continuity violation.

We extend the homogeneous static metric into the libration region \textit{via} extended homogeneous solutions,
that is
\begin{equation}
    h_{(i)}^{l,\,s=2}(t,r_p(t)) = \Theta[r-r_p(t)]h^{l,\,s=2, \,\rm Up}_{(i)} + \Theta[r_p(t)-r]h^{l,\,s=2,\, \rm In}_{(i)}.
\end{equation}
Then we calculate time dependent jumps
\begin{equation}
    \Delta h^{s=2}_{(i)}(t) = h^{l,\,s=2,\, \rm Up}_{(i)}(r_p(t)) - h^{l,\,s=2,\, \rm In}_{(i)}(r_p(t)),
\end{equation}
and likewise for the trace and $s=0$ pieces.
Imposing continuity on the metric perturbation means that the jump in the non-static perturbation must cancel exactly with the jump in the static, gauge, and completion pieces, that is to say:
\begin{multline}\label{eq:StaticContinuity}
    \bigg[\Delta h^l_{(i)}(t)+\Delta h^{l,\, s=2}_{(i)}(t) + \Delta h^{l,\, \rm Trace}_{(i)}(t) + \sum_{\Lambda={E,G}}\Delta c_\Lambda h_{(i)}^{l,\,(\Lambda)}(r_p(t))\bigg]\\
    + \Delta h^{l,\,s=0}_{(i)}[c^{\rm Up/In }_{l'}](t) + \sum_{\Lambda\neq E,G}\Delta c_\Lambda h_{(i)}^{l,\,(\Lambda)}(r_p(t))=0,
\end{multline}
where the terms in the square brackets are fully determined, and the leftover terms include unconstrained parameters. We can fit the unknown coefficients by sampling equation~\eqref{eq:StaticContinuity} at $N_t$ evenly spaced times over a radial period, $T_r$. We construct a linear system
\begin{equation}\label{eq:OneBlock}
    \textbf{M}^l_{(i)} \textbf{c} - \textbf{b}^l_{(i)} =0
\end{equation}
where $\textbf{M}^l_{(i)}$ is a $N_t \times [4 + 2(l_{\rm trunc} +1)]$ matrix whose coefficients are determined from the homogeneous fields of the scalar field and completion pieces. The vector $\textbf{b}^l_{(i)}$ has $N_t$ components which are obtained from the non-static, $s=2$, trace, and known completion contributions. Finally, 
\begin{equation}
    \textbf{c}= \{\Delta c_B,\Delta c_C,\Delta c_D,\Delta c_F, c^\text{Up}_{l'=0},c^\text{In}_{l'=0},\ldots ,c^\text{Up}_{l'=l_\text{trunc}},c^\text{In}_{l'=l_\text{trunc}}\}
\end{equation}
is the vector of unknowns to be fitted. Equation~\eqref{eq:OneBlock} alone does not fit all of the coefficients, as it neglects coupling between $l$-modes. To include all of the relevant $l$-mode information we build a larger system:
\begin{equation}
    \begin{pmatrix}
        \textbf{M}^0_{(i)}\\
        \textbf{M}^1_{(i)}\\
        \vdots\\
        \textbf{M}^{l_{\rm trunc}}_{(i)}\\
    \end{pmatrix}   
    \textbf{c} = 
    \begin{pmatrix}
        \textbf{b}^0_{(i)}\\
        \textbf{b}^1_{(i)}\\
        \vdots\\
        \textbf{b}^{l_{\rm trunc}}_{(i)}\\
    \end{pmatrix} 
\end{equation}
Finally, we can include information from more than one metric component at a time, by repeating the same trick. In practice, it is enough to use $N_{(i)}<10$ metric components in the fit and hold some back as checks.
Thus, the matrix equation above has $N = N_{(i)} \times (l_{\rm trunc}+1) \times N_t$ rows. Our results have used $H_{(1)}$ and $H_{(3)}$, so $N_{(i)}=2$. %
The super $\textbf{M}$ matrix is ill-conditioned if the matrix is taken to be square. In practice, we make sure that the system is overdetermined, i.e. $N> 4 + 2(l_{\rm trunc}+1)$, by choosing $N_t$ to be as large as we want.

Figure~\ref{fig:m0_jumps} shows the ``Up'' and ``In'' fields at the particle worldline as a function of time, with and without the fitted static ($\omega =0$) pieces. It includes behaviour from a component that was included in the fit, and one which was withheld. Both cases show that the $l=2$, $m=0$ field has been made continuous up to numerical error.

\subsection{Implementation}\label{sec:Implementation}

We have developed two separate numerical codes for this work. The first is  a \texttt{Mathematica} code, built off the \texttt{Black Hole Perturbation Toolkit}. That code used the built-in Teukolsky integrators to solve the compactly-sourced fields, and implemented the $\kappa$-solver, as described in Appendix~\ref{app:kappa_procedure}.

Our second implementation is a port of the previous \texttt{Mathematica} code, and the \texttt{Black Hole Perturbation Toolkit} functions it relied on, into Julia. This code development was accelerated using the AI model Claude, specifically the \texttt{Opus 5.5} and \texttt{Fable 5.2} models~\cite{Claude2026}. This included a Taylor ODE solver to solve the homogeneous Teukolsky equation for all spin weights, spheroidal harmonics evaluated as an expansion in spherical harmonics (see equation~\eqref{eq:spherical expansion} or reference~\cite{Hughes:1999bq}), and trapezoidal rule integrators to calculate the Teukolsky amplitudes. Extended precision was implemented using the \texttt{MultiFloats.jl} package, resorting to the \texttt{Arb} library for special functions with no \texttt{MultiFloats} implementation. The Julia code was tested function-by-function, mode-by-mode and orbit-by-orbit against the \texttt{Mathematica Toolkit} (and \texttt{pybhpt} for the Weyl scalars and scalar fields). The Julia code was used to produce all of the data for this paper.

Initially, the radial data for each field (and its derivatives) were stored on an evenly spaced grid of points around the libration region. The metric perturbation was then constructed on the same grid, as described at the start of this section. This approach was tractable for circular orbits, but for generic orbits the metric-perturbation data grids quickly add up to tens of gigabytes. In order to reduce the file sizes, we save the field amplitudes, the homogeneous solution and its first radial derivative, at the edges of the domain of interest. We can then quickly integrate the homogeneous solutions from these points, rather than integrating in from the large-$r$ asymptotic expansions. This cuts the storage requirements from tens of gigabytes to a fraction of a gigabyte. This approach is slower for follow-on calculations, but much more accurate than interpolating over a grid of data points.

We batch the Teukolsky work in $m$-modes. For each $m$-mode, we choose a maximum spheroidal $\ell$ value, high enough that the top metric spherical $l$ mode is not polluted by truncation in the spheroidal-spherical projection. In this work, we want about 20 clean $l$ modes, so we have chosen $l_\text{max}=40$. This value is slightly excessive, but pushing to these higher modes helped to expose instabilities and inaccuracies in our numerics. To determine the number of $nk$ needed, we choose the highest $l$-mode of the metric that we want to be accurate, and set a convergence threshold, typically $10^{-8}$ for that mode. We reconstruct that $l$ mode of the metric at the edge of it's range of validity, i.e. the ``Up'' solution is constructed at the lower end of the libration region, $r_\text{min}$, and \textit{vice versa}. We start by calculating batches of small $nk$ modes, and search out until we have converged to the desired threshold. To tame cancellations in the reconstruction procedure we use \texttt{Float64x2} precision for a first pass, with \texttt{Float64x3} used for low $\omega$ modes, and for the $\chi$ field amplitudes.

That data is then pulled from the HPC cluster, and reassembled locally into metric perturbations (or, as we shall see in sections~\ref{sec:SF} and \ref{sec:redshift}, into the self-force and redshift).

\section{Validation}\label{sec:validation}

To validate the implementation, we examined the continuity and radial jumps of the $lm$ modes of the metric perturbation at the worldline position, and (the numerical violations of) the Lorenz-gauge condition $Z_\mu = 0$.

\subsection{Continuity of the metric perturbation}
\begin{figure}
	\centering
	\includegraphics[width=\textwidth]{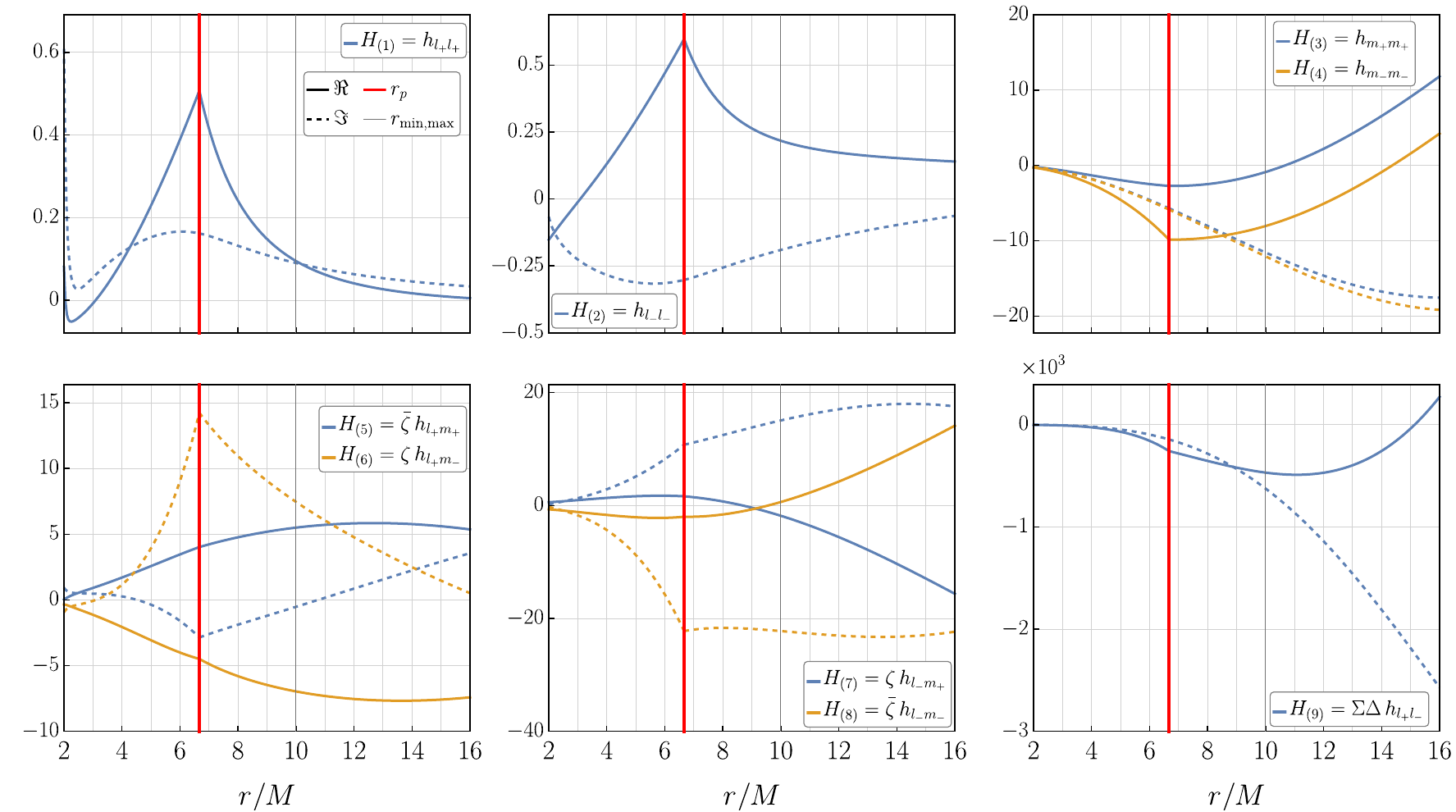}
	\caption{Components for the metric perturbation with $a=0.6M$, $p=8M$, $e=0.2$ and $x = 0.8$. The real (solid) and imaginary parts (dashed) of the $l=2$, $m=2$ mode of each component of the metric perturbation, summed over $|n|,|k|\leq 15$. Only the time-radial behaviour is included, i.e. $h^{lm}_{(i)}(t,r)$. Each component is plotted as a snapshot at $\lambda=0$, and we can see that each component is continuous at $r_p(\lambda)$, denoted by the red line. The heavy grey lines show the edges of the libration region. One of them is covered by the red line.}
	\label{fig:components_e.2}
\end{figure}

\begin{figure}
    \centering
    \includegraphics[width=1\linewidth]{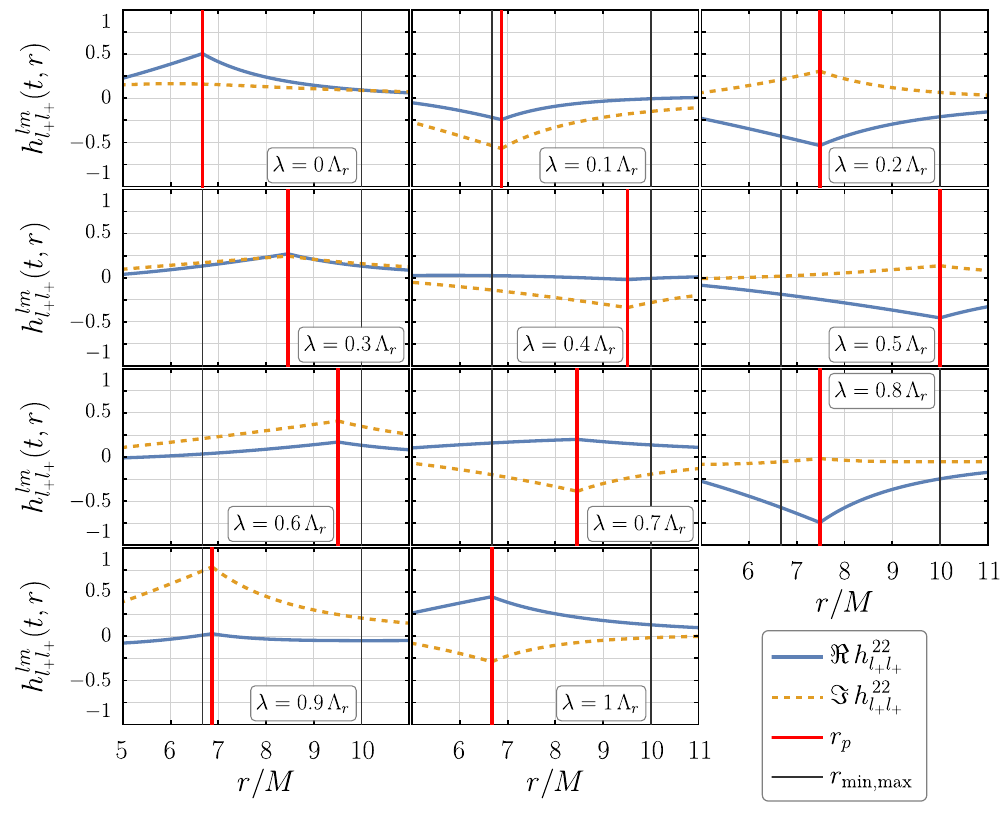}
    \caption{Snapshots of the $h_{l_+l_+}^{l=2,m=2}(t_p(\lambda),r)$ component of the metric perturbation over a radial libration, $\lambda \in [0,\Lambda_r]$. This example is a metric perturbation sourced by a geodesic with parameters $a = 0.6M$, $p=8M$, $e = 0.2$, $x = 0.8$. The real (solid blue) and imaginary (dashed yellow) parts of the metric perturbation are plotted around the libration in each snapshot. The particle location $r_p(\lambda)$ is displayed as a vertical red line. The edges of the libration region are marked by thick grey lines at $r= 20M/3$, and $r=10M$. In each snapshot we can see that the metric perturbation is continuous at the particle worldline. In this plot we have summed over the $|n|\leq 15$, $|k|\leq 15$ modes. This is enough for the plot to look continuous by eye, but precise calculations require many more modes (see Fig.~\ref{fig:cont_error_e.1} and Fig.~\ref{fig:cont_error_e.2}).} 
    \label{fig:continuity_e.2x.8}
\end{figure}

First examples of numerical results for the metric perturbation are shown in figures~\ref{fig:components_e.2} and \ref{fig:continuity_e.2x.8}.
In Lorenz gauge, the $lm$ spin-weighted spherical modes of the metric perturbation are continuous at the worldline, that is, $ [h_{(i),lm}](t) = 0$ $\forall \; t$, where
\begin{equation}
    [h_{(i),lm}](t) \equiv h_{(i),lm}^{\rm Up}(t,r_p(t)) - h_{(i),lm}^{\rm In}(t,r_p(t)) . 
\end{equation}
In reference~\cite{Dolan:2023enf} the authors leveraged this behaviour to find the amplitudes of certain spin-1 and spin-0 Teukolsky scalars (specifically, $\phi_{0/2}$ and $\chi$) even without knowledge of a sourced equation. In section~\ref{sec:static} we adapt this trick to model the static and completion behaviour of the metric perturbation. For non-resonant orbits, only the $m=0$ sector contains static modes. For all $m\neq0$ modes, we do not need to use continuity to determine unknown coefficients. Instead, we can use continuity as a strong consistency check on our results. While developing this method, we have found that even a small error typically propagates to ruin continuity, so this check is a reliable indicator that all pieces have been correctly calculated.

\begin{figure}
    \centering
    \includegraphics[width=1\linewidth]{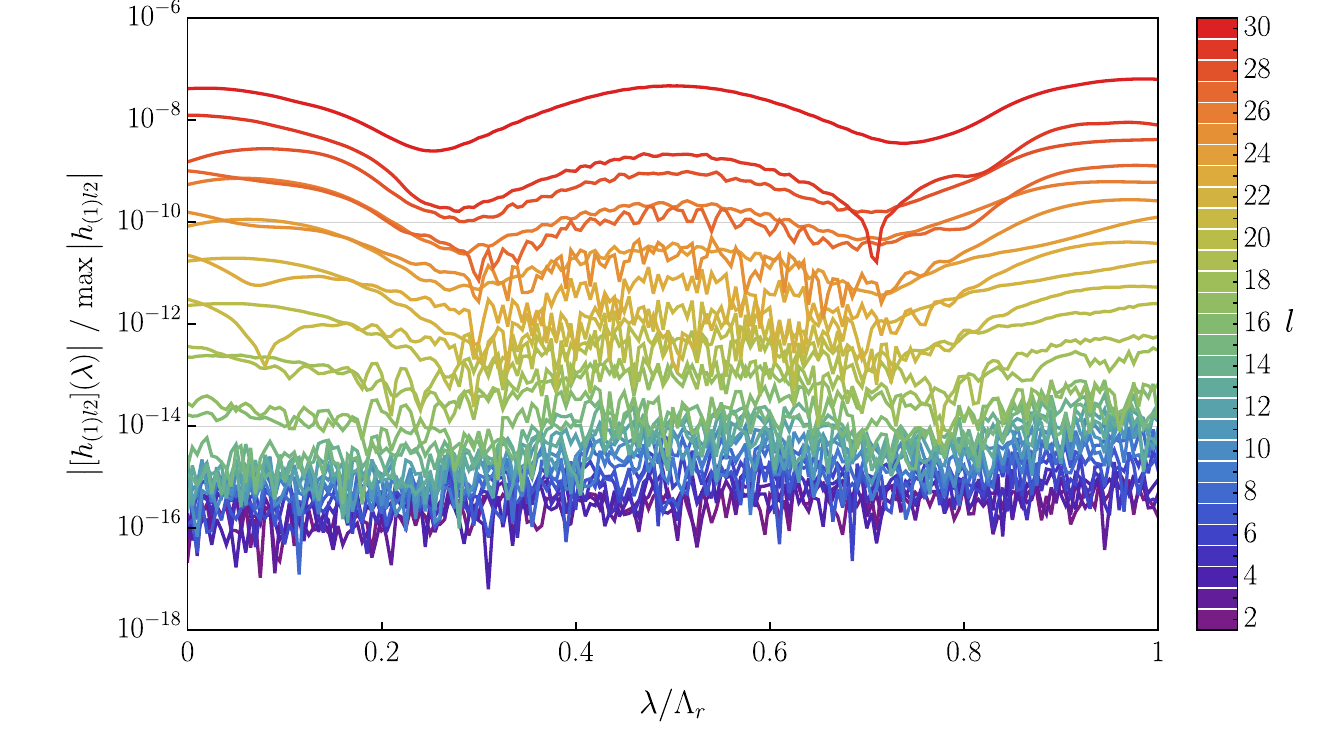}
    \caption{The difference in the ``Up'' and ``In'' fields at the particle relative to the maximum value of the field, shown on a log scale as a function of Mino time. Here we picked a generic orbit with $a = 0.6M$, $p=8M$, $e = 0.1$, $x = 0.9$, and we sum over $-26<n<27$, $-32<k<30$.    
    The difference is plotted over one radial libration. Each line on the plot is the difference in one spherical $l$-mode of the $m=2$ mode of the $h_{l_+l_+}$ component of the metric perturbation. The lowest mode ($l=2$, plotted in purple), maintains a steady error between $\approx 10^{-16}- 10^{-14}$ over a libration. The error in the higher modes get worse as large-$l$ cancellations become significant, and high $nk$ modes become more relevant. Higher mode content also tends to need to be computed at higher working precision. The modes near the $l$-mode truncation are polluted as they lack information from higher modes through the spheroidal-spherical projection.}
    \label{fig:cont_error_e.1}
\end{figure}

\begin{figure}
    \centering
    \includegraphics[width=1\linewidth]{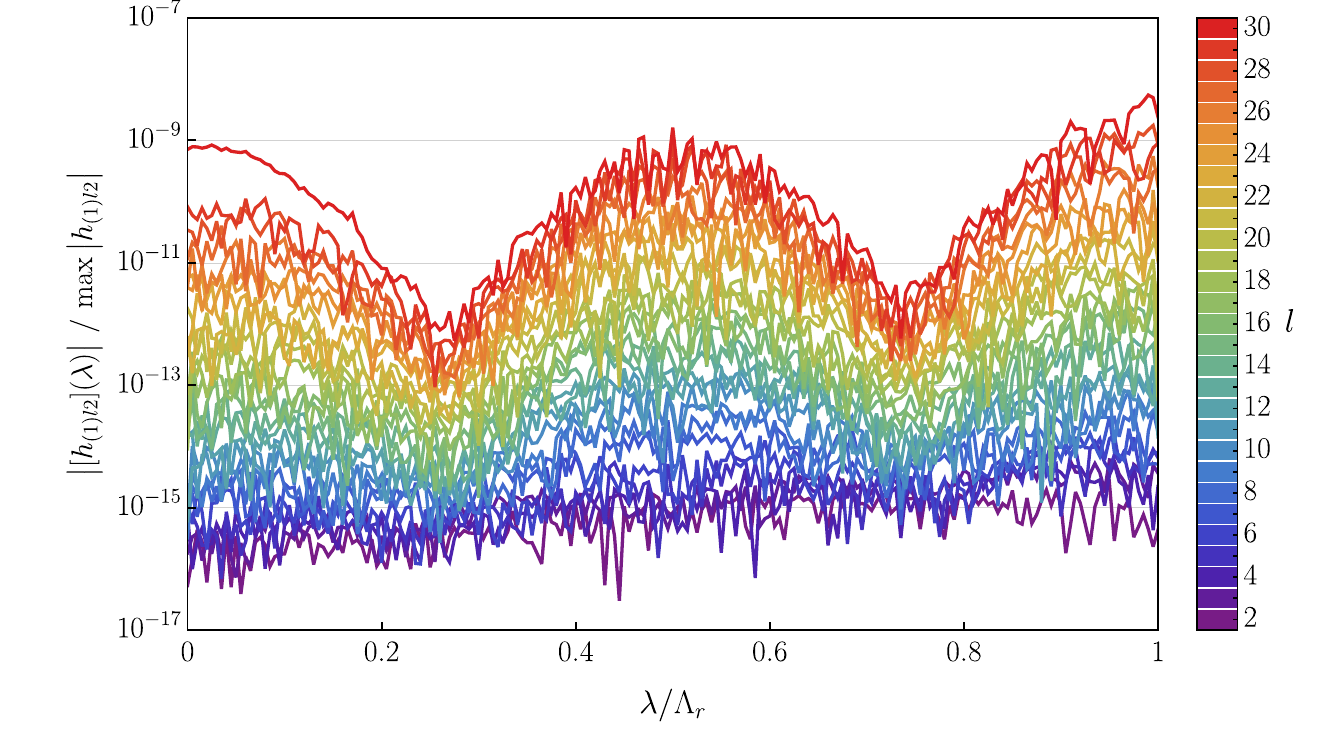}
    \caption{The (normalised) difference in the ``Up'' and ``In'' fields at the particle, as in figure~\ref{fig:cont_error_e.1}, but now for more eccentric orbit with parameters $a = 0.6M$, $p=8M$, $e = 0.2$, $x = 0.8$, and extending the sums to larger values ($-56<n<59$ and $-42<k<39$) to handle the higher eccentricity and inclination.}
    \label{fig:cont_error_e.2}
\end{figure}

In figure~\ref{fig:components_e.2} we show that all the components of the metric perturbation are continuous at the particle position at a snapshot in time. In figure~\ref{fig:continuity_e.2x.8} we focus on the $h_{l_+l_+}$ component of the metric perturbation, and show that it is continuous at multiple times of a radial period. Figures~\ref{fig:cont_error_e.1} and~\ref{fig:cont_error_e.2} show the relative error between the ``Up'' and ``In'' solutions at the worldline as a function of Mino time.

 The low $l$-modes display the smallest error over a libration. At large $l$, two effects contribute to polluting the continuity check. Firstly, the projection to spherical modes from spheroidal modes involves infinite coupling, in principle. The strength of this coupling falls off exponentially, but the last few modes will always be incomplete, especially near the particle where the $l$-mode sum converges slowly. Secondly, large cancellations occur in the reconstruction procedure, between the fields of different spin weights. The AAB solution for the metric perturbation features large jumps near the particle, and the $s=0$ and $s=1$ gauge terms must cancel these out in order to reach Lorenz gauge. This cancellation leads to the loss of digits of precision, and it is especially bad for large-$l$ and low-frequency modes.

\subsection{Jumps in the radial derivative}
The radial derivative is not continuous at the particle, as is clear from figures~\ref{fig:components_e.2} and \ref{fig:continuity_e.2x.8}. The value of the jump in the derivative across the worldline can be deduced directly from the Lorenz-gauge field equations. Following the approach of section (3.4) of reference~\cite{Dolan:2023enf}, but dropping any assumptions related to circular orbits, leads to expressions for the jumps in closed form. For example, the jump for an $lm$ mode of the $h_{l_+l_+}$ component is
\begin{equation}\label{eq:drjump1}
    [\partial_rh_{l_+l_+}^{lm}] = P(t)(u_{l_+})^2 \bar{Y}_{l m}(\theta_p,\phi_p),
\end{equation}
where $u_{l_+} \equiv u_\mu l^\mu_{+}$, and the prime denotes differentiation with respect to coordinate time, that is, $r'_p = \dd r_p/\dd t = \dot{r}_p/u^t$, and 
\begin{equation}\label{eq:P_def}
    P(t) := -\frac{16\pi \mu}{u^t\left(\Delta_p - (r^\prime_p)^2[(r_p^2+a^2)^2/\Delta_p - a^2\sin^2\theta_p]\right)}.
\end{equation}
This clearly reduces to equation (127) of reference~\cite{Dolan:2023enf} in the circular limit. The rest of the jumps are given in Appendix~\ref{app:jumps}.

\begin{figure}
    \centering
    \includegraphics[width=0.9\linewidth]{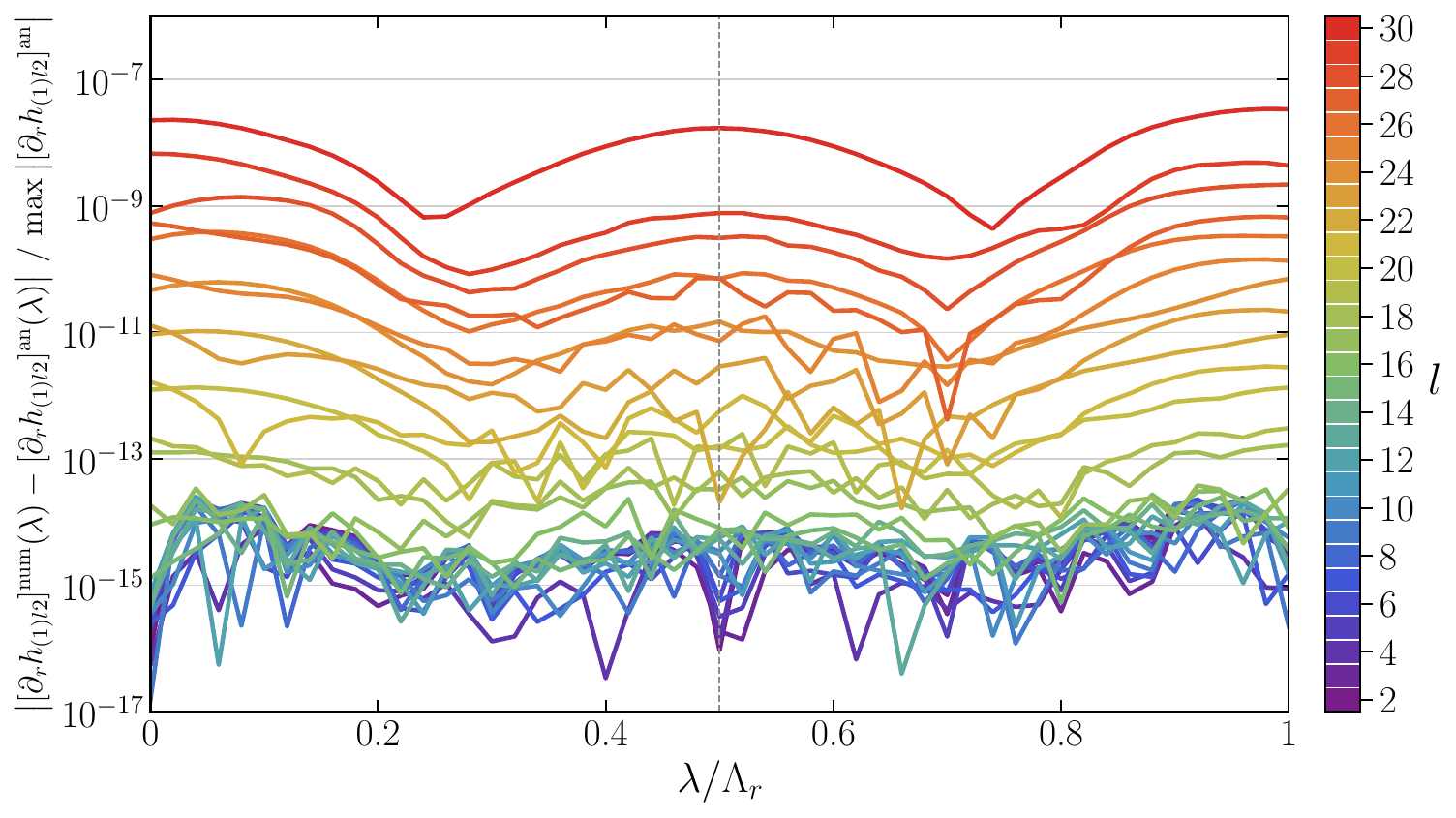}
    \caption{Testing the jump in the radial derivative. The orbital parameters match those in figure~\ref{fig:cont_error_e.1}. We consider the same metric component $h_{(1)l2}$ (that is, the $m=2$ $\ell$ modes of $h_{l_+l_+}$), and the same mode sum is performed. The difference shown is between the jump in the radial derivative calculated analytically, using equation~\eqref{eq:drjump1}, and numerically, weighted by the maximum value the analytical jump takes over an orbit. As in the previous plots, we see nice agreement for the low $l$-modes, with the higher modes getting steadily worse.}
    \label{fig:derivative_jump_e.1}
\end{figure}

\begin{figure}
    \centering
    \includegraphics[width=0.9\linewidth]{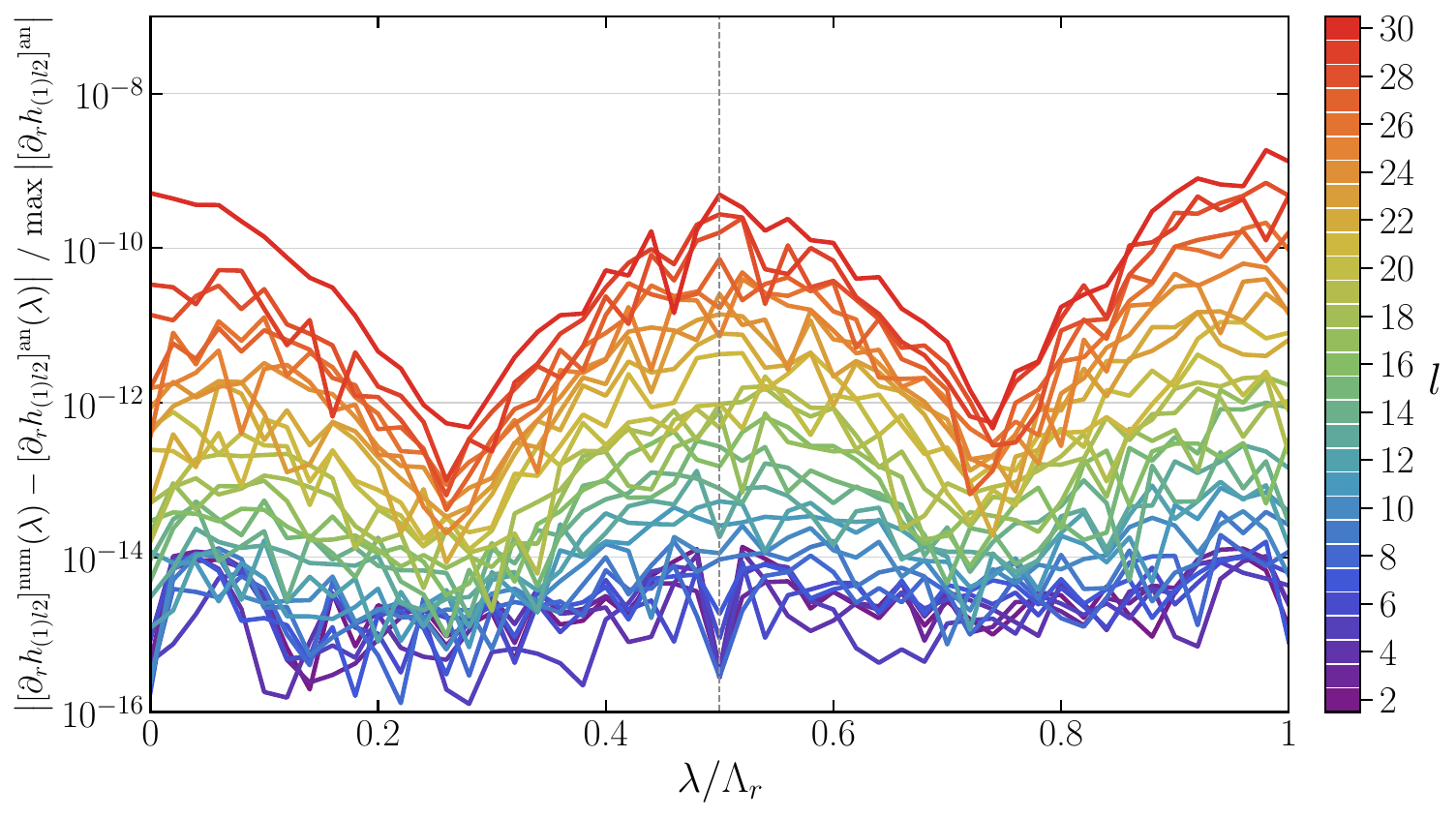}
    \caption{Testing the jump in the radial derivative at higher eccentricity. The quantity shown is described in figure~\ref{fig:derivative_jump_e.1} and the parameters are as specified in figure~\ref{fig:cont_error_e.2}.}
    \label{fig:derivative_jump_e.2}
\end{figure}

We validated our data by comparing the jump in the radial derivative obtained numerically with these analytically-derived expressions. Figures \ref{fig:derivative_jump_e.1} and~\ref{fig:derivative_jump_e.2} show sample results, verifying that the numerical difference remains acceptably small.

The limiting factors in this calculation are the number of $\ell nk$-modes computed to go into the spheroidal-spherical projection, and the high precision required to accurately resolve high $\ell$-modes.

\subsection{The Lorenz-gauge condition}
Another important consistency check is showing directly the reconstructed metric does in fact satisfy the Lorenz gauge condition, that is:
$
	Z_\mu = \nabla^\nu \hat h_{\mu\nu} = 0,
$
We can construct $Z_\mu$ summing over all the $lmnk$ modes that we calculate across the domain. Very near the particle, the slow convergence of the $l$-mode sum conspires to ruin the check; here, whatever $l_\text{trunc}$ we choose, the partially-summed gauge vector includes large terms that need the $l_\text{trunc} + 1$ mode to cancel it. To avoid this, we reproject the partially summed $Z_\mu$ onto spin-weighted spherical harmonics: 
\begin{equation}\label{eq:Z_decomp}
	Z_\mu^{lm} =\oint Z_\mu \;\tensor[_{s}]{\bar{Y}}{_{lm}} \dd \Omega.
\end{equation}
The low $l$-mode content of $Z^{lm}_\mu$ is well converged, as it couples weakly to modes near $l_\text{trunc}$. Then we can verify that the gauge condition is satisfied at the level of $lm$ modes.
\begin{figure}
    \centering
    \includegraphics[width=1\linewidth]{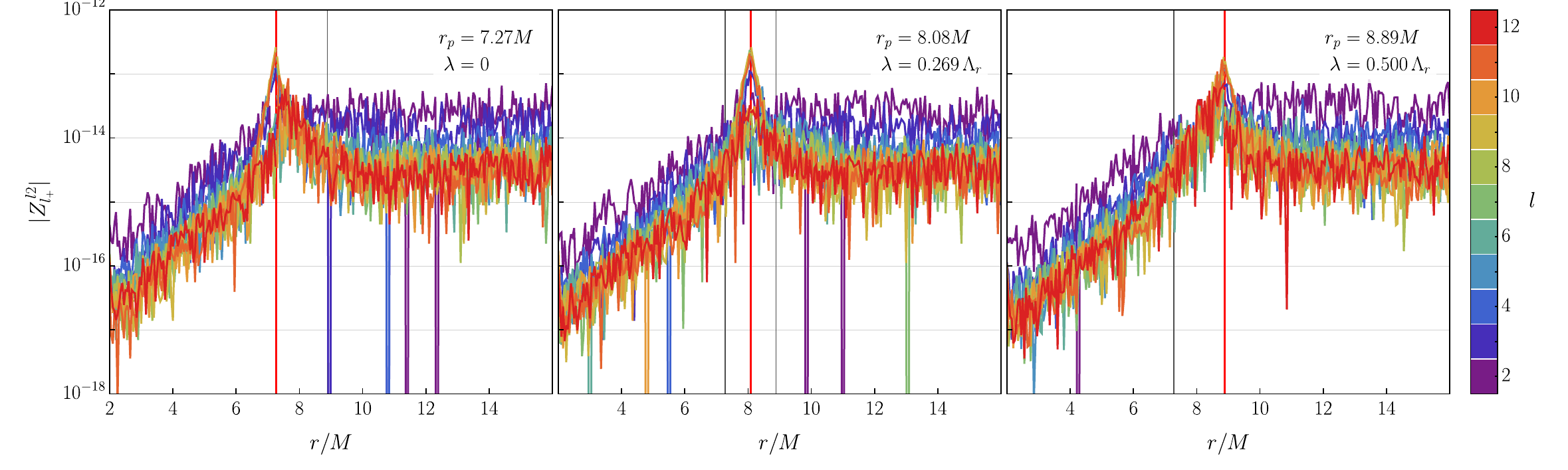}
    \caption{Numerical violation of the Lorenz-gauge condition. The plots show the $2\leq l \leq 12$, $m=2$ modes of the $l_+$ component of the Lorenz gauge vector, $Z_{l_+}$. The $lm$ modes are obtained by numerically evaluating equation~\eqref{eq:Z_decomp}. The vector is computed here for the orbit with parameters $a = 0.6M$, $p=8M$, $e = 0.1$, $x = 0.9$. Each subplot is taken at a different Mino time snapshot, one at $r_p=\{r_\text{min},(r_\text{max}+r_\text{min})/2,r_\text{max} \}$.}
    \label{fig:LorenzVectorCheck_e.1}
\end{figure}

\begin{figure}
    \centering
    \includegraphics[width=1\linewidth]{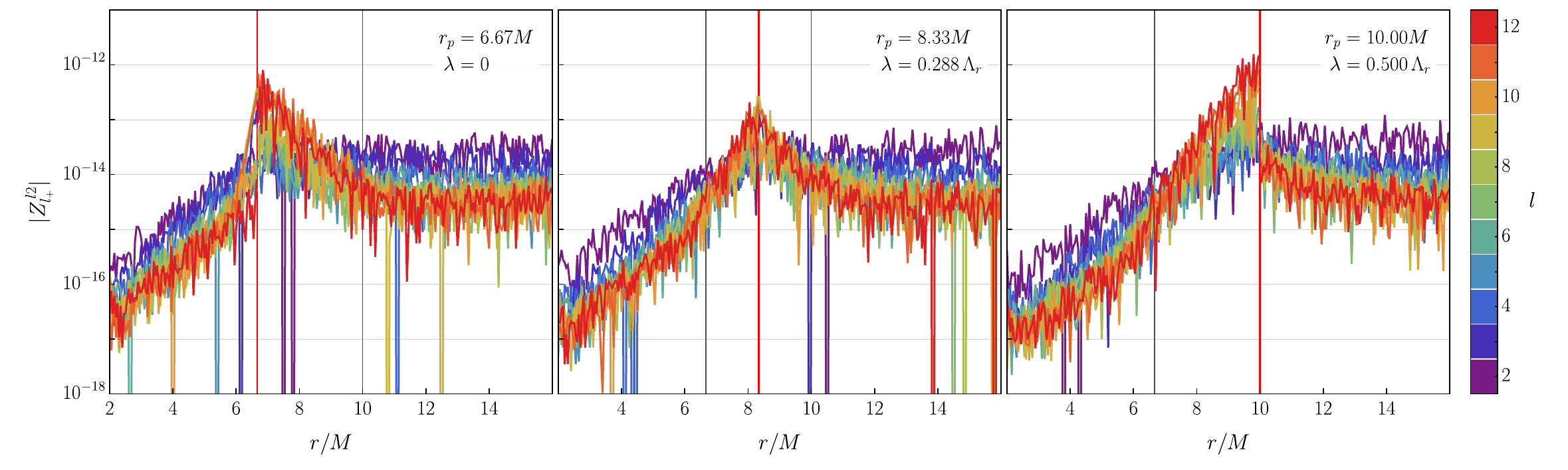}
    \caption{The same plot as~\ref{fig:LorenzVectorCheck_e.1}, now for the orbit with parameters $a = 0.6M$, $p=8M$, $e = 0.2$, $x = 0.8$.}
    \label{fig:LorenzVectorCheck_e.2}
\end{figure}
In figures~\ref{fig:LorenzVectorCheck_e.1} and ~\ref{fig:LorenzVectorCheck_e.2} we plot the Lorenz vector up to the $l=12$ mode of $m=2$ for the $l_+$ component of the Lorenz vector. We include three snapshots with the particle at the innermost edge, middle and outermost edge of the libration region. At each snapshot we can see that the Lorenz condition is satisfied to about 14 significant figures within the libration region, and more in the vacuum region.

\section{Results}\label{sec:results}

\subsection{The metric perturbation}
\begin{figure}
    \centering
    \includegraphics[width=1\linewidth]{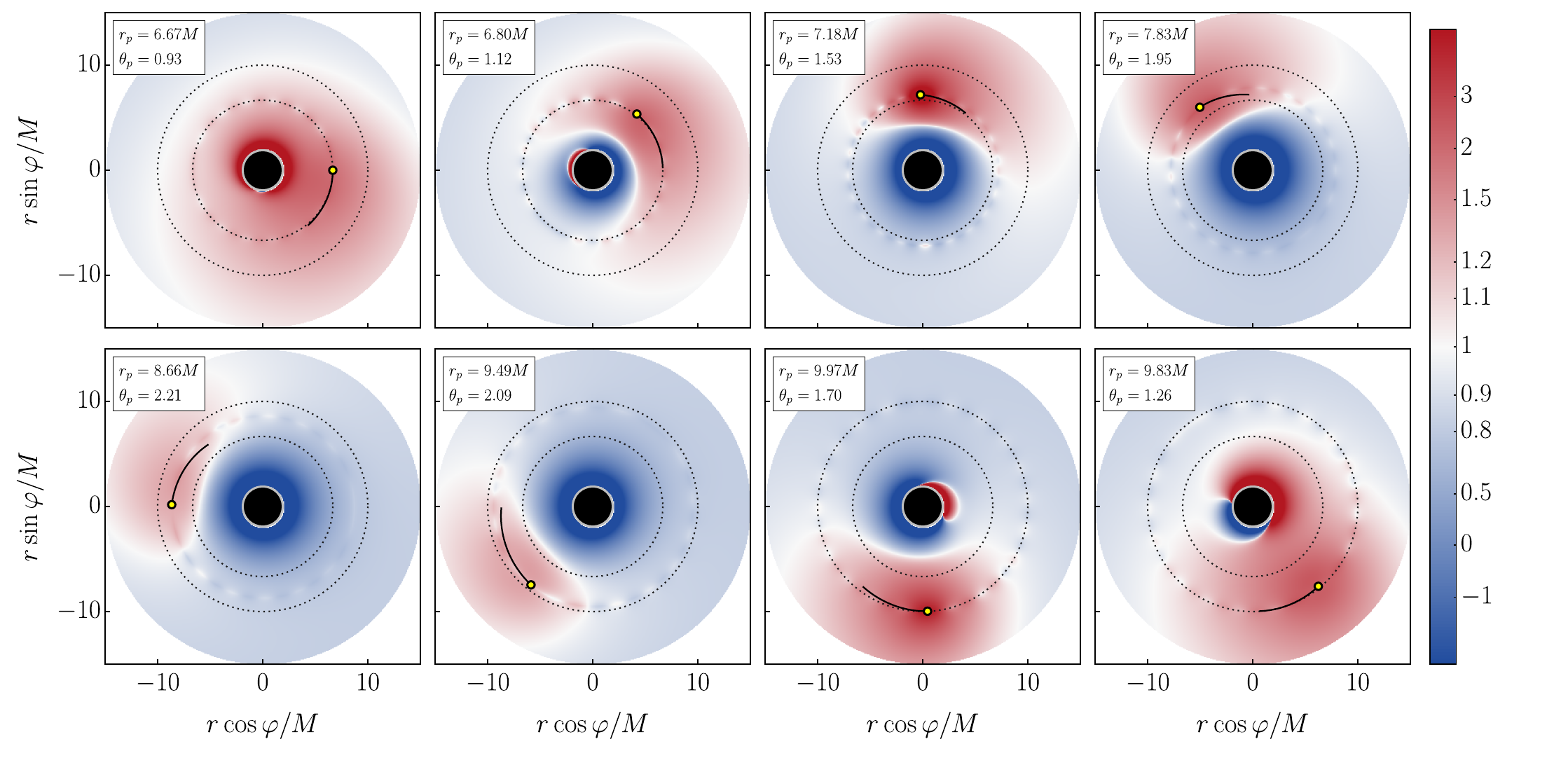}
    \caption{The $h_{l_+l_+}$ component of the metric perturbation for the orbit $a=0.6M$, $p = 8M$, $e = 0.2$, and $x = 0.8$. The plot shows the real part of the field in the equatorial plane, i.e. $\theta = \pi/2$. Darker colour corresponds to a larger amplitude, and red (blue) shading denotes a positive (negative) value. The yellow marker shows the particle position, with $\lambda = 0$ in the top left, and $\lambda=7\Lambda_\phi/8$ in the bottom right (the Mino time $\lambda$ increases in even steps as read left to right, top to bottom). The black line shows the recent trail of the particle. There is a thick, dashed circle marking the particle radius, and finer dot-dashed lines mark the edges of the libration region. The sum was taken over $0\leq m\leqq 20 $, $l\leq 20$, and all available $nk$. As expected, Gibbs ringing is apparent on the sphere defined by $r= r_p$ (see text).}
    \label{fig:rphi}
\end{figure}

\begin{figure}
    \centering
    \includegraphics[width=1\linewidth]{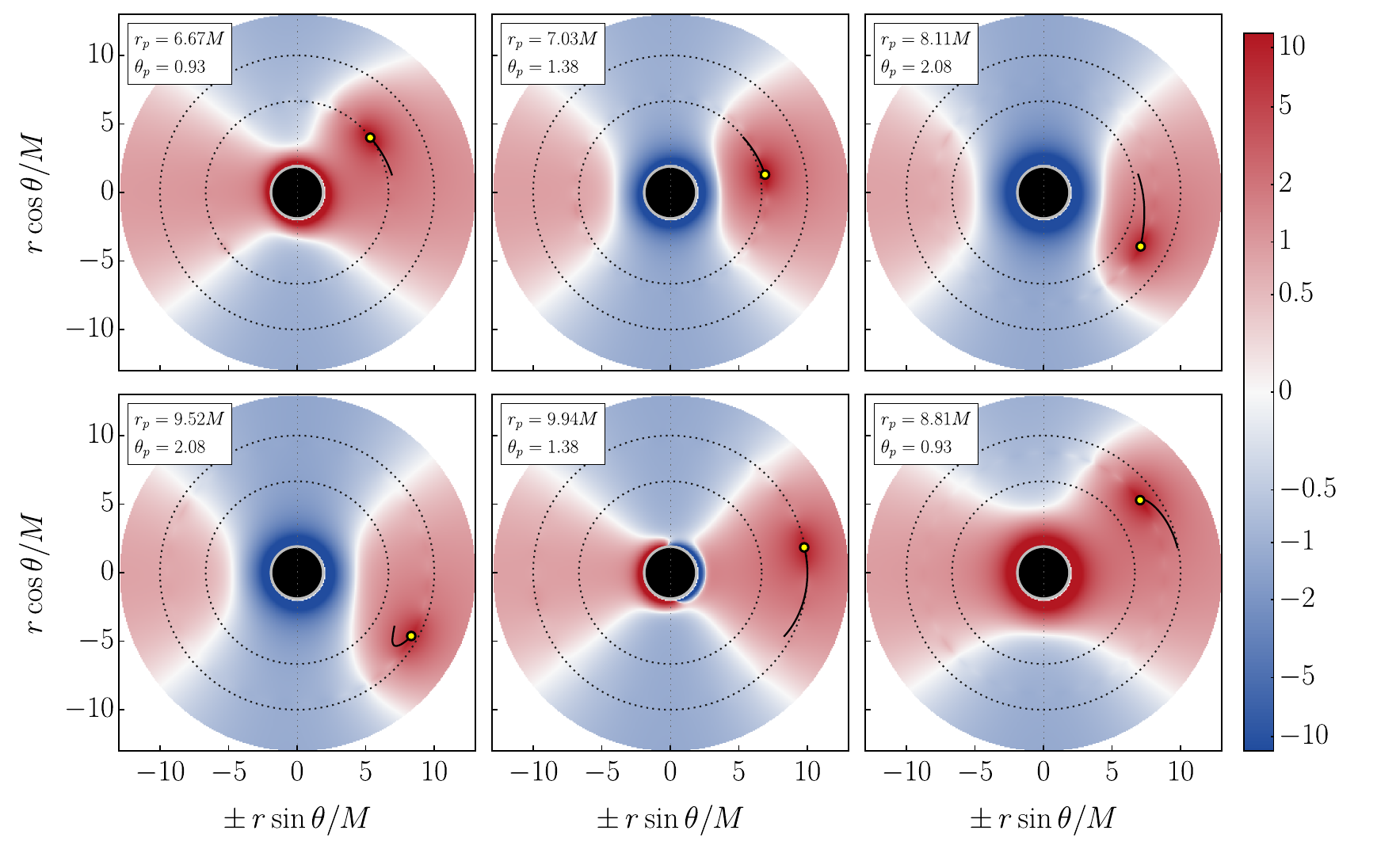}
    \caption{The $h_{l_+l_+}$ component of the metric perturbation (real part) in the $\phi = \pm\phi_p(\lambda)$ plane. The orbital parameters, and summation parameters, match those in figure \ref{fig:rphi} (see caption). The right half of each plot is the $\phi = \phi_p$ side, while the left is the $\phi = \phi_p + \pi$ side. The darker colour corresponds to a larger amplitude; red (blue) shading denotes positive (negative) values; and the marker shows the particle position (with $\lambda = 0$ in the top left, through to $\lambda=5\Lambda_\theta/6$ in the bottom right).}
    \label{fig:rtheta}
\end{figure}

Examples of $lm$-projected components of the metric perturbation were shown in figures~\ref{fig:components_e.2} and \ref{fig:continuity_e.2x.8}. To visualise the `full' metric perturbation, after summation, we examine certain slices of the 3D space by plotting the metric perturbation on 2D planes. Figures \ref{fig:rphi} and \ref{fig:rtheta} show the $h_{l_+l_+}$ component of the metric perturbation in the $(r, \phi)$ and $(r, \theta)$ planes, respectively.

In figure~\ref{fig:rphi} and \ref{fig:rtheta}, some oscillations are apparent along the radial shell defined by $r=r_p(\lambda)$. This is the Gibbs phenomenon, and it is expected. It is a result of trying to approximate a logarithmic divergence with a finite sum of modes with only a $C^0$ kink at the particle. Reference~\cite{Leather:2026gnc} describes this in more detail, and shows how to remove this behaviour using a puncture. Though a puncture for generic orbits has not yet been worked out in detail, it should be possible to obtain a similar improvement by generalising existing work.

\subsection{The self-force}\label{sec:SF}

A classic test of any self-force calculation is to show that a self-force can be accurately regularised, by subtracting (analytically known) regularisation terms \cite{Barack:1999wf} from the $l$-mode sum. The calculation of regularisation parameters is entirely independent of the metric reconstruction procedure, relying instead on expansions of the Detweiler-Whiting singular field~\cite{Detweiler:2002mi,Heffernan:2012su,Heffernan:2012vj,Heffernan:2012xlf}. This means that cross-validation is a strong check on both self-force calculations. Regularisation parameters for the self-force are given in references~\cite{Barack:2002mh,Barack:2009ux,Heffernan:2022zgc}\footnote{We use the $B_\mu$ parameter of reference~\cite{Barack:2009ux}, as it is calculated using an off-worldline extension that is numerically easier to deal with than presented in reference~\cite{Barack:2002mh}. We note, however, that there is a typo in the $A_\mu$ parameter of reference~\cite{Barack:2009ux}, so we use the corrected parameter from reference~\cite{Heffernan:2022zgc}. Explicitly, the $A_\mu$ used here is the $F_\mu[-1]$ of reference~\cite{Heffernan:2022zgc}, and uses the convention that $L=2l+1$ in line with that work.}. 

\begin{figure}
    \centering
    \includegraphics[width=1\textwidth]{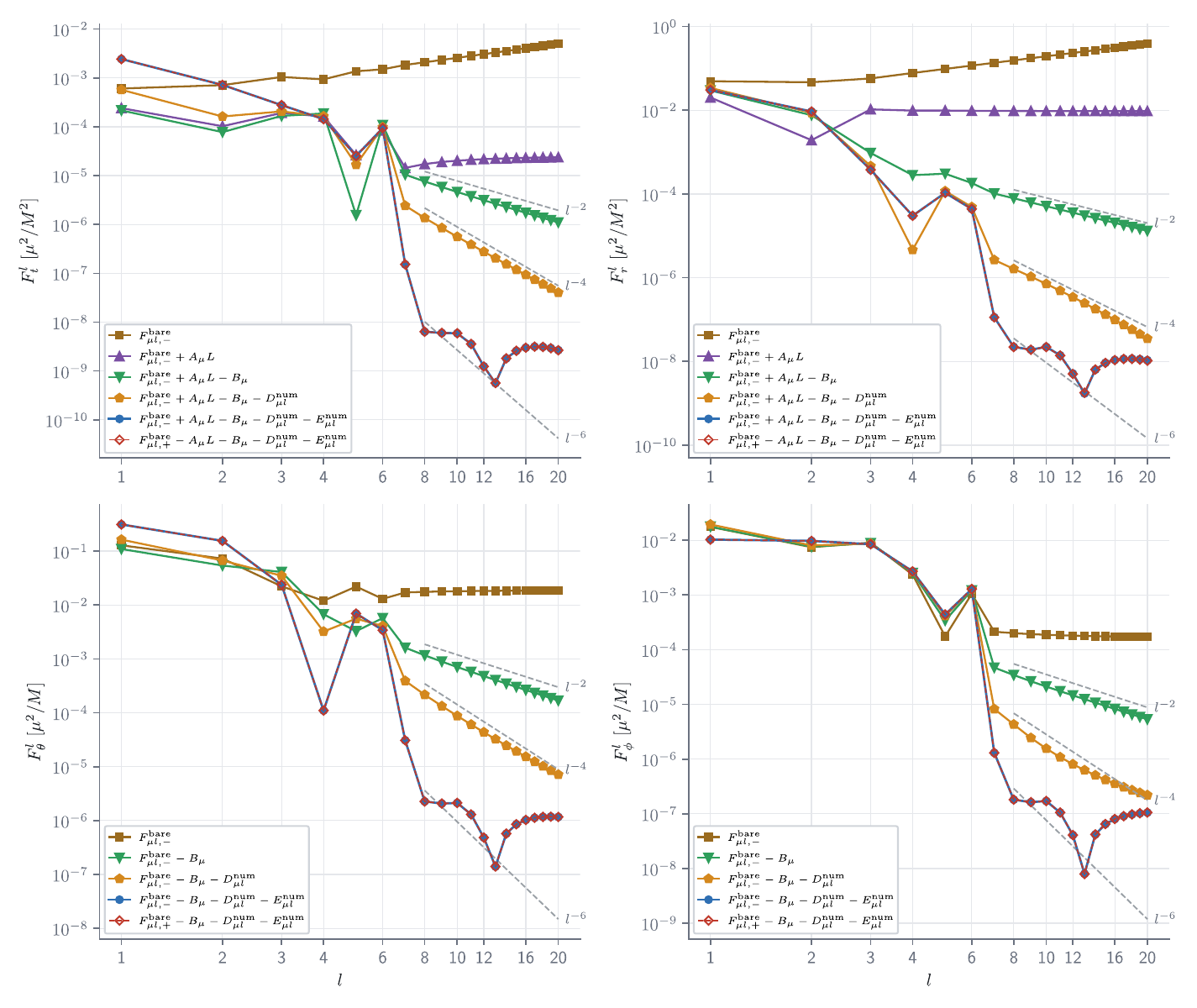}
    \caption{The $l$-modes of the self-force components $F_{\mu}$ for the orbit $a=0.6M$, $p=8M$, $e= 0.1$, $x=0.9$. These examples were generated with phases $q_r \simeq 0.6281$ and $q_\theta \simeq 2.8143$. The self-force is regularised using the Barack and Ori parameters \cite{Barack:2002mh,Barack:2009ux}, with the ``rigid'' extension of reference~\cite{vandeMeent:2017bcc}. The modes of the `bare' force (i.e.~before regularisation) are shown as brown squares; then, after subtracting successive regularisation parameters, as purple triangles, green inverted triangles, orange pentagons and blue circles. Modes are evaluated from the left-hand limit. As a check, the open red circles (coincident with the blue circles) show the regularised field as evaluated from the right-hand side. The $A$ parameter is zero for the $\theta$ and $\phi$ components of the force, which is why they have no second line. After subtracting four regularisation terms, two of which were numerically fitted ($D_\mu$ and $E_\mu$), the regularised modes reach the convergence threshold we set, at around $l=8$. In order to go further, we would need to set our convergence threshold more strictly, which would need more $nk$ modes, and possibly require going beyond quad precision.}
    \label{fig:SF_regularised_e.1}
\end{figure}

\begin{figure}
    \centering
    \includegraphics[width=1\textwidth]{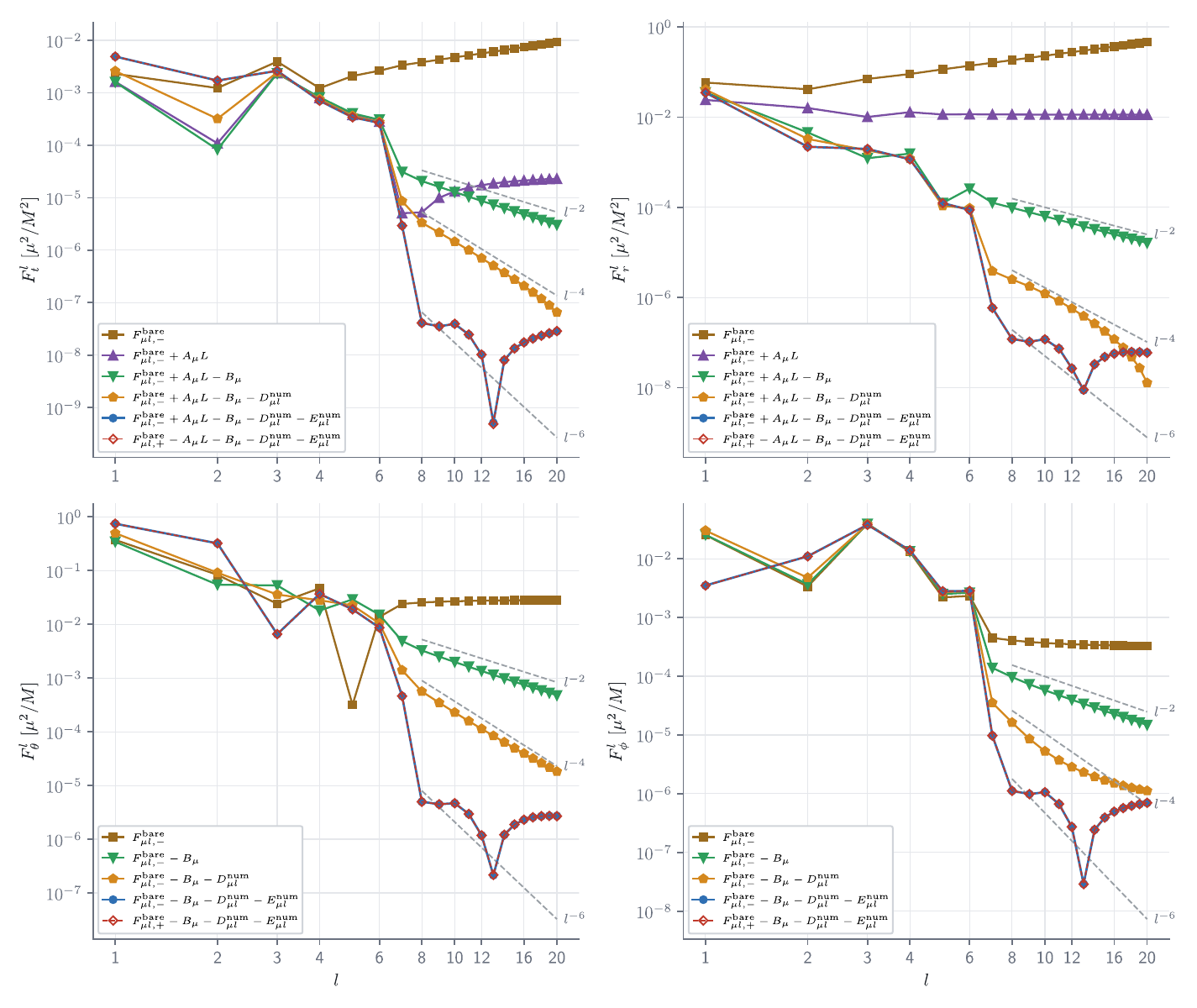}
    \caption{Similar to figure~\ref{fig:SF_regularised_e.1}. In this plot, the self-force for the orbit $a=0.6M$, $p=8M$, $e= 0.2$, $x=0.8$. These examples were generated with phases $q_r \simeq 0.521$, and $q_\theta \simeq 2.944$.}
    \label{fig:SF_regularised_e.2}
\end{figure}

The self-force is given by
\begin{equation}
	F^\mu(x_p) =\lim_{x\rightarrow x_p}\mu\, P^{\mu\alpha\beta\gamma}\,\nabla_{\alpha} h_{\beta\gamma}(x),
\end{equation}
where~\cite{vandeMeent:2017bcc}
\begin{equation}
    P^{\mu\alpha\beta\gamma} = \frac{1}{2}\left(g^{\mu\alpha}u^\beta u^\gamma - 2 g^{\mu\beta}u^\alpha u^\gamma - u^\mu u^\alpha u^\beta u^\gamma\right).
\end{equation}

We use the Barack-Ori regularisation parameters~\cite{Barack:2002mh,Barack:2009ux}, with the ``rigid'' extension of reference~\cite{vandeMeent:2017bcc}. This method extends $u^\alpha$, and the metric by giving them a fixed value on a given time slice, with the exact value determined by the value on the worldline. Our implementation mirrors that of van de Meent in the Radiation gauge case~\cite{vandeMeent:2017bcc}. We act on our metric, as reconstructed in equation~\eqref{eq:Reconstruction} with the reconstruction from section~\ref{sec:static}. Any polar derivatives of the spin-weighted spherical harmonics are replaced using the ladder operators. We always choose to move to spin weights closer to $s=0$. The remaining spin-weighted spherical harmonics are then projected onto scalar harmonics using equation (72) of reference~\cite{Nasipak:2025tby}. Just as in reference~\cite{vandeMeent:2017bcc}, any remaining $\theta$ dependence outside of the spherical harmonics is Taylor expanded in $z=\cos\theta$ about $z_p = \cos\theta_p$, and reprojected onto spherical harmonics. Keeping terms up to order $(z-z_P)^2$ is sufficiently accurate to leave the regularisation parameters unchanged. 

The regularised force is then given by
\begin{equation}\label{eq:Force_Reg}
    F^\text{Reg.}_{\mu\pm} = \sum_l (F^\text{bare}_{\mu l,\pm} \mp A_\mu L - B_\mu -C_\mu/L - \ldots) + Y_\mu
\end{equation}
where the $\pm$ denotes the force calculated from the left or right handed limit, and $L=2l+1$. The $Y_\mu$ parameter is outside of the mode-sum, and is also exactly zero for Lorenz gauge\footnote{We use $Y$ rather than the traditional $D$ to keep the naming convention consistent for the numerically fitted parameters.}.

Figures~\ref{fig:SF_regularised_e.1} and~\ref{fig:SF_regularised_e.2} show the modes of the self-force, and successful regularisation. As expected, the sum of bare modes (before regularisation) is not convergent: the bare modes of the $F_t$ and $F_r$ components diverge linearly in $l$, while the bare modes of the $F_\theta$ and $F_\phi$ components tend to a constant, as $l \rightarrow \infty$. With the $A_\mu$ term subtracted, the modes of $F_t$ and $F_r$ also tend to a constant. With $A_\mu$ and $B_\mu$ removed, and noting that $C_\mu=0$, we see $1/l^2$ convergence in the modes, which is sufficient for a convergent sum.

We do not currently have access to higher-order regularisation parameters (beyond $B_{\mu}$), but we can attempt to fit them from the data. The next parameters should scale like 
\begin{equation}
    D^\text{num}_{\mu l} = \frac{D^\text{num}_\mu}{(2l-1)(2l+3)},\quad \text{and} \quad E^\text{num}_{\mu l} = \frac{E^\text{num}_{\mu}}{(2l-3)(2l-1)(2l+3)(2l+5)}.
\end{equation}
(Note that these terms sum to zero by design.)
We fit $D_\mu^\text{num}$ and $E^\text{num}_\mu$ from $l=8$ to $l=20$ by least-squares, then apply these as in equation~\eqref{eq:Force_Reg}. Figures~\ref{fig:SF_regularised_e.1} and~\ref{fig:SF_regularised_e.2} show that by subtracting these terms improves the convergence of the mode sum. After removing two numerically-determined parameters, the modes reach the convergence threshold (for the mode data) at around $l = 8$. 

\begin{figure}
    \centering
    \includegraphics[width=1\linewidth]{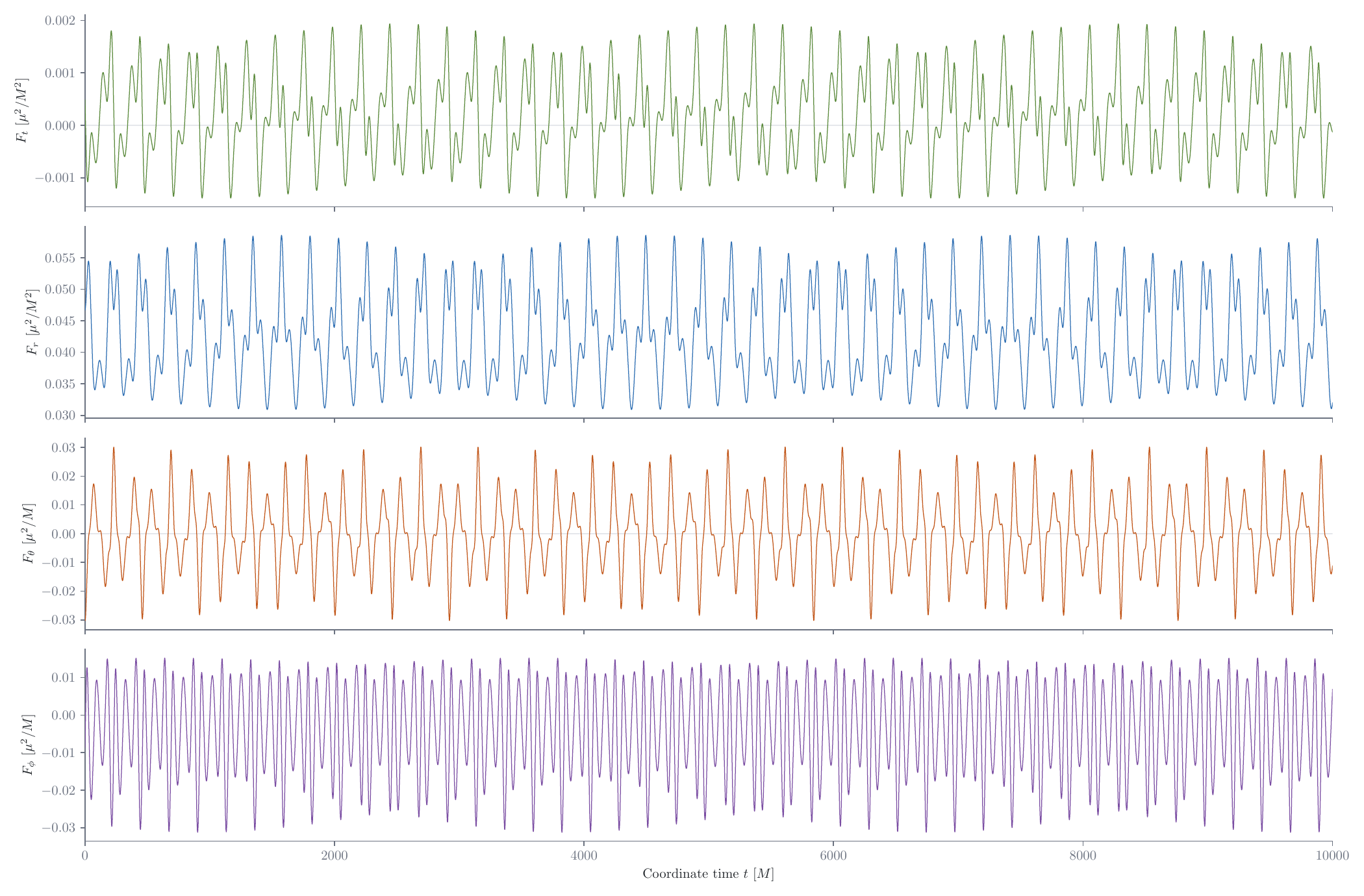}
    \caption{Each component of the self-force plotted against co-ordinate time $t$ for the $a=0.6M$, $p = 8M$, $e=0.1$, $x=0.9$ orbit. The force is biperiodic, so it never perfectly repeats.}
    \label{fig:force_vs_time_.1}
\end{figure}

\begin{figure}
    \centering
    \includegraphics[width=1\linewidth]{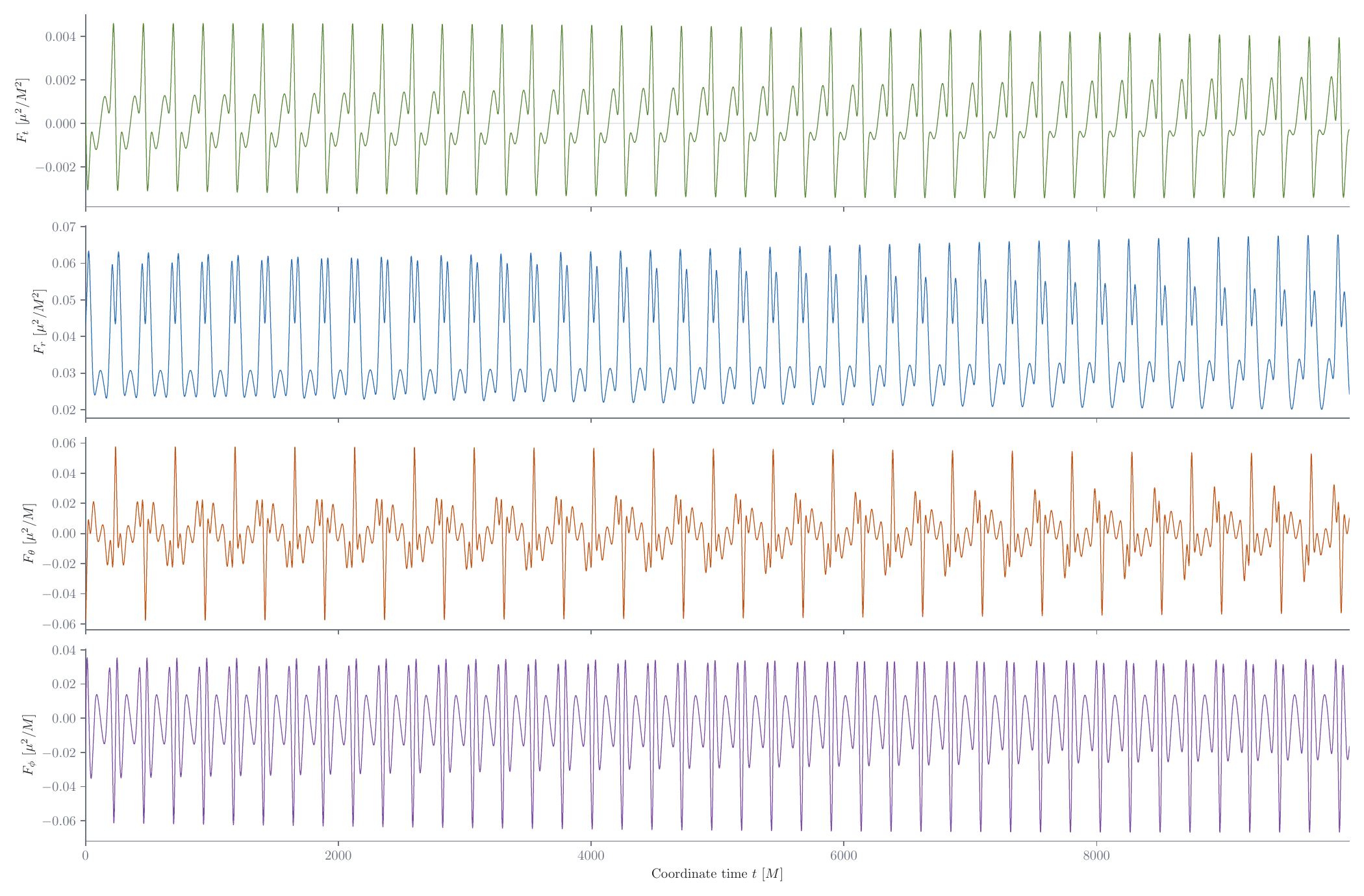}
    \caption{Each component of the self-force plotted against co-ordinate time $t$ for the $a=0.6M$, $p = 8M$, $e=0.2$, $x=0.8$ orbit. The force is biperiodic, so it never perfectly repeats; however, this orbit is near a resonance, and so it does take multiple orbits for it to become clear that it is not periodic.}
    \label{fig:force_vs_time_.2}
\end{figure}

\begin{figure}
    \centering
    \includegraphics[width=1\linewidth]{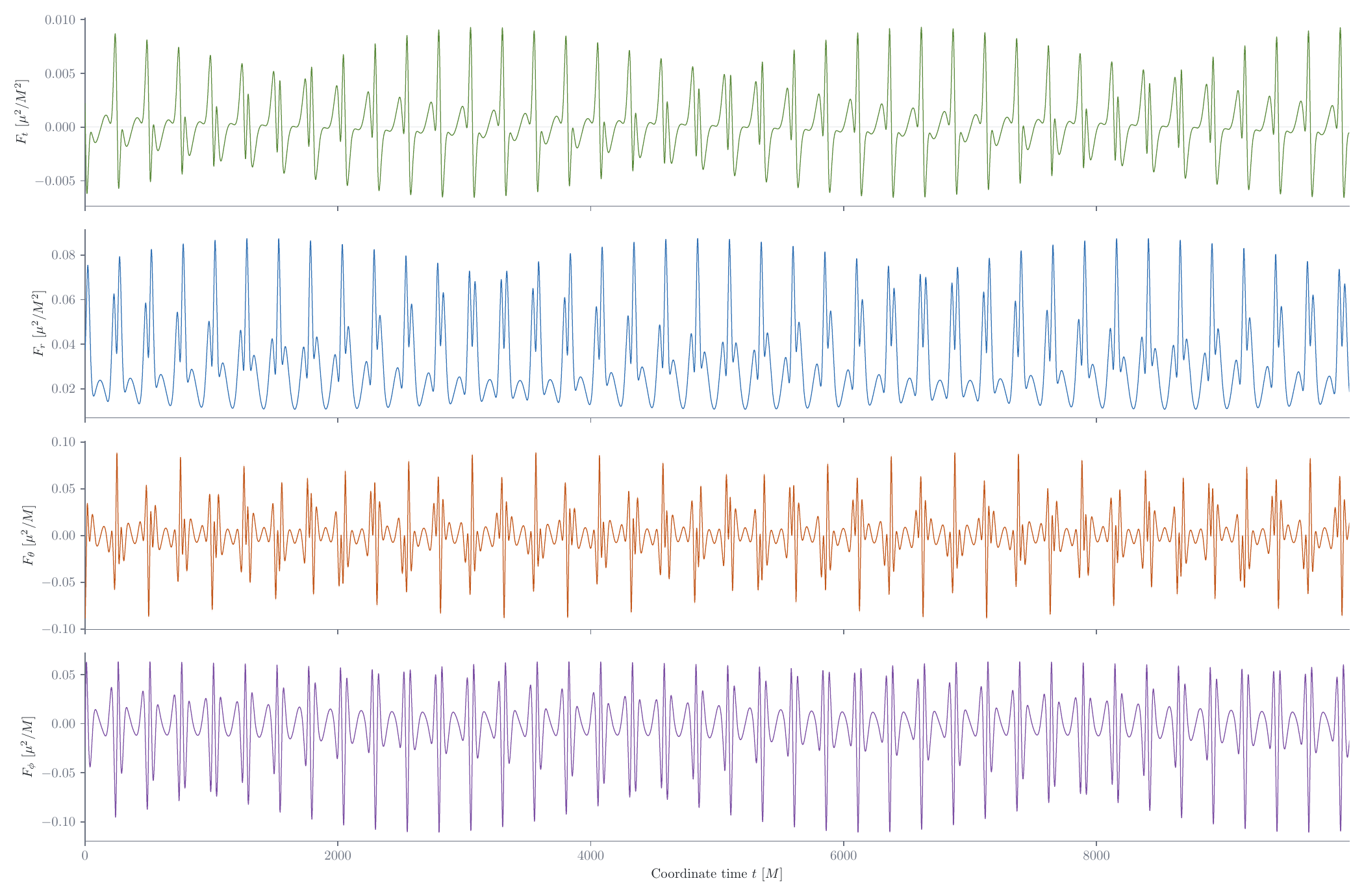}
    \caption{Each component of the self-force plotted against co-ordinate time $t$ for the $a=0.6M$, $p = 8M$, $e=0.3$, $x=0.7$ orbit.}
    \label{fig:force_vs_time_.3}
\end{figure}

The self-force $F_\mu$ as a time series is shown in figures~\ref{fig:force_vs_time_.1} ($e=0.1$),~\ref{fig:force_vs_time_.2} ($e=0.2$), and~\ref{fig:force_vs_time_.3} ($e=0.3$). Because the two frequencies $\Omega_r$ and $\Omega_\theta$ are not commensurate, the force never repeats exactly, although it does evolve slowly in figure~\ref{fig:force_vs_time_.2} because the selected orbit happens to be near a resonance. 


Because the self-force is bi-periodic (except at resonances), in principle (for each $p,e,x$) one would have to calculate the force across an infinite domain in time to achieve full knowledge. A better way is to calculate the self-force across the torus shown in Fig.~\ref{fig:orbit2}.

\begin{figure}
    \centering
    \includegraphics[width=0.9\linewidth]{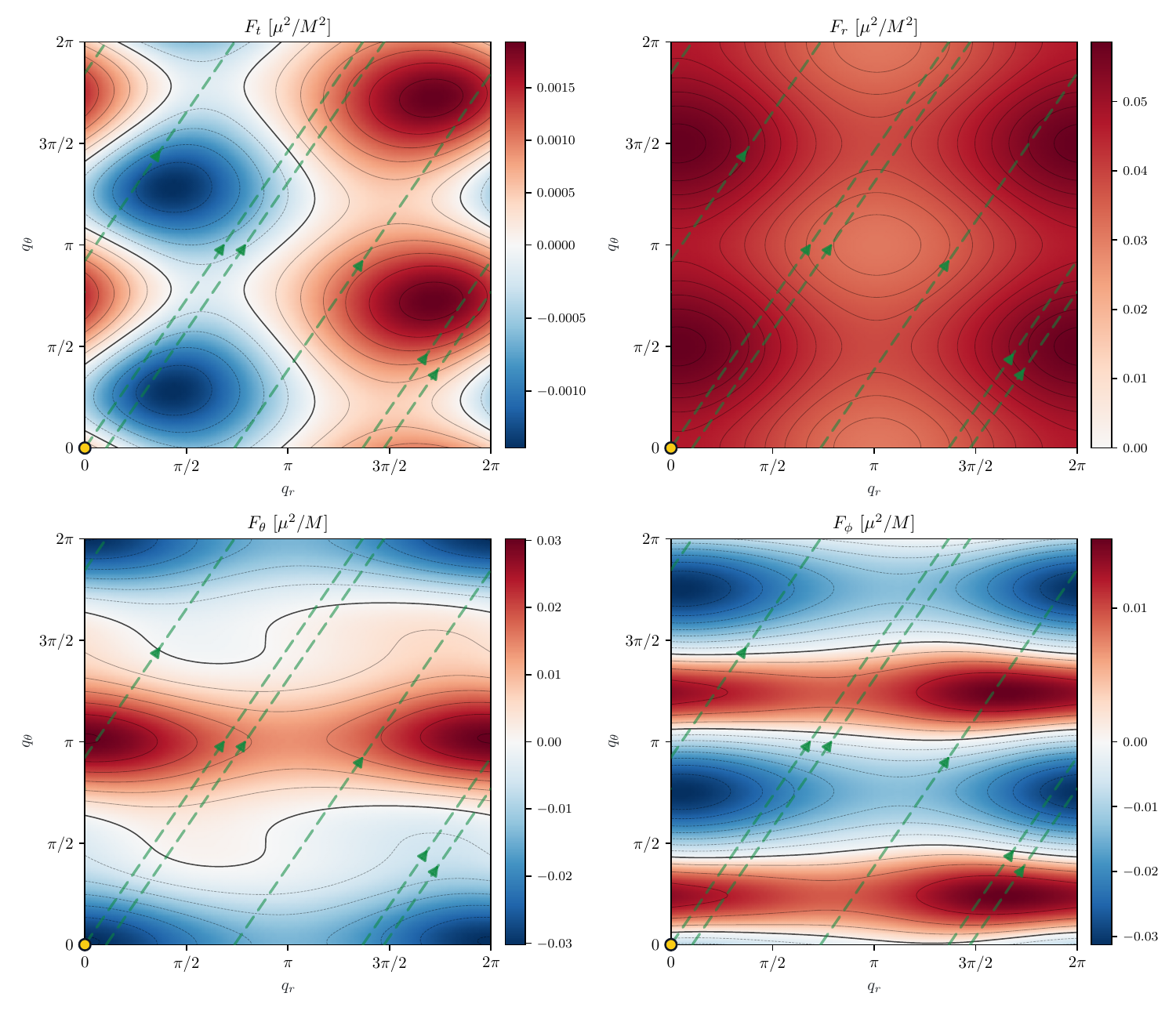}
    \caption{Torus plot of the regularised self-force for the orbit $a=0.6M,\; p=8M,\; e=0.1,\; x=0.9$. The force is plotted against the radial phase on the x-axis, and the polar phase on the y-axis. The orbit is plotted as a dashed green line, starting on the yellow point. When the line reaches an edge of the plot, periodicity means that it continues on the opposite side of the plot. }
    \label{fig:ForceTorus_.1}
\end{figure}

\begin{figure}
    \centering
    \includegraphics[width=0.9\linewidth]{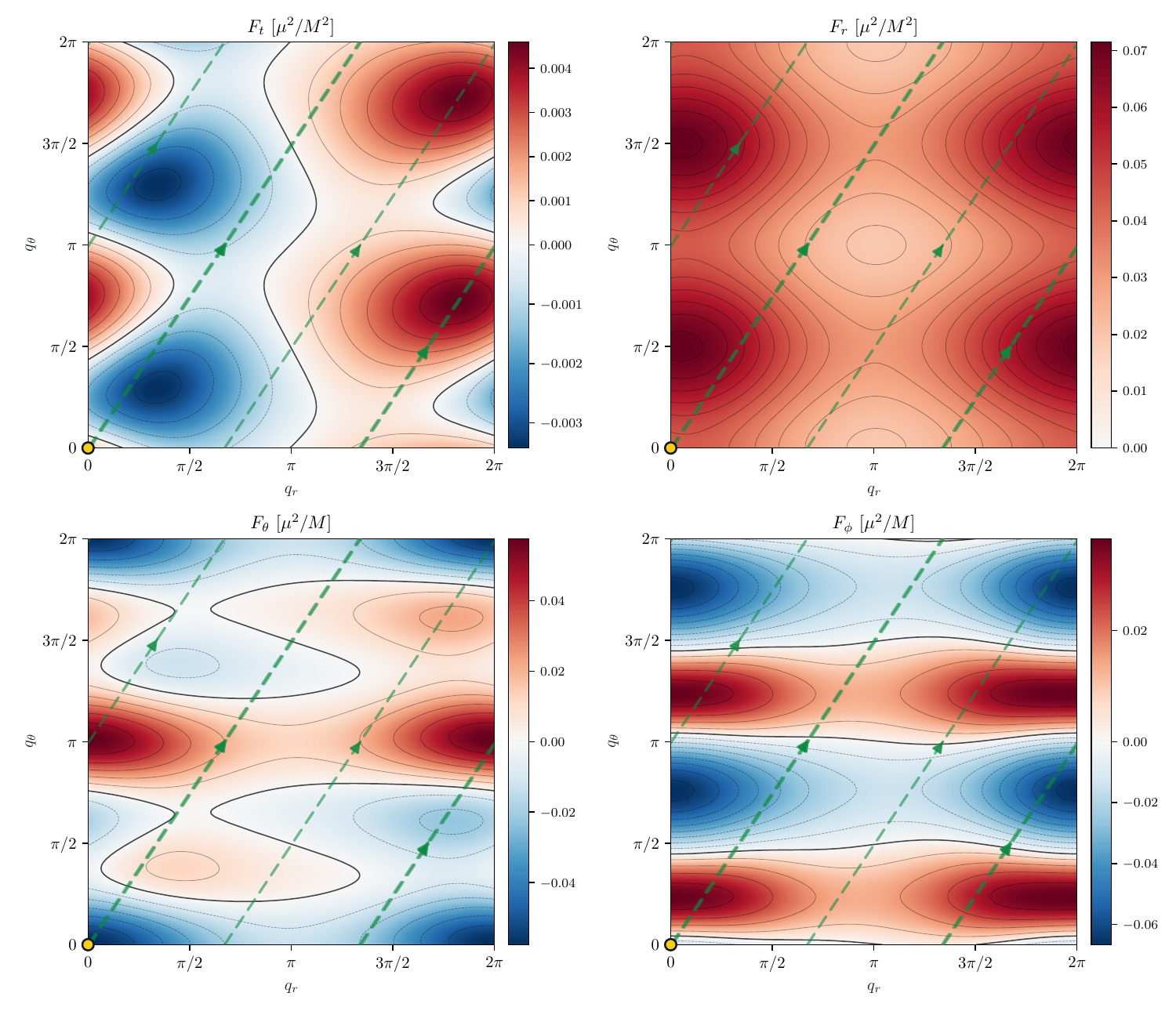}
    \caption{Torus plot of the regularised self-force for the orbit $a=0.6M,\; p=8M,\; e=0.2,\; x=0.8$ (see caption of figure \ref{fig:ForceTorus_.1}). The orbit is nearly resonant, so a second pass goes nearly through the origin a second time.}
    \label{fig:ForceTorus_.2}
\end{figure}

\begin{figure}
    \centering
    \includegraphics[width=0.9\linewidth]{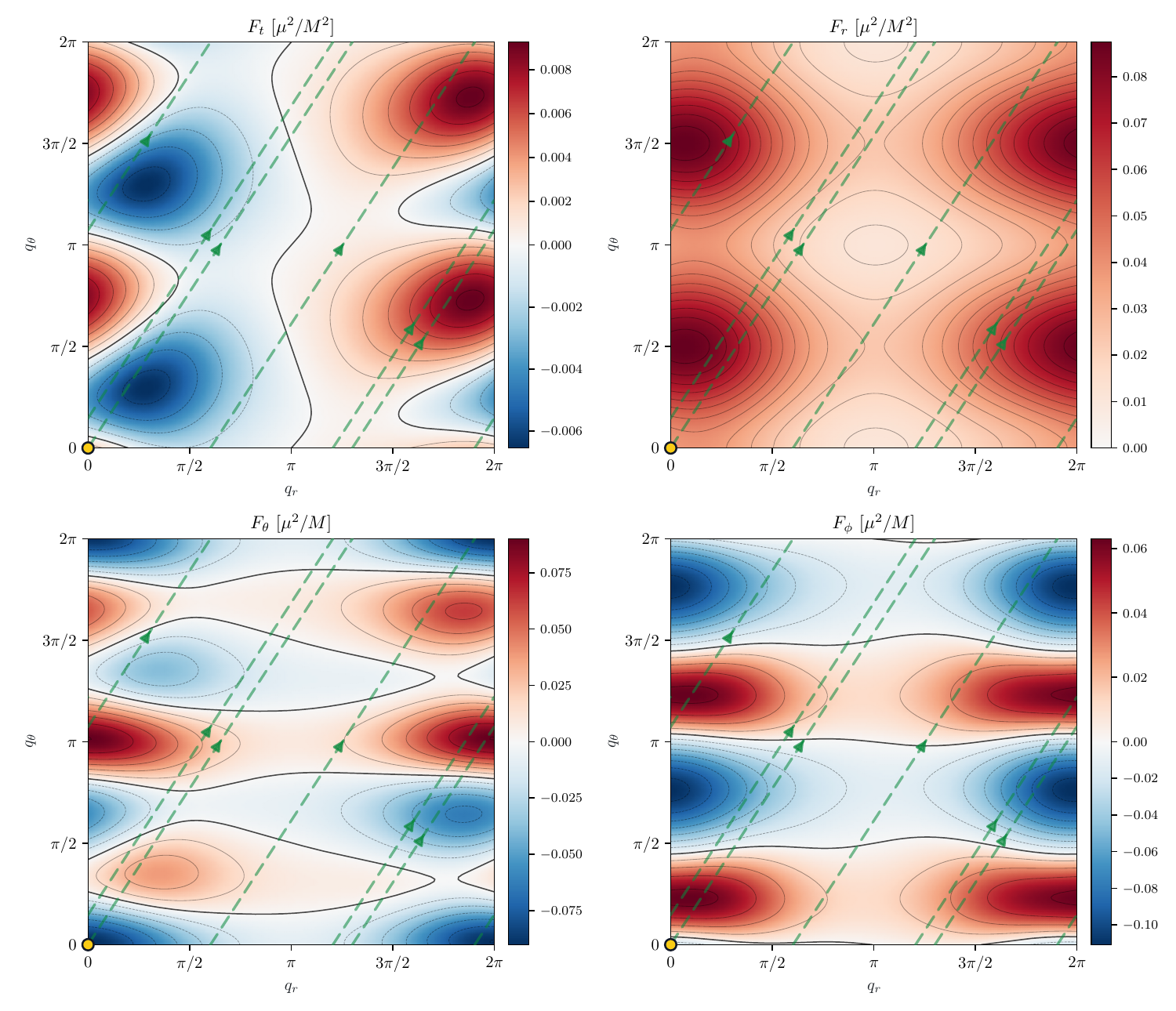}
    \caption{Torus plot of the regularised self-force for the orbit $a=0.6M,\; p=8M,\; e=0.3,\; x=0.7$ (see caption of figure \ref{fig:ForceTorus_.1}).}
    \label{fig:ForceTorus_.3}
\end{figure}

The self-force $F_{\mu}$ as a function of the radial and polar phases $(q_r, q_\theta)$ is shown in figures~\ref{fig:ForceTorus_.1},~\ref{fig:ForceTorus_.2}, and~\ref{fig:ForceTorus_.3}. The lines $q_r = 0$ or $2\pi$ correspond to periapsis of the orbit, while $q_r=\pi$ corresponds to apoapsis. Meanwhile, $q_\theta=0$ corresponds to the top turning point at $\theta_\text{min}$, $q_\theta = \pi$ corresponds to the bottom turning point, $\theta_\text{max}$. The lines $q_\theta = \pi/2$ or $3\pi/2$ correspond to passages through the equator. As was noted in the radiation gauge case, the $t,r,\phi$ components of the self-force are even under $q_\theta \rightarrow \q_\theta + \pi$, while the $\theta$ component is antisymmetric. This is due to the symmetry of Kerr spacetime through the equatorial plane, as was noted in the radiation gauge case~\cite{vandeMeent:2017bcc}. The dashed green lines trace out the trajectory of the orbit through phase space. The example in figure~\ref{fig:ForceTorus_.2} is near resonance, which is why the orbit appears to trace the same path twice.

In table~\ref{tab:fluxbalance} we test the flux-balance rule relating the time-averaged flux to the time-averaged $t$ and $\phi$ components of the self-force \textit{i.e.} equations (46) and (47) of reference~\cite{vandeMeent:2017bcc}. In most cases we get 7-8 digits of agreements between the force calculated fluxes, and the fluxes computed from the asymptotic Weyl scalars (see equations (97-100) of reference~\cite{PoundAndWardell}). The agreement is worse for the orbit with $a=0.6M$, $p = 4.6M$, $e = 0.5$, $x=1$. This is an equatorial zoom-whirl orbit. These tend to need higher numbers of $n$-modes to converge. The orbits with $e=0.3$ suffer from the same problem. Going to higher $n$-modes will be slow, and may involve needing even higher precision.

\begin{table}
  \renewcommand{\arraystretch}{1.4}
  \centering
  \begin{tabular}{cccc | c c | c c}
    \hline
    & & & & \multicolumn{2}{c|}{energy flux} & \multicolumn{2}{c}{angular-momentum flux} \\
    $a$ & $p$ & $e$ & $x$ & $\langle \dot{\mathcal{E}} \rangle$ & residual & $\langle \dot{\mathcal{L}} \rangle$ & residual \\
    \hline\hline
    0.6 & 8 & 0.1 & 0.9 & $-1.655746 \times 10^{-4}$ & $1.3 \times 10^{-8}$ & $-3.420405 \times 10^{-3}$ & $6.7 \times 10^{-9}$ \\
    \hline
    0.6 & 8 & 0.2 & 0.8 & $-1.800475 \times 10^{-4}$ & $4.1 \times 10^{-8}$ & $-3.151044 \times 10^{-3}$ & $2.2 \times 10^{-8}$ \\
    \hline
    0.6 & 8 & 0.3 & 0.7 & $-2.023548 \times 10^{-4}$ & $4.8 \times 10^{-8}$ & $-2.884131 \times 10^{-3}$ & $1.6 \times 10^{-8}$ \\
    \hline
    0.9 & 10 & 0.1 & 0.5 & $-5.529869 \times 10^{-5}$ & $1.0 \times 10^{-8}$ & $-9.517746 \times 10^{-4}$ & $1.9 \times 10^{-8}$ \\
    \hline
    0.9 & 10 & 0.2 & 0.5 & $-5.855911 \times 10^{-5}$ & $5.7 \times 10^{-8}$ & $-9.544393 \times 10^{-4}$ & $5.3 \times 10^{-8}$ \\
    \hline
    0.9 & 10 & 0.3 & 0.5 & $-6.332849 \times 10^{-5}$ & $-5.6 \times 10^{-8}$ & $-9.534881 \times 10^{-4}$ & $-2.7 \times 10^{-6}$ \\
    \hline
    0.9 & 10 & 0.3 & 0.8 & $-5.966071 \times 10^{-5}$ & $2.4 \times 10^{-7}$ & $-1.353438 \times 10^{-3}$ & $2.1 \times 10^{-7}$ \\
    \hline
    0.5 & 8 & 0.2 & 1 & $-1.802916 \times 10^{-4}$ & $4.9 \times 10^{-8}$ & $-3.841239 \times 10^{-3}$ & $2.9 \times 10^{-8}$ \\
    \hline
    0.6 & 4.6 & 0.5 & 1 & $-6.938527 \times 10^{-3}$ & $-1.4 \times 10^{-5}$ & $-4.678712 \times 10^{-2}$ & $-1.4 \times 10^{-5}$ \\
    \hline
    0.6 & 12 & 0.2 & $-1$ & $-3.049447 \times 10^{-5}$ & $4.0 \times 10^{-8}$ & $1.142092 \times 10^{-3}$ & $9.1 \times 10^{-9}$ \\
    \hline
    0.6 & 8 & 0 & 0.6 & $-1.699120 \times 10^{-4}$ & $2.4 \times 10^{-9}$ & $-2.488688 \times 10^{-3}$ & $1.2 \times 10^{-8}$ \\
    \hline
    0.6 & 10 & 0 & $-1$ & $-7.261266 \times 10^{-5}$ & $2.5 \times 10^{-8}$ & $2.252646 \times 10^{-3}$ & $2.5 \times 10^{-8}$ \\
    \hline
    0.6 & 10 & 0 & 1 & $-5.354154 \times 10^{-5}$ & $-3.5 \times 10^{-9}$ & $-1.725257 \times 10^{-3}$ & $-3.5 \times 10^{-9}$ \\
    \hline
  \end{tabular}

  \caption{A check that the orbit averaged self-force matches the asymptotic fluxes. For a set of orbital configurations we present the energy and angular momentum fluxes computed from the self-force. We calculate the same flux from the asymptotic values of the Weyl scalars, and present the relative difference between the two calculations in the ``residual'' columns.}
  \label{tab:fluxbalance}
\end{table}

\subsection{The redshift correction}\label{sec:redshift}
Like the self-force, regularisation of the redshift correction is a strong test of the accuracy of our numerical results. Unlike the self-force, the (orbit-averaged) redshift correction is \emph{gauge invariant} (within a class of gauges), and can therefore be compared against existing radiation gauge calculations~\cite{Nasipak:2025tby}. For this calculation we note that the comparison must be made between metric perturbations which are asymptotically flat, and have the standard mass and angular momentum in the exterior metric perturbation. To achieve this, we adjust the criteria enforced on our completion pieces so that our metric is asymptotically flat, and does not have Berndtson mass and angular momentum shifts. In the process, we sacrifice horizon regularity, but this is an acceptable trade-off for this calculation, which does not use any quantities at the horizon. This approach is consistent with reference~\cite{Leather:2026gnc}, though there they transform away from the Lorenz gauge while removing the mass and angular momentum shifts.

To do this we set all of the other completion pieces to zero at infinity.
    \begin{equation}
        c^{\rm Up}_B = c^{\rm Up}_C = c^{\rm Up}_D = c^{\rm Up}_F = 0, \quad c^{\rm In}_E = c^{\rm In}_G = 0.
    \end{equation}
    The self-force correction to the redshift experienced by a particle on a geodesic  is~\cite{Detweiler:2008ft, Barack:2011ed, Akcay:2015pza, Nasipak:2025tby}:
\begin{equation}
    \tilde z = \frac{1}{u^t}\left[1 - \frac{\epsilon}{2} h_{uu} + \scO(\epsilon^2)\right] = \tilde z_0 + \epsilon \tilde z_1 + \scO(\epsilon^2)
\end{equation}
\begin{figure}
    \centering
    \includegraphics[width=0.9\linewidth]{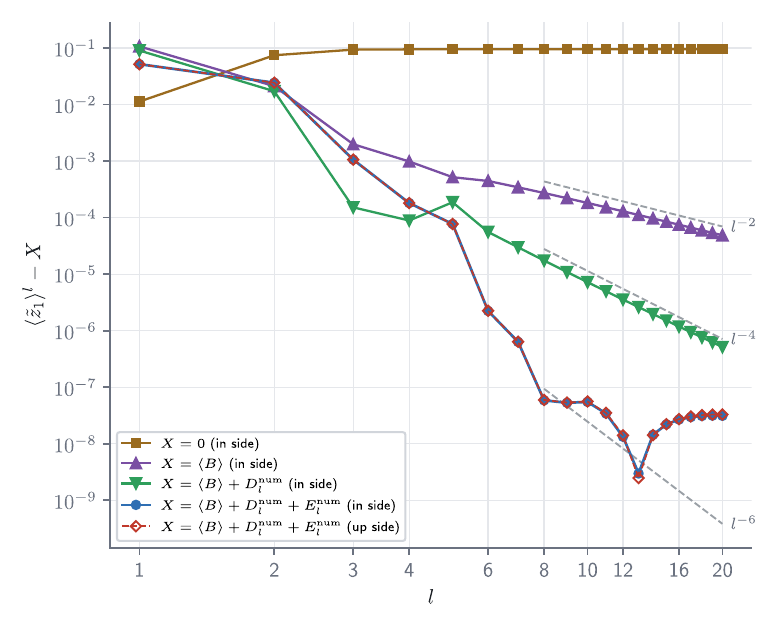}
    \caption{Regularisation of the orbit-averaged redshift correction for the orbit with parameters $a=0.6M$, $p=8M$, $e=0.1$, $x = 0.9$. The bare modes tend to a constant value for large $l$. Subtracting the orbit-averaged regularisation parameter $<B>$ leads to $l^{-2}$ convergence. A fitted $D$ parameter then gives an $l^{-4}$ tail. Further numerical regularisation parameters fail to improve convergence, as seen in the self-force calculation in figures~\ref{fig:SF_regularised_e.1},~\ref{fig:SF_regularised_e.2}.}
    \label{fig:redshift_.1}
\end{figure}

\begin{figure}
    \centering
    \includegraphics[width=0.9\linewidth]{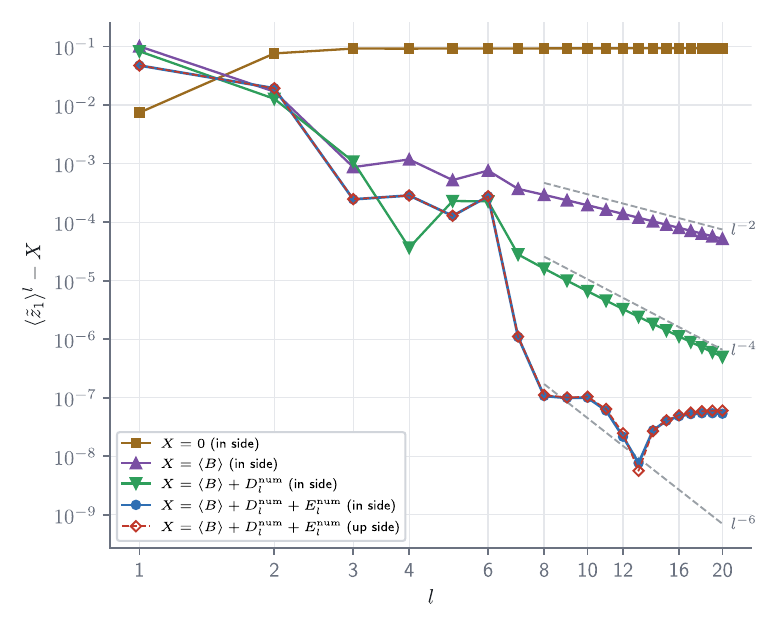}
    \caption{As in figure~\ref{fig:redshift_.1}, but now for the orbit with parameters $a = 0.6M$, $p = 8M$, $e = 0.2$, $x=0.8$.}
    \label{fig:redshift_.2}
\end{figure}

As in the self-force case, we expand any non-harmonic polar behaviour in $(z-z_p)$, keeping up to quadratic terms, and sum over $mnk$ so that we are left with pure $l$-modes. 
The invariant quantity is then given by averaging over infinite time:
\begin{equation}
    \langle \tilde z_1 \rangle^l = \lim_{T\rightarrow\infty} \frac{1}{2T}\int^T_{-T} \tilde{z}_1^l(t) \dd t
\end{equation}
For generic orbits, we evaluate this using the conventions laid out in reference~\cite{Nasipak:2025tby}, specifically, we perform this integration as in equation (85b) of that work. 
Once again, the $l$-mode sum will not converge, in fact,  $\langle \tilde z_1 \rangle^l$ approaches a constant value for large $l$. We apply mode sum regularisation, as in reference~\cite{Nasipak:2025tby}, using the regularisation parameters given in that work and in~\cite{Heffernan:2021olv}. As reference~\cite{Nasipak:2025tby} points out, $h_{uu}$ has the same leading-order singular structure, and so these scalar regularisation parameters apply to this calculation (after a rescaling given in the appendices of that paper). We orbit average the regularisation parameter in the same way we averaged the redshift itself. We can then obtain the regularised redshift through the mode sum:
\begin{equation}
    \langle\tilde z_1\rangle^\text{Reg.} = \sum_{l}( \langle\tilde z_1\rangle^l - \left\langle B \right\rangle).
\end{equation}
The $B$ parameter is exactly what reference~\cite{Nasipak:2025tby} calls $H^{[0]}$. The $A$, $C$ and $Y$ parameters are known to be exactly 0. We can fit the next two terms numerically, as we did in section~\ref{sec:SF}, to obtain faster convergence. 
Examples of the convergence of the mode sum are given in figures~\ref{fig:redshift_.1} and~\ref{fig:redshift_.2}.

A comparison between our results and the radiation-gauge results of reference~\cite{Nasipak:2025tby} are presented in table~\ref{tab:redshift}. The data shows good, but not perfect, agreement for the orbit-averaged redshift; discrepancies are broadly consistent with our convergence threshold.

\begin{table}
  \centering
  \begin{tabular}{cccc | S | S}
    \hline
    $a$ & $p$ & $e$ & $x$ &
    {$\langle \tilde z_1\rangle$, Lorenz gauge} &
    {$\langle \tilde z_1\rangle$, radiation gauge (\texttt{pybhpt})} \\
    \hline\hline
    0.6 & 8 & 0.1 & 0.9 & 0.0929285(1) & 0.0929285(1) \\
    \hline
    0.6 & 8 & 0.2 & 0.8 & 0.0850580(3) & 0.0850579(1) \\
    \hline
    0.6 & 8 & 0.3 & 0.7 & 0.076443(2) & 0.0764419(1) \\
    \hline
    0.9 & 10 & 0.1 & 0.5 & 0.067169(1) & 0.0671687(1) \\
    \hline
    0.9 & 10 & 0.2 & 0.5 & 0.065454(1) & 0.0654539(1) \\
    \hline
    0.9 & 10 & 0.3 & 0.5 & 0.062575(1) & 0.0625744(1) \\
    \hline
    0.9 & 10 & 0.3 & 0.8 & 0.0697155(2) & 0.0697148(1) \\
    \hline
    0.5 & 8 & 0.2 & 1 & 0.0982165(3) & 0.0982164(9) \\
    \hline
    0.6 & 4.6 & 0.5 & 1 & 0.13809(1) & 0.13811(2) \\
    \hline
    0.6 & 12 & 0.2 & $-1$ & 0.0786799(2) & 0.0786800(3) \\
    \hline
    0.6 & 8 & 0 & 0.6 & 0.07753(2) & 0.0775274(1) \\
    \hline
    0.6 & 10 & 0 & $-1$ & 0.0984(3) & 0.098365 \\
    \hline
    0.6 & 10 & 0 & 1 & 0.08430(7) & 0.0843031 \\
    \hline
  \end{tabular}
  \caption{Values of the gravitational redshift correction for a selection of orbits. The first column of data was computed using this code. The second calculation was computed using \texttt{pybhpt}, following the techniques laid out in reference~\cite{Nasipak:2025tby}. The figures in brackets at the end of each number represent the uncertainty in the final digit. Where there are no bracketed numbers the value was computed to more digits than are presented. }
  \label{tab:redshift}
\end{table}

\section{Conclusions and outlook}\label{sec:conclusion}
In this work we have presented the first Lorenz gauge self-force results for point particles on generic orbits in Kerr spacetime. We have shown that these self-force results are consistent with the regularisation parameters of Barack and Ori~\cite{Barack:2002mh,Barack:2009ux}, as well as satisfying the expected flux balance laws. We also calculated the gauge-invariant correction to the gravitational redshift, and showed that it is consistent with regularisation parameters~\cite{Heffernan:2021olv} and previous calculations from radiation gauge metric perturbations~\cite{Nasipak:2025tby}.
In doing so we have introduced a revised approach to the method of partial annihilators, which substantially simplifies these calculations, and makes the coupling problem for the $\kappa$ field trivial. This new approach has the potential to streamline existing Schwarzschild calculations, as well as offering a route towards performing so called ``slow-time'' calculations for generic orbits in Kerr, which are necessary for the multiscale approach used in second-order self-force calculations. 

These results open many promising avenues of research. Firstly, they open the route to second-order self-force calculations for generic orbits of spinning black holes. Recent work \cite{Leather:2026gnc} has shown how to use these methods to construct first-order metric perturbations that are sufficiently accurately to source second-order calculations for circular orbits in Kerr spacetime~\cite{Leather:2026gnc}. Once the puncture techniques in that work are extended to generic orbits we can leverage the results in this paper to construct sources for generic orbits -- a long-standing goal. This is high-priority work which is necessary to model EMRIs at 1st post-adiabatic order, in order to meet the data analysis requirements of LISA, on a now-fixed timeframe. 

These techniques have now been implemented for bound orbits, but scattering (hyperbolic) orbits present a rich new seam of research projects. At the time of writing, self-force scattering has only been done at the level of the Teukolsky~\cite{Whittall:2023xjp,Whittall:2025dqn,Long:2021ufh,Barack:2022pde} and Regge-Wheeler-Zerilli equations~\cite{OOHARA1983407,Oohara:1984ck,10.1143/PTP.72.494,Hopper:2017iyq,Warburton:2025ymy}. Metric perturbations and the self-force have yet to be computed for these systems, and the Lorenz gauge is ideal for studying these, as we know the singular structure well, and have a good understanding of the completion needed for reconstructed metrics. From there one could go on to compare gauge invariants and other quantities for comparison with PM and PN expansions.

In recent years there have been great advancements in the field of self-force PN double expansion. In particular, tools are now available to compute the PN expansions of homogeneous solutions of the Teukolsky equations of all spin weights, as well as gravitational fluxes~\cite{Neef:2026qoq}. This work could be leveraged to compute a PN expansion of the Lorenz-gauge metric perturbation, which would quickly cover vast swathes of parameter space. For all the reasons discussed earlier, this would also be an ideal gauge for calculating second order self-force objects. 

One benefit of the WKD approach \cite{Wardell:2024yoi} is that it makes no assumptions on the separability of the Teukolsky fields from which the metric perturbation is constructed. In this work we follow the standard approach of solving the Teukolsky equations in the frequency domain on a spin-weighted spheroidal harmonic basis, as that allowed us to use existing tools and techniques, such as Extended Homogeneous Solutions. Other recent works have shown how we can leverage existing numerical relativity elliptic PDE solvers~\cite{Nishimura:2026nvh}, or multi-domain, spectral Teukolsky solvers~\cite{Cownden:2026msq} by decomposing to $m$-modes, rather than $(\ell, m)$ modes. These could have the benefit of taming the high-$l$ mode cancellation issues that drove us to requiring beyond machine-precision computation. In particular, the results obtained using NR tools require solving the Lorenz gauge equation directly. Applying those tools to a metric reconstruction approach has the immediate benefit of reducing the number of fields to be solved from ten to seven, and eliminating the coupling between metric components. 

The WKD approach does not yield the static piece of the perturbation, and so the static and completion piece of this calculation are obtained using a fitting procedure developed by the authors. While this works quite well for the purposes of this paper, a direct approach would be useful for developing reliable methods that does not involve the complications of mode-coupling, and for furthering our analytical understanding. A promising avenue is to seek the gauge transformation from an AAB+  solution (rather than AAB-) to Lorenz gauge, with the AAB+ metric perturbation given by 
\begin{equation}
    \label{eq:hAAB+}
    h^{AAB+}_{\mu\nu} = \frac{4}{3}\left(\scS_4^\dagger\zeta^4\psi_0 + \scS_0^\dagger\zeta^4\psi_4\right)_{\mu\nu} + 8\pi(\bar\scN T)_{\mu\nu},
\end{equation}
Here $(\bar\scN T)_{\mu\nu}$ is a new corrector tensor, of a form to be revealed.

A natural next step is to look at new gauge invariants that can be computed and used as consistency checks and benchmarks between our approach and other reconstruction schemes. In this paper we compute the redshift correction. Other invariants include the shift to the ISCO frequency~\cite{Barack:2009ey}, the binding energy~\cite{LeTiec:2011dp} and the energy and angular momentum of zoom-whirl orbits~\cite{Barack:2019agd}; as well as invariants such as the spin-precession invariant \cite{Dolan:2013roa} and the tidal eigenvalues \cite{Dolan:2014pja, Nolan:2015vpa}.

Applying this approach to calculate second-order metric perturbations is an exciting long-term goal. This would allow us to calculate gauge invariants at higher orders, useful for comparisons with numerical relativity, PN and EOB models~\cite{Akcay:2015pza, Albertini:2022dmc,Albertini:2022rfe}. Aside from comparisons, we can use self-force information to calibrate conservative behaviour in EOB models~\cite{Damour:2009sm, Barack:2010ny, Akcay:2012ea, Barack:2019agd}, to inform EOB Hamiltonians~\cite{Antonelli:2019fmq, Nagar:2022icd,Leather:2025nhu}, and to improve the radiation reaction~\cite{vandeMeent:2023ols}. Most of these have been done for Schwarzschild spacetime, but there are plenty of fresh opportunities to study these effects in Kerr spacetime.

Accurate modelling of the interactions between EMRIs and their environments also requires accurate metric perturbation data. Previous works have done this for circular orbits in boson clouds~\cite{Dyson:2025dlj,Li:2025ffh,Li:2026foy} and accretion disks~\cite{Dyson:2026ddd}, but we can expect richer phenomenology from eccentric or inclined orbits. Likewise, EMRIs are expected to be invaluable as precision probes of GR and beyond GR effects. Point-particles carrying scalar charges are currently one such model for beyond GR effects~\cite{maselli2020detecting,Spiers:2023cva,Barsanti:2026ulr}. Lorenz gauge metric perturbations will be ideally suited for these calculations, due to their well understood behaviour, and the simplification of coupling through the Lorenz gauge condition itself.

\section{Acknowledgements}
We are very grateful to Leor Barack and Chuck Evans for enlightening discussions while developing the partial annihilators approach. KC would like to thank Zack Nasipak and Ben Leather for useful discussions while searching for errors in the generic orbit reconstruction case. Sections of this work are adapted from the PhD thesis of the first author~\cite{Cunningham_2026}. KC acknowledges support from the Irish
Research Council (IRC) under grant number GOIPG/2021/725, and from the Science and Technology Facilities Council (STFC) under grant number ST/B001170/1. S.R.D.~acknowledges financial support from STFC under Grant No. ST/X000621/1. This work is supported by ERC grant EMRIWaveforms (DOI: \href{https://doi.org/10.3030/101200625}{10.3030/101200625}). This work makes use of the \texttt{Black Hole Perturbation Toolkit}, specifically the \texttt{KerrGeodesics}~\cite{KerrGeodesics}, \texttt{Teukolsky}~\cite{Teukolsky}, and \texttt{SpinWeightedSpheroidalHarmonics}~\cite{SpinWeightedSpheroidalHarmonics} packages. We also use \texttt{pybhpt}~\cite{zachary_nasipak_2026_18317623} for redshift comparisons~\cite{Nasipak:2025tby}. We rely heavily on Wolfram Mathematica~\cite{Mathematica} and xAct~\cite{xAct,Martin-Garcia:2008ysv,xCoba} for large tensor calculations.
The authors acknowledge the use of the Iridis High Performance Computing Facility, and associated support services at the University of Southampton, in the completion of this work. 

\textit{AI usage}: The formulation and conceptualization of
the problem, derivations, calculations, and initial drafts
of this manuscript were prepared entirely by the authors
without the assistance of AI tools. Claude (Opus 5.5, Fable 5.2)
was used in the late stages of the project to improve
figure presentation, to assist with drafting and refining
the final manuscript, and with checking equations. The initial numerical implementation of this work was written in Mathematica by the authors, and was later ported to Julia and optimised using AI (see section~\ref{sec:Implementation}). All
AI products were independently verified by the authors,
who take full responsibility for the accuracy and content
of this paper.
\appendix

\section{Orbital motion}\label{App:Geodesics}
In their first-order, separable form, the geodesic equations are \cite{Carter1968-tp} 
\begin{subequations}
	\label{eq:KerrGeodesics}
\begin{align}
	\Sigma_p \dot{t}_p &=  -a \left(a \scE \sin^2\theta_p - \scLz\right) + \frac{r_p^2+a^2}{\Delta_p}\left(\scE (r_p^2+a^2) - a \scLz\right),\\
	(\Sigma_p \dot{r}_p)^2 = R(r_p) &= \left(\scE (r_p^2+a^2) - a \scLz\right)^2 - \Delta_p\left(r_p^2 + (\scLz - a \scE)^2 + \scQ\right),\\
	(\Sigma_p \dot{\theta}_p)^2 = \Theta(\theta_p) &= \scQ -\cos^2\theta_p\left(a^2(1-\scE^2)+\frac{\scLz^2}{\sin^2\theta_p}\right),\\		
	\Sigma_p \dot{\phi}_p &= -\left(a \scE -\frac{\scLz}{\sin^2\theta_p}\right) + \frac{a}{\Delta_p}\left(\scE (r_p^2+a^2) - a \scLz\right),
\end{align}	
\end{subequations}
where an overdot denotes differentiation with respect to proper time (that is, $\dot{x} = \frac{\dd x}{\dd \tau}$), a subscript $p$ means that a quantity is evaluated at the particle position, and $\scE, \scL, \scQ$ are the geodesic constants of motion. Mino time~\cite{Mino:2003yg}, denoted by $\lambda$, is related to proper time by $\frac{\dd \lambda}{\dd \tau} = 1/\Sigma_p$. This decouples the $r$ and $\theta$
equations, and allows us to isolate $r$ and $\theta$ parts of the $\dd t/\dd \lambda$ and $\dd \phi/\dd \lambda$ expressions:
\begin{subequations}
	\label{Eqn:MinoGeodesics}
\begin{align}
    \left(\frac{\dd r_p}{\dd \lambda}\right)^2 &= R(r_p), &
	\frac{\dd t_p}{\dd \lambda} &= V_t^{(r)}(r_p) + V_t^{(\theta)}(\theta_p),\\
    \left(\frac{\dd \theta_p}{\dd \lambda}\right)^2 &= \Theta(\theta_p), &
	\frac{\dd \phi_p}{\dd \lambda} &= V_\phi^{(r)}(r_p) + V_\phi^{(\theta)}(\theta_p),
\end{align}
where
\begin{align}
	V_t^{(r)}(r) &= \frac{r^2+a^2}{\Delta}\left(\scE (r^2+a^2) - a \scLz\right), & V_\phi^{(r)}(r) &= \frac{a}{\Delta}\left(\scE (r^2+a^2) - a \scLz\right),\\
	V_t^{(\theta)}(\theta) &=  -a \left(a \scE \sin^2\theta - \scLz\right), & V_\phi^{(\theta)}(\theta) &= -\left(a \scE -\frac{\scLz}{\sin^2\theta}\right).
\end{align}
\end{subequations}

\subsection{Co-ordinate frequencies}
The Mino time periods of the radial and polar motion are given by
\begin{equation}
	\Lambda_r = 2 \int_{r_\text{min}}^{r_\text{max}} \frac{\dd r}{\sqrt{R (r)}}, \qquad
	\Lambda_\theta = 2 \int_{\theta_\text{min}}^{\theta_\text{max}} \frac{\dd \theta}{\sqrt{\Theta (\theta)}},
\end{equation}
	then the Mino frequencies are obtained from $\Upsilon_r = 2\pi / \Lambda_r$, and $\Upsilon_\theta = 2\pi / \Lambda_\theta$. The periodicity of radial and polar motion can be emphasised by writing
    \begin{subequations}
	\begin{align}
		r_p(\lambda) &= \Delta r(\Upsilon_r \lambda) = \Delta r(\Upsilon_r \lambda + 2 \pi), \\ \theta_p(\lambda) &= \Delta \theta(\Upsilon_\theta \lambda) = \Delta \theta(\Upsilon_\theta \lambda + 2 \pi),
	\end{align}
    \end{subequations}
	\textit{i.e.} the $\Delta r$ and $\Delta \theta$ expressions are $2\pi $ periodic.
	The form of equations~\eqref{Eqn:MinoGeodesics} suggests the following forms for $t_p(\lambda)$ and $\phi_p(\lambda)$:
	\begin{subequations}
		\label{Eqn:tphiDeltas}
    \begin{align}
			t_p(\lambda) &= t_0+\Upsilon_t \lambda + \Delta t^{(r)}(\Upsilon_r \lambda) + \Delta t^{(\theta)}(\Upsilon_\theta \lambda), \\
			\phi_p(\lambda) &= \phi_0+\Upsilon_\phi \lambda + \Delta \phi^{(r)}(\Upsilon_r \lambda) + \Delta \phi^{(\theta)}(\Upsilon_\theta \lambda)	
	\end{align}
	\end{subequations}
	\textit{i.e.} a piece that grows linearly with $\lambda$, and terms capturing the separate influences of the motion in the $r$ and $\theta$ directions. 
	The $\Delta t$, $\Delta \phi$ terms depend on Mino time via $\Delta r$ and $\Delta\theta$, and so inherit the $2\pi$ periodicity of the radial and polar motion, but are also odd functions of $\lambda$ in the domain $[0, 2\pi]$.
	We can make the split $\Upsilon_t = \Upsilon_t^{(r)}+\Upsilon_t^{(\theta)}$ and $\Upsilon_\phi = \Upsilon_\phi^{(r)}+\Upsilon_\phi^{(\theta)}$, and write this as  
    \begin{subequations}
	\begin{align}
			\Delta t^{(r)}(\Upsilon_r \lambda) &= \Delta t^{(r)}(\Upsilon_r \lambda+ 2\pi) ,\\
			\Delta t^{(\theta)}(\Upsilon_\theta \lambda) &= \Delta t^{(\theta)}(\Upsilon_\theta\lambda+ 2\pi),\\
			\Delta \phi^{(r)}(\Upsilon_r \lambda) &= \Delta \phi^{(r)}(\Upsilon_r \lambda+ 2\pi),\\
			\Delta \phi^{(\theta)}(\Upsilon_\theta \lambda) &= \Delta \phi^{(\theta)}(\Upsilon_\theta\lambda+ 2\pi).
	\end{align}
    \end{subequations}
    All of these functions are odd, and the $(\theta)$ pieces are in fact $\pi$ periodic, due to the spacetime's symmetry through the equatorial plane.
	We can differentiate equations~\eqref{Eqn:tphiDeltas}, and compare them to equations~\eqref{Eqn:MinoGeodesics}, and identify the radial and polar parts of the motion to see that
	\begin{subequations}
		\begin{align}
			V_t^{(r)}\bigg(\Delta r(\Upsilon_r \lambda)\bigg) &= \Upsilon_t^{(r)}  + \Upsilon_r \Delta t^{(r)\prime}(\Upsilon_r \lambda), & V_t^{(\theta)}\bigg(\Delta \theta(\Upsilon_\theta \lambda)\bigg) &= \Upsilon_t^{(\theta)}  + \Upsilon_\theta \Delta t^{(\theta)\prime}(\Upsilon_\theta \lambda),\\
			V_\phi^{(r)}\bigg(\Delta r(\Upsilon_r \lambda)\bigg) &= \Upsilon_\phi^{(r)}  + \Upsilon_r \Delta \phi^{(r)\prime}(\Upsilon_r \lambda), & V_\phi^{(\theta)}\bigg(\Delta \theta(\Upsilon_\theta \lambda)\bigg) &= \Upsilon_\phi^{(\theta)}  + \Upsilon_\theta \Delta \phi^{(\theta)\prime}(\Upsilon_\theta \lambda).
		\end{align}
	\end{subequations}
	Averaging over a period of the radial or polar motion yields
	\begin{subequations}
		\begin{align}
			\Upsilon_t^{(r)} &= \frac{1}{\Lambda_r}\int_0^{\Lambda_r}V_t^{(r)}(\Upsilon_r \lambda) \;\dd \lambda  , & \Upsilon_t^{(\theta)} &=\frac{1}{\Lambda_\theta} \int_0^{\Lambda_\theta}V_t^{(\theta)}(\Upsilon_\theta \lambda)\;\dd \lambda,\\
			\Upsilon_\phi^{(r)} &= \frac{1}{\Lambda_r}\int_0^{\Lambda_r}V_\phi^{(r)}(\Upsilon_r \lambda) \;\dd \lambda  , & \Upsilon_\phi^{(\theta)} &=\frac{1}{\Lambda_\theta} \int_0^{\Lambda_\theta}V_\phi^{(\theta)}(\Upsilon_\theta \lambda)\;\dd \lambda.
		\end{align}
	\end{subequations}
	Finally, as the Mino frequencies are time averaged quantities we can use them to construct the time averaged co-ordinate time frequencies~\cite{Schmidt:2002qk,Drasco:2003ky,Drasco:2005kz}:
	\begin{equation}
		\Omega_r = \frac{\Upsilon_r}{\Upsilon_t}, \qquad \Omega_\theta = \frac{\Upsilon_\theta}{\Upsilon_t}, \qquad \Omega_\phi = \frac{\Upsilon_\phi}{\Upsilon_t},
	\end{equation}
	and from there define periods in co-ordinate time:
	\begin{equation}
		\Omega_r = \frac{2 \pi}{T_r}, \qquad \Omega_\theta = \frac{2 \pi}{T_\theta}, \qquad \Omega_\phi = \frac{2 \pi}{T_\phi} \,.
	\end{equation}
	Note that what appears as $\Gamma$ in references~\cite{Drasco:2003ky, Drasco:2005kz, Nasipak:2019hxh} is denoted $\Upsilon_t$ here and in the \texttt{Black Hole Perturbation Toolkit}. The 
	$\{\Delta t,\ \Delta r,\ \Delta \theta,\ \Delta \phi\}$ have previously been calculated as Fourier series~\cite{Drasco:2003ky,Drasco:2005kz,Nasipak:2019hxh}, and an analytical implementation 
	is included in the \texttt{KerrGeodesics}~\cite{KerrGeodesics} package of the \texttt{BHPToolkit}~\cite{BHPToolkit}. In this work we shall always use the 
	analytical version.

\section{GHP notation}\label{App:GHP}
The GHP notation in this work follows the same conventions as~\cite{PoundAndWardell, Wardell:2024yoi}
\begin{gather}
	\mth = l^\alpha\nabla_\alpha - p \varepsilon - q \bar\varepsilon,\qquad \mth ' = n^\alpha\nabla_\alpha + p \varepsilon ' + q \bar\varepsilon ',\\
	\mdh = m^\alpha \nabla_\alpha - p\beta + q \bar\beta ',\qquad \mdh ' = \bar{m}^\alpha \nabla_\alpha + p\beta ' - q \bar\beta,
\end{gather}
The adjoint is denoted by
\begin{equation}
	\int_V \phi\;\Theta\;\psi \sqrt{-g}\; \dd ^4 x = \int_V \psi\;\Theta^\dagger\;\phi \sqrt{-g}\; \dd ^4 x 
\end{equation}
where $g = \det{g_{\mu\nu}}$, $\Theta$, $\psi$, and $\phi$ are as above. The adjoint is found using integration by parts, assuming that
the fields fall off sufficiently well asymptotically. For the operators defined above,
\begin{align}
	\label{eq:adjointRules}
	\mth^\dagger = -\left(\mth -\rho-\bar\rho\right),\qquad \mth ^{\dagger\prime} = -\left(\mth' -\rho'-\bar\rho'\right),\\
	\mdh^\dagger = -\left(\mdh -\tau-\bar\tau'\right) ,\qquad \mdh ^{\dagger\prime} = -\left(\mdh' -\tau'-\bar\tau\right) \,.
\end{align}
In the Kinnersley basis the spin-coefficients have Boyer-Lindquist expressions
\begin{equation}
	\begin{gathered}
		\rho = -\frac{1}{\zeta}, \qquad \rho' = \frac{\Delta}{2\zeta^2\bar\zeta}, \qquad \tau = -\frac{i a \sin\theta}{\sqrt{2}\zeta\bar\zeta}, \qquad \tau' = -\frac{i a \sin\theta}{\sqrt{2}\zeta^2},\\
		\beta = \frac{\cot\theta}{2\sqrt{2}\bar\zeta},\qquad \beta' = \frac{\cot\theta}{2\sqrt{2}\zeta}-\frac{i a \sin\theta}{\sqrt{2}\zeta^2}, \qquad \varepsilon = 0, \qquad \varepsilon' = \frac{\Delta}{2\zeta^2\bar\zeta}-\frac{r-M}{2\zeta\bar\zeta} \,,
	\end{gathered}
\end{equation}
where $\zeta = r- i a \cos\theta$.
\begin{equation}
	\varpi^\alpha  =\delta^\alpha_t,\qquad \eta^\alpha = a(\delta^\alpha_\phi+a\delta^\alpha_t ),
\end{equation}
 such that
\begin{equation}
	\varpi_{(\alpha;\beta)} = 0 = \eta_{(\alpha;\beta)} \,.
\end{equation}
The time symmetry Killing vector can be written in GHP form as
\begin{equation}
	\varpi^\alpha= -\zeta(-\rho'l^\alpha  + \rho n^\alpha + \tau' m^\alpha - \tau \bar{m}^\alpha) \,,
\end{equation}
and the second Killing vector is
\begin{equation}
	\eta^\alpha = -\frac{\zeta}{4}\left[\left(\zeta-\bar\zeta\right)^2\left(\rho'l^\alpha - \rho n^\alpha\right)-\left(\zeta+\bar\zeta\right)^2\left(\tau'm^\alpha - \tau\bar{m}^\alpha\right)\right].
\end{equation}
The existence of the Carter constant yields some interesting structure. First one can define a \textit{closed conformal Killing-Yano tensor}
\begin{equation}
	f_{\alpha\beta} = (\zeta +\bar \zeta)n_{\left[\alpha\right.}l_{\left.\beta\right]} - (\zeta -\bar\zeta)\bar{m}_{\left[\alpha\right.}m_{\left.\beta\right]} \,,
\end{equation}
which satisfies
\begin{equation}
	f_{\alpha(\beta;\gamma)} = g_{\beta\gamma}\varpi_\alpha - g_{\alpha(\beta}\varpi_{\gamma)} \,.
\end{equation}
This provides a link back to the Killing vector,
\begin{equation}
	\varpi_\alpha = \frac{1}{3}\nabla^\beta f_{\alpha\beta}.
\end{equation}
The Hodge dual of the conformal Killing-Yano tensor,
\begin{equation}
	\Hodge{f}{_{\alpha\beta}} = \frac{1}{2}\tensor{\epsilon}{_{\alpha\beta}^{\mu\nu}}f_{\mu\nu},
\end{equation}
is a \textit{Killing-Yano tensor} which satisfies 
\begin{equation}
	\Hodge{f}{_{\alpha(\beta;\gamma)}}=0 \,.
\end{equation}
The spacetime admits a \textit{Killing spinor}, which, in tensor form, is given by
\begin{gather}
    \kappa_{\alpha\beta} = \frac{1}{2}\left(f_{\alpha\beta}- i \Hodge{f}{_{\alpha\beta}}\right) = \zeta \left(m_{\left[\alpha\right.}\bar{m}_{\left.\beta\right]} - l_{\left[\alpha\right.} n_{\left.\beta\right]}\right) = \zeta \hat \kappa,%
\end{gather}
where $\zeta$ is sometimes called the \textit{Killing spinor coefficient}.
A \textit{Killing tensor} satisfying $\overset{\star\star}{K}_{(\alpha\beta;\gamma)}=0$ can be constructed from the contraction
\begin{equation}
	\overset{\star\star}{K}_{\alpha\beta} = \Hodge{f}{_{\alpha\gamma}}	\Hodge{f}{_\beta^\gamma}	\,. 
\end{equation}
The Killing tensor relates the two Killing vectors via
\begin{equation}
	\eta_\alpha = \overset{\star\star}{K}_{\alpha\beta}\varpi^\beta \,.
\end{equation} 
Now we can define Lie derivatives along the Killing vectors:
\begin{equation}
	\pounds_\varpi = \partial _\varpi = -\zeta(-\rho'\mth  + \rho \mth' + \tau' \mdh- \tau \mdh') - \frac{p}{2}\zeta\Psi_2 - \frac{q}{2}\bar\zeta\bar{\Psi}_2
\end{equation}
and 
\begin{equation}
	\pounds_\eta  = -\frac{\zeta}{4}\left[\left(\zeta -\bar\zeta\right)^2\left(\rho'\mth - \rho\mth'\right) - \left(\zeta +\bar\zeta\right)^2\left(\tau'\mdh-\tau\mdh'\right)\right] + p\; \tensor[_\eta]{h}{_1} +q\; \tensor[_\eta]{\bar h}{_1},
\end{equation}
with
\begin{equation}
	\tensor[_\eta]{h}{_1} = \frac{1}{8}\zeta\left(\zeta^2 + \bar\zeta^2 \right) \Psi_2 - \frac{1}{4}\zeta\bar \zeta^2\bar\Psi_2 + \frac{1}{2}\rho\rho'\zeta^2(\bar\zeta-\zeta) + \frac{1}{2}\tau\tau'\zeta^2(\bar\zeta+\zeta) \,,
\end{equation}
\begin{equation}
\label{eq:GHPTeukolsky}
	\scO = (\mth - 2 s \rho -\bar\rho)(\mth'-\rho') - (\mdh - 2 s \tau - \bar \tau ')(\mdh '-\tau ')+\frac{1}{2}[(6s-2)-4s^2]\Psi_2 \,.
\end{equation}
In Boyer-Lindquist co-ordinates, on the Kinnersley null tetrad, this takes the form:
\begin{multline}
	\mathcal{O}\Psi = \frac{1}{2\Sigma}\Bigg(\left[\frac{\left(r^2 +a ^2\right)^2}{\Delta}-a^2 \sin^2\theta\right]\partial_t^2\Psi + \frac{4 M a r}{\Delta}\partial_t\partial_\phi \Psi + \left[\frac{a^2}{\Delta}-\frac{1}{\sin^2\theta}\right]\partial_\phi^2\Psi\\
	 -\Delta^{-s}\partial_r\bigg(\Delta^{s+1}\;\partial_r\Psi\bigg)-\frac{1}{\sin\theta}\partial_\theta\bigg(\sin\theta\;\partial_\theta\Psi\bigg) -2 s\left[\frac{a(r-M)}{\Delta}+\frac{i \cos\theta}{\sin^2\theta}\right]\partial_\phi\Psi\\
	 - 2s \left[\frac{M(r^2-a^2)}{\Delta} -\bar\zeta\right]\partial_t\Psi	 + \left(s^2\cot^2\theta-s\right)\Psi\Bigg) \,.
\end{multline}

\section{Solving the Teukolsky equation}\label{App:Teukolsky}
In this appendix we introduce a Green's function approach to solving the sourced Teukolsky equation for all spin weights, and any stress-energy source by using the structure of adjoint GHP derivative operators. This approach simplifies the procedure of deriving the frequency domain source, and is equivalent to older approaches~\cite{German:2024,Drasco:2005kz,Nasipak:2022xjh,Hughes:1999bq,Warburton:2010eq,Warburton:2011hp,Warburton:2014bya,Torres:2022}. In section~\ref{App:Teukolsky} we specialise to case where the stress-energy of the system is that of a point-particle on a bound orbit. Casals and Zimmerman performed a similar calculation in 2018~\cite{Casals:2018eev}, but they restricted themselves to vacuum perturbations to
extremal Kerr black holes. Our starting point is the Teukolsky equation: 
\begin{equation}
	\mathcal{O}\Psi(x) = \mathcal{S}T(x),%
\end{equation}
where $\scO$ is the Teukolsky operator, given in equation~\ref{eq:GHPTeukolsky}, and $\mathcal{S}$ is a differential operator acting on the stress-energy tensor.
As is usual for self-force calculations, the source is modelled as a point particle:
\begin{equation}
	T^{\alpha\beta} = \mu\int u^\alpha u^\beta\frac{\delta^{(4)}(x-x_p(\tau))}{\sqrt{-g}} \dd \tau=  \mu\frac{u^\alpha u^\beta}{u^t\sqrt{-g}}\delta(r-r_p(t))\delta(\theta-\theta_p(t))\delta(\phi-\phi_p(t)),
\end{equation}
where $\mu$ is the mass of the smaller, secondary black hole.
	The solution to the Teukolsky equation~\eqref{eq:teukolskysimplest} can be written in terms of a Green's function:
	\begin{equation}
		\qquad\Psi(x) = \int G_s(x,x')\mathcal{S} T(x')\sqrt{-g(x')}d^4x' = \int  (\mathcal{S}^\dagger G_s(x,x'))_{\mu\nu} \; T^{\mu\nu} \sqrt{-g(x')}d^4x',
	\end{equation}
	where $\mathcal{S}$ is acting on primed integration variables and $G_s$ satisfies 
	\begin{equation}
		\mathcal{O} G_s(x,x') = \delta^{(4)}(x-x') = \frac{1}{\sqrt{-g(x')}}\prod_{i=1}^4\delta(x^i - x'^i),
	\end{equation}
	where $\scO$ is acting on the unprimed co-ordinate. The $s$ label in $G_s$ does not label the functions spin weight, but rather the spin-weight of the Teukolsky equation solved by $G_s$.
	We can reuse the separation ansatz for $G_s$ and decompose the Dirac delta function as:
	\begin{gather}
		G_s(x,x') =  \int \sum_{\ell m} \tensor[_s]{G}{_{\ell m \omega}}(x,x')\dd \omega=\int \sum_{\ell m} \tensor[_{s}]{\psi}{_{\ell m \omega}}(r,x')\tensor[_{s}]{S}{}^{a \omega}_{\ell m}(\theta,\phi)\exp{(-i \omega t)}\dd \omega ,\\ 
		\label{eq:GreensFunctionSource}\delta^{(4)}(x-x')  = -\frac{1}{2\Sigma}\int \sum_{\ell m} \tensor[_{s}]{T}{}^\delta_{\ell m \omega}(r,x')\tensor[_{s}]{S}{}^{a \omega}_{\ell m}(\theta,\phi)\exp{(-i \omega t)}\dd \omega,
	\end{gather}
	$\tensor[_s]{\psi}{_{\ell m}}(r)$ satisfies the sourced radial Teukolsky equation
    \begin{equation}
        \Delta^{-s}\frac{\dd \;\;}{\dd r}\left(\Delta^{s+1}\frac{\dd \;\; }{\dd r}\tensor[_s]{\psi}{_{\ell m \omega}}(r,x')\right) + \left(\frac{K^2- 2 i s(r-M)K}{\Delta}+ 4 i s \omega r - \tensor[_s]{\lambda}{_{\ell m \omega}}\right)\tensor[_s]{\psi}{_{\ell m \omega}}(r,x') = \tensor[_s]{T}{}_{\ell m \omega}^\delta(r,x'),
    \end{equation}
    The solution with physical boundary conditions can be written in terms of homogeneous solutions using the method of variation of parameters as
	\begin{equation}\label{eq:VoP_startingpoint}
		\tensor[_s]{\psi}{_{\ell m \omega}}(r,x') = \tensor[_s]{C}{}^\text{Up}_{\ell m \omega}(r,x')\tensor[_s]{R}{}^\text{Up}_{\ell m \omega}(r) + \tensor[_s]{C}{}^\text{In}_{\ell m \omega}(r,x')\tensor[_s]{R}{}^\text{In}_{\ell m \omega}(r),
	\end{equation}
	where
	\begin{align}
		\label{eq:parameterCoefficients1}
		\tensor[_s]{C}{}^\text{Up}_{\ell m}(r,x') = \int_{r_+}^r \frac{\tensor[_s]{R}{}^\text{In}_{\ell m \omega}(\tilde r) \tensor[_{s}]{T}{}^\delta_{\ell m \omega}(\tilde r,x')}{\Delta(\tilde r)\; \tensor[_s]{W}{_{\ell m \omega}}(\tilde r)}\dd \tilde r,\\
		\label{eq:parameterCoefficients2}
		\tensor[_s]{C}{}^\text{In}_{\ell m}(r,x') = \int_r^\infty \frac{\tensor[_s]{R}{}^\text{Up}_{\ell m \omega}(\tilde r) \tensor[_{s}]{T}{}^\delta_{\ell m \omega}(\tilde r,x')}{\Delta(\tilde r)\; \tensor[_s]{W}{_{\ell m \omega}}(\tilde r)}\dd \tilde r.
	\end{align}
	The Wronskian obeys a useful identity
    \begin{equation}
        \tensor[_s]{W}{_{\ell m \omega}}(r) = \tensor[_s]{R}{}^\text{In}_{\ell m \omega}(r)\partial_r\big[\tensor[_s]{R}{}^\text{Up}_{\ell m \omega}(r)\big]  - \tensor[_s]{R}{}^\text{Up}_{\ell m \omega}(r)\partial_r\big[\tensor[_s]{R}{}^\text{In}_{\ell m \omega}(r)\big]  = \tensor[_s]{\hat W}{_{\ell m \omega}} \Delta^{-(s+1)}
,    \end{equation} 
	where $\tensor[_s]{\hat W}{_{\ell m \omega}}$ is a constant given by:
	\begin{equation}
		\tensor[_s]{\hat W}{_{\ell m \omega}} = 2 i \omega \tensor[_s]{R}{}_{\ell m\omega}^\text{In, Inc},
	\end{equation}
    where $\tensor[_s]{R}{}_{\ell m\omega}^\text{In, Inc}$ is the normalisation of the ingoing piece of the ``In'' homogeneous solution at large $r$. This coefficient is calculated analytically \textit{via} MST methods, or numerically from the homogeneous solutions.
	To obtain $\tensor[_{s}]{T}{}^\delta_{\ell m \omega}(r)$ we invert equation~\eqref{eq:GreensFunctionSource}:
	\begin{equation}
		\label{eq:deltasource}
		\tensor[_{s}]{T}{}^\delta_{\ell m \omega}(r,x') = -\frac{1}{\pi}\delta(r-r')\tensor[_{s}]{\bar S}{}^{a \omega}_{\ell m}(\theta',\phi')e^{i \omega t'}%
	\end{equation}
	The delta function in equation~\eqref{eq:deltasource} simplifies the integrals~\eqref{eq:parameterCoefficients1}, and~\eqref{eq:parameterCoefficients2} to leave us with
	\begin{equation}
		\tensor[_s]{C}{}^\text{Up/In}_{\ell m}(r,x') = \tensor[_s]{c}{}^\text{Up/In}_{\ell m}(x')\begin{cases}
			\Theta(r-r'),&\;\; \text{Up},\\
			\Theta(r'-r),&\;\; \text{In} ,  
			\end{cases}
	\end{equation}
	where:
	\begin{equation}
		\tensor[_s]{c}{}_{\ell m \omega}^\text{Up/In} =  -\frac{\Delta(r')^{s}}{\pi \tensor[_s]{\hat W}{_{\ell m \omega}}}\tensor[_s]{R}{}^\text{In/Up}_{\ell m \omega}(r')\tensor[_{s}]{\bar S}{}^{a \omega}_{lm}(\theta',\phi')e^{i \omega t'}.
	\end{equation}
	We can then update equation~\eqref{eq:VoP_startingpoint} to see that 
	\begin{equation}
		\tensor[_s]{\psi}{_{\ell m \omega}}(r,x') = \tensor[_s]{c}{}^\text{Up}_{\ell m \omega}(x')\Theta(r-r')\tensor[_s]{R}{}^\text{Up}_{\ell m \omega}(r) + \tensor[_s]{c}{}^\text{In}_{\ell m \omega}(x')\theta(r'-r)\tensor[_s]{R}{}^\text{In}_{\ell m \omega}(r).
	\end{equation}
	Putting that expression together with the angular and time behaviour, we get the modes of the Green's function:
	\begin{multline}
		\tensor[_s]{G}{_{\ell m \omega}}(x,x') =-\frac{\Delta(r')^{s}}{\pi \tensor[_s]{\hat W}{_{\ell m \omega}}}e^{- i \omega (t-t')}\tensor[_{s}]{\bar S}{}^{a \omega}_{lm}(\theta',\phi')\tensor[_{s}]{S}{}^{a \omega}_{lm}(\theta,\phi)\\
		\times\left[\tensor[_s]{R}{}^\text{In}_{\ell m \omega}(r')\tensor[_s]{R}{}^\text{Up}_{\ell m \omega}(r)\Theta(r-r') + \tensor[_s]{R}{}^\text{Up}_{\ell m \omega}(r')\tensor[_s]{R}{}^\text{In}_{\ell m \omega}(r)\Theta(r'-r)\right],       
	\end{multline}
	For compactness, we group the functions of $x$ and $x'$, and introduce the notation:
	\begin{equation}
		\tensor[_s]{G}{_{\ell m \omega}}(x,x') = -\frac{1}{\pi \tensor[_s]{\hat W}{_{\ell m \omega}}}\left[\tensor[_s]{f}{}^\text{Up}_{\ell m \omega}(x')\tensor[_s]{g}{}^\text{Up}_{\ell m \omega}(x)\Theta(r-r')+\tensor[_s]{f}{}^\text{In}_{\ell m \omega}(x')\tensor[_s]{g}{}^\text{In}_{\ell m \omega}(x)\Theta(r'-r)\right]
	\end{equation}
	where%
	\begin{align}
		\tensor[_s]{g}{}^\text{Up/In}_{\ell m \omega}(x) = &\tensor[_s]{R}{}^\text{Up/In}_{\ell m \omega}(r)\tensor[_{s}]{S}{}^{a \omega}_{lm}(\theta)e^{i m \phi}e^{- i \omega t},\\
		\tensor[_s]{f}{}^\text{Up/In}_{\ell m \omega}(x') = &\Delta(r')^s\tensor[_s]{R}{}^\text{In/Up}_{\ell m \omega}(r')\tensor[_{s}]{S}{}^{a \omega}_{lm}(\theta')e^{-i m \phi'}e^{i \omega t'},
	\end{align}
	where we note that the Up/In label flips to In/Up on the right hand side of the second equation, by definition. Then we can decompose a solution to Eq~\ref{eq:teukolskysimplest} into harmonic modes in the frequency domain:
	\begin{equation}
		\Psi(x) = \int\sum_{lm}\tensor[_s]{\Psi}{_{\ell m \omega}}(x)\dd\omega,
	\end{equation}
	Each mode of which is computed from a mode of the Green's function, and for point particle sources, as defined above, we can write:
	\begin{equation}
		\label{eq:TeukolskyMode}
		\begin{split}
			\tensor[_s]{\Psi}{_{\ell m \omega}}(x) &=\int \tensor[_s]{G}{_{\ell m \omega}}(x,x')\mathcal{S}T(x')\sqrt{-g(x')}\dd ^4x'\\
			&=  \int \left[\mathcal{S}^\dagger \tensor[_s]{G}{_{\ell m \omega}}(x,x')\right]_{\mu\nu} T^{\mu\nu}(x')\sqrt{-g(x')}\dd ^4x'\\
			&=  \int \left[\left[\mathcal{S}^\dagger \tensor[_s]{G}{_{\ell m \omega}}(x,x')\right]_{\mu\nu}\frac{u^\mu u^\nu}{u^t}\right]_{x'^i = x^i_p(t')}\dd t'\\
			&=  -\frac{\tensor[_s]{g}{}^\text{BC}_{\ell m \omega}(x)}{\pi \tensor[_s]{\hat W}{_{\ell m \omega}}}\displaystyle\int \mathcal{S}^\dagger \left[\tensor[_s]{f}{}^\text{BC}_{\ell m \omega}(x')\right]_{\mu\nu}\bigg|_{x'^i = x^i_p(t)} \frac{u_p^\mu(t') u_p^\nu(t')}{u_p^t(t')}\dd t',\\
			&=  -\frac{\tensor[_s]{g}{}^\text{BC}_{\ell m \omega}(x)}{\pi \tensor[_s]{\hat W}{_{\ell m \omega}}}\displaystyle\int \mathcal{S}^\dagger \left[\tensor[_s]{f}{}^\text{BC}_{\ell m \omega}(x')\right]_{\mu\nu}^0\bigg|_{x'^i = x^i_p(t)} \frac{u_p^\mu(t')u_p^\nu(t')}{u_p^t(t')}e^{-i\left[m \phi_p(t') - \omega t'\right]}\dd t',
		\end{split}	
	\end{equation}
	where $\text{BC} = \text{Up}$ for $r>r_\text{max}$, and $\text{BC} = \text{In}$ for $r<r_\text{min}$.
	I am using the superscript $0$ to indicate that I'm factoring out the exponential part after acting with the derivative operator, e.g.
	\begin{equation}
		\mathcal{S}^\dagger\left[\tensor[_s]{P}{_{\ell m \omega}}(x)\right] =\mathcal{S}^\dagger\left[\tensor[_s]{P}{}_{\ell m \omega}(x)\right]^0 e^{i\chi}.
	\end{equation}
	To carry on this evaluation we must include information about the orbit of our point particle, which enters \textit{via} $x_p$ and $u_p$.%
	
	Taking the last line of equation~\eqref{eq:TeukolskyMode}, and absorbing everything but the complex exponential into $\tensor[_s]{I}{}_{\ell m\omega}^\text{BC}$:
	\begin{multline}
		\tensor[_s]{\Psi}{}_{\ell m \omega}^\text{BC}(x) =-\frac{\tensor[_s]{g}{}^\text{BC}_{\ell m \omega}(x)}{\pi \tensor[_s]{\hat W}{_{\ell m \omega}}}\displaystyle\int_{-\infty}^\infty \mathcal{S}^\dagger \left[\tensor[_s]{f}{}^\text{BC}_{\ell m \omega}(x')\right]_{\mu\nu}^0\bigg|_{x'^i = x^i_p(t')} \frac{u_p^\mu(t') u_p^\nu(t')}{u_p^t(t')}e^{-i\left[m \phi_p(t') - \omega t'\right]}\dd t'\\%
		=-\frac{\tensor[_s]{g}{}^\text{BC}_{\ell m \omega}(x)}{\pi \tensor[_s]{\hat W}{_{\ell m \omega}}}\displaystyle\int_{-\infty}^\infty \mathcal{S}^\dagger \left[\tensor[_s]{f}{}^\text{BC}_{\ell m \omega}(x')\right]_{\mu\nu}^0\bigg|_{x'^i = x^i_p(\lambda)} u_p^\mu(\lambda) u_p^\nu(\lambda) \Sigma_p(\lambda)e^{-i\left[m \phi_p(\lambda) - \omega t_p(\lambda)\right]}\dd \lambda\\
		= -\frac{\tensor[_s]{g}{}^\text{BC}_{\ell m \omega}(x)}{\pi \tensor[_s]{\hat W}{_{\ell m \omega}}}\int_{-\infty}^{\infty} \tensor[_s]{I}{}_{\ell m\omega}^\text{BC}[r_p(\lambda),\theta_p(\lambda)]\Sigma_p(\lambda)e^{-i\left[m \phi_p(\lambda) - \omega t_p(\lambda)\right]} \dd \lambda
	\end{multline}
	where the Mino time, $\lambda$ is related to the particles proper time by $\dd \lambda = \Sigma^{-1}_p \dd \tau$. This infinite integral is numerically intractable. Instead, we can take advantage of the periodicity of the integrand.
	From equation~\eqref{Eqn:tphiDeltas} we have\footnote{By default the \texttt{Black Hole Perturbation Toolkit} parameterizes orbits so that $\phi_0 =0= t_0$.}:
	\begin{gather}
		t_p(\lambda) = t_0 + \Upsilon_t \lambda + \Delta t^{(r)}(r_p(\lambda)) + \Delta t^{(\theta)}(\theta_p(\lambda)),\\
		\phi_p(\lambda) =\phi_0 + \Upsilon_\phi \lambda + \Delta \phi^{(r)}(r_p(\lambda)) + \Delta \phi^{(\theta)}(\theta_p(\lambda)), 
	\end{gather}
	Using this in our integral from above lets us write
	\begin{align*}
		&\int_{-\infty}^{\infty} \tensor[_s]{I}{}_{\ell m\omega}^\text{BC}[r_p(\lambda),\theta_p(\lambda)]\Sigma_p(\lambda)e^{-i m \phi_p(\lambda)}e^{i \omega t_p(\lambda)} \dd \lambda\\
		=&e^{- i m \phi_0}e^{i \omega t_0}\int_{-\infty}^{\infty} \tensor[_s]{I}{}_{\ell m\omega}^\text{BC}[r_p(\lambda),\theta_p(\lambda)]\Sigma_p(\lambda)e^{i (\omega \Delta t^{(r)}- m \Delta \phi^{(r)})}e^{i (\omega \Delta t^{(\theta)}- m \Delta \phi^{(\theta)})} e^{-i m \Upsilon_\phi \lambda}e^{i \omega \Upsilon_t\lambda} \dd \lambda
	\end{align*}
	Then define
	\begin{equation}
		\tensor[_s]{J}{}_{\ell m\omega}^\text{BC}[r_p(\lambda),\theta_p(\lambda)] = \tensor[_s]{I}{}_{\ell m\omega}^\text{BC}[r_p(\lambda),\theta_p(\lambda)]\Sigma_p(\lambda)e^{i (\omega \Delta t^{(r)}- m \Delta \phi^{(r)})}e^{i (\omega \Delta t^{(\theta)}- m \Delta \phi^{(\theta)})}
	\end{equation}
	The fact that Mino-time-dependence enters this expression only via the periodic $r_p(\lambda)$ and $\theta_p(\lambda)$ means 
	that this expression is \textit{biperiodic}, oscillating with independent frequencies $\Upsilon_r$ 
	and $\Upsilon_\theta$. This allows us to write $\tensor[_s]{J}{}_{\ell m\omega}^\text{BC}$ as a Fourier series, with coefficients given below:
	\begin{gather}
		\tensor[_s]{J}{}_{\ell m\omega}^\text{BC} = \sum_{nk}\tensor[_s]{J}{}_{\ell mnk}^\text{BC}e^{-i (n\Upsilon_r + k \Upsilon_\theta)\lambda},\\		
		\tensor[_s]{J}{}_{\ell m nk}^\text{BC} = \frac{1}{\Lambda_r\Lambda_\theta}\int_0^{\Lambda_r}\dd \lambda_r\int_0^{\Lambda_\theta}\dd\lambda_\theta \tensor[_s]{J}{}_{\ell m\omega}^\text{BC}[r_p(\lambda_r),\Theta_p(\lambda_\theta)]e^{i (n \Upsilon_r \lambda_r+ k\Upsilon_\theta\lambda_\theta)}.
	\end{gather}
	So
	\begin{align*}
		&e^{- i m \phi_0}e^{i \omega t_0}\int_{-\infty}^{\infty} \tensor[_s]{I}{}_{\ell m\omega}^\text{BC}[r_p(\lambda),\theta_p(\lambda)]\Sigma_p(\lambda)e^{i (\omega \Delta t^{(r)}- m \Delta \phi^{(r)})}e^{i (\omega \Delta t^{(\theta)}- m \Delta \phi^{(\theta)})} e^{-i m \Upsilon_\phi \lambda}e^{i \omega \Upsilon_t\lambda} \dd \lambda\\
		&=e^{- i m \phi_0}e^{i \omega t_0}\int_{-\infty}^{\infty} \sum_{nk}\tensor[_s]{J}{}_{\ell mnk}^\text{BC}e^{-i (n\Upsilon_r + k \Upsilon_\theta)\lambda} e^{-i m \Upsilon_\phi \lambda}e^{i \omega \Upsilon_t\lambda} \dd \lambda\\
		&=\frac{2\pi e^{- i (m \phi_0 - \omega t_0)}}{\Upsilon_t}\sum_{nk}\tensor[_s]{J}{}_{\ell mnk}^\text{BC}\delta(\omega - m \Omega_\phi-n\Omega_r - k \Omega_\theta ) 
	\end{align*}
	where I've once more used $\Omega_x = \Upsilon_x/\Upsilon_t$.
	\begin{align*}
		\Psi(x) &= \int\sum_{\ell m}\tensor[_s]{\Psi}{_{\ell m\omega}}(x)\dd\omega\\
		&= \int\sum_{\ell m} \left[-\frac{\tensor[_s]{g}{}^\text{BC}_{\ell m\omega}(x)}{\pi \tensor[_s]{\hat W}{_{\ell m \omega}}}\frac{2\pi e^{- i (m \phi_0 - \omega t_0)}}{\Upsilon_t}\sum_{nk}\tensor[_s]{J}{}_{\ell mnk}^\text{BC}\delta(\omega - m \Omega_\phi - n \Omega_r - k\Omega_\theta)\right]\dd\omega\\
		&= \sum_{\ell mnk} \left[-\frac{2}{\Upsilon_t}\frac{e^{-i(m \phi_0- \omega_{mnk}t_0)}}{\tensor[_s]{\hat W}{_{\ell m nk}}}\tensor[_s]{J}{}_{\ell mnk}^\text{BC}\right]\tensor[_s]{g}{}^\text{BC}_{\ell mnk}(x),
	\end{align*}
	where we have adopted the notation $X_{\ell mnk} = X_{\ell m\omega_{mnk}}$, and we can once again define a weighting coefficient of the form
	\begin{equation}\label{eq:Z_def}
		\tensor[_s]{Z}{}_{\ell mnk}^\text{BC} = \left[-\frac{2}{\Upsilon_t}\frac{e^{-i(m \phi_0- \omega_{mnk}t_0)}}{\tensor[_s]{\hat W}{_{\ell m nk}}}\tensor[_s]{J}{}_{\ell mnk}^\text{BC}\right].
	\end{equation}
	All this means that the problem can be condensed to calculating $\tensor[_s]{J}{}_{\ell mnk}^\text{Up/In}$, which we will expand here
	\begin{align}\label{eq:Z_int}
		\tensor[_s]{J}{}_{\ell mnk}^\text{BC} &= \frac{1}{\Lambda_r\Lambda_\theta}\int_0^{\Lambda_r}\dd \lambda_r\int_0^{\Lambda_\theta}\dd\lambda_\theta \;\tensor[_s]{J}{}_{\ell m\omega}^\text{BC}[r_p(\lambda_r),\theta_p(\lambda_\theta)]e^{i \chi_n^{(r)}(\lambda_r)}e^{i \chi_k^{(\theta)}(\lambda_\theta)}\nonumber\\
		& = -\frac{1}{\Lambda_r\Lambda_\theta}\int_0^{\Lambda_r}\dd \lambda_r\int_0^{\Lambda_\theta}\dd\lambda_\theta \;\Sigma'\mathcal{S}^\dagger \left[\tensor[_s]{f}{}^\text{BC}_{\ell m\omega}(x')\right]_{\mu\nu}\bigg|^{t'=0=\phi'}_{r'=r_p(\lambda_r),\theta' = \theta_p(\lambda_\theta)}u^\mu u^\nu e^{i \chi_n^{(r)}(\lambda_r)}e^{i \chi_k^{(\theta)}(\lambda_\theta)}
	\end{align}
	where $\chi_n^{(r)}(\lambda_r) = n\Upsilon_r\lambda_r + \omega \Delta t^{(r)}(\lambda_r)- m \Delta \phi^{(r)}(\lambda_r)$, and $\chi_k^{(\theta)}(\lambda_\theta) = k\Upsilon_\theta\lambda_\theta +\omega \Delta t^{(r)}(\lambda_\theta)- m \Delta \phi^{(r)}(\lambda_\theta)$. This integration is implemented for the Weyl scalars, Maxwell scalars, and scalar field perturbations in Kerr spacetime in the \texttt{BHPToolkit}. We extend it to deal with the gauge fields $\phi_0$, $\phi_2$ and $\chi$ in this work. The integration is performed using the \texttt{NIntegrate} function with the built-in \texttt{Trapezoidal} method, and \texttt{SymbolicProcessing} set to zero.

\section{Radial jumps}\label{app:jumps}
Below are the expected jumps in the radial derivatives of the metric components across $r = r_p(t)$, which were derived by considering the principal parts of the Lorenz-gauge field equations (i.e.~equations~\eqref{eq:LEE} with $Z_\sigma = 0$). Here recall the definition of $P(t)$ in \eqref{eq:P_def}, and that $u_{l_+}$ denote the contraction of the world-line (geodesic) tangent vector with the (unnormalised) legs of the null tetrad. 
\begin{subequations}
    \begin{equation}
        [\partial_r h_{(1)}^{lm}] = P(t)(u_{l_+})^2 \bar{Y}_{l m}(\theta_p,\phi_p),
    \end{equation}
    \begin{equation}
        [\partial_r h_{(2)}^{lm}] = P(t)(u_{l_-})^2\;\bar{Y}_{lm}(\theta_p,\phi_p),
    \end{equation}
    \begin{equation}
        [\partial_r h_{(3)}^{lm}] = P(t)(u_{m_+})^2\;{}_2\bar{Y}_{lm}(\theta_p,\phi_p),
    \end{equation}
    \begin{equation}
        [\partial_r h_{(4)}^{lm}] = P(t)(u_{m_-})^2\;{}_{-2}\bar{Y}_{lm}(\theta_p,\phi_p),
    \end{equation}
    \begin{equation}
        [\partial_r h_{(5)}^{lm}] = \bar\zeta P(t)(u_{l_+}u_{m_+})\;{}_1\bar{Y}_{lm}(\theta_p,\phi_p),
    \end{equation}
    \begin{equation}
        [\partial_r h_{(6)}^{lm}] = \zeta P(t)(u_{l_+}u_{m_-})\;{}_{-1}\bar{Y}_{lm}(\theta_p,\phi_p),
    \end{equation}
    \begin{equation}
        [\partial_r h_{(7)}^{lm}] = \zeta P(t)(u_{l_-}u_{m_+})\;{}_1\bar{Y}_{lm}(\theta_p,\phi_p),
    \end{equation}
    \begin{equation}
        [\partial_r h_{(8)}^{lm}] = \bar\zeta P(t)(u_{l_-}u_{m_-})\;{}_{-1}\bar{Y}_{lm}(\theta_p,\phi_p),
    \end{equation}
    \begin{equation}
        [\partial_r h_{(9)}^{lm}] = -\Sigma P(t)(u_{m_+}u_{m_-})\; \bar{Y}_{lm}(\theta_p,\phi_p),
    \end{equation}
    \begin{equation}
        [\partial_r h_{(10)}^{lm}] = -\frac{1}{\Sigma} P(t)\left(\Delta u_{l_+}u_{l_-} + u_{m_+}u_{m_-}\right)\; \bar{Y}_{lm}(\theta_p,\phi_p),
    \end{equation}
\end{subequations}

\section{Completion details}\label{app:completion-details}

In reference~\cite{Dolan:2023enf}, the Lorenz-gauge completion pieces were specified in Table 3, and fields $y$ and $z$ were introduced in the construction of these completion pieces. These fields satisfy
\begin{equation}\label{eq:box_yz}
    \square y = \frac{2}{r_+-r_-}\ln\left(\frac{r-r_+}{r-r_-}\right),\qquad \square z = \frac{2M a r \cos^2\theta}{\Sigma}.
\end{equation}
Unfortunately, Equation~(178a) in that paper (for the separated form of the $y$ equation) had two typos: $z$ was written in place of $y$, and a logarithm in the source term was omitted. Separately, in that same work, the analytical expression for $z$ was stated in full, but the expression for $y$ was omitted due to space constraints. In this appendix, we correct the typos, in equation~\eqref{eq:partial_yz}, and we present an analytical solution for $y$ in full, in equation~\eqref{eq:yz-solutions}.

Since we are interested in the static, axisymmetric case, we can apply separation of variables to $y$ and $z$ and write them as
\begin{equation}
    y(r,\theta) = y_0(r) + y_2(r)P_2(\cos\theta), \qquad z(r,\theta) = z_0(r) + z_2(r)P_2(\cos\theta),
\end{equation}
where $P_2$ is the Legendre polynomial of degree two.
Their equations then become
\begin{subequations}\label{eq:partial_yz}
    \begin{align}\label{eq:TypoI}
        \left[\partial_r\Delta \partial_r -\ell (\ell+1)\right]y_{\ell}(r) &= \frac{2}{r_+-r_-}\ln\left(\frac{r-r_+}{r-r_-}\right)\scY_\ell(r) \\
        \left[\partial_r\Delta \partial_r -\ell (\ell+1)\right]z_{\ell}(r) &= \frac{2aMr}{3}\scZ_\ell(r),
    \end{align}
\end{subequations}
where we have used the fact that $\Sigma = r^2 + \frac{a^2}{3}\left[1 + 2P_2(\cos\theta)\right]$. The sources $\scY_\ell(r)$ and $\scZ_\ell(r)$ have only two non-zero modes:
\begin{equation}
    \scY_0(r) = r^2 +\frac{a^2}{3}, \qquad \scY_2(r) = \frac{2a^2}{3},\qquad  \scZ_0(r) = 1, \qquad \scZ_2(r) = 2.
\end{equation}
Equations \eqref{eq:partial_yz} have analytical solutions
\begin{subequations}\label{eq:yz-solutions}
    \begin{align}
        y_0(r) &= \frac{8M^2}{3(r_+-r_-)}\left[\ln\!\left(\frac{r-r_+}{r_+-r_-}\right)\ln\!\left(\frac{r-r_-}{r_+-r_-}\right)+ 2\,\mathrm{Li}_2\!\left(\frac{r_+-r}{r_+-r_-}\right)\right] \nonumber \\ & \phantom{=}
        + \frac{2M}{r_+-r_-}\left[(r-r_+)\ln\!\left(\frac{r-r_+}{r_+-r_-}\right) - (r+r_+-2r_-)\ln\!\left(\frac{r-r_-}{r_+-r_-}\right)\right] \nonumber \\ & \phantom{=}
        + \frac{(r-r_+)(r-r_-)}{3(r_+-r_-)}\ln\!\left(\frac{r-r_+}{r-r_-}\right)- \frac{2}{3}(r-r_+),
\\
        y_2(r) &= \frac{4a^2}{3(r_+-r_-)^2}\left[\frac{\Delta}{r_+-r_-}\ln\!\left(\frac{r-r_+}{r-r_-}\right) + r - M\right],
\\
        z_0(r) &= \frac{aM}{3}\left[r-r_+ + 2M\ln\left(\frac{r-r_-}{r_+-r_-}\right)\right],
\\
        z_2(r) &= -\frac{aM}{3}\frac{(r-r_+)\left[(r_--5r_+)r+r_+(r_++3r_-)\right]}{(r_+-r_-)^2}.
    \end{align}
\end{subequations}
These solutions are unique up to the addition of homogeneous solutions to the scalar field equation. Such homogeneous solutions may be absorbed into other completion pieces (specifically, into the $C$ solution). %

In reference~\cite{Dolan:2023enf}, an expression for $y$ was not given explicitly. In fact, the $y_0(r)$ solution used in the implementation in reference~\cite{Dolan:2023enf} differs from the $y_0(r)$ stated above, but the difference is merely the addition of a homogeneous solution. The solution for $y_0(r)$ given above leads to the value of $c^\text{In}_C$ stated in our equation~\eqref{eq:regularity}. This is different to (and slightly simpler than) the $c^\text{In}_C$ coefficient stated in equation~(185) of reference~\cite{Dolan:2023enf}, though we emphasize that each is correct when used alongside its corresponding $y$.

\section{Procedure for numerically calculating $\kappa$}\label{app:kappa_procedure}
To construct the full $\kappa$ field, we need to
\begin{itemize}
    \item Construct the homogeneous solutions to the fourth order equation.
    \item Calculate the constant terms needed throughout: $\hat{W}_{\ell m \omega}$, $\scC^{(0)}$, $\gamma_{j;\ell m}^{a\omega}$.
    \item Calculate and store the mode amplitudes, $Z^{(h),(0)\pm}_{\ell m \omega}$, while storing the partial integrals $I^{(i)}_{j/\ell m \omega}$.
    \item Reconstruct the full field according to equations~\eqref{eq:final_kappa}, \eqref{eq:kappa_diag}, \eqref{eq:kappa_off_diag}.
\end{itemize}

We can construct series expansion solutions to equations~\eqref{eq:HomoEquation},~\eqref{eq:sourcedEquation} near infinity and the horizon. We enforce the correct behaviour in those limits, that is, that the ``$+$'' fields have only outgoing behaviour at large-$r$, and the ``$-$'' fields have only ingoing behaviour at the horizon:
\begin{gather}
\label{eq:h_expansions}
    h^+_{\ell m \omega} = \frac{e^{i \omega r_*}}{r}\sum_{n=0} c^{(h)}_n r^{-n},\qquad
    h^-_{\ell m \omega} = e^{-i k r_*}\sum_{n=0} d^{(h)}_n (r-r_+)^{n},\\
    \label{eq:kappa_expansions}
    \kappa^{(0)+}_{\ell m \omega} = e^{i \omega r_*}\sum_{n=0} c^{(0)}_n r^{-n},\qquad
    \kappa^{(0)-}_{\ell m \omega} = (r-r_+)e^{-i k r_*}\sum_{n=0} d^{(0)}_n (r-r_+)^{n}
\end{gather}
where $k=\omega - m \Omega_+$, $c^{(\cdot)}_n$ and $d^{(\cdot)}_n$ are expansion coefficients that depend on primary spin, frequency and eigenvalues, and we define the tortoise co-ordinate, $r_*$ to be
\begin{equation}
    r_* = r + \frac{1}{2\kappa_+}\log\left(\frac{r-r_+}{2M}\right)+\frac{1}{2\kappa_-}\log\left(\frac{r-r_-}{2M}\right),
\end{equation}
so that $\dd r_*/\dd r = (r^2+a^2)/\Delta$. In the expressions above $\kappa_\pm$ is the surface gravity of the outer/inner horizon:
\begin{equation}
    \kappa_{\pm} = \frac{r_\pm - r_\mp}{2(r^2_\pm+a^2)} .
\end{equation} 
The coefficients, $c^{(\cdot)}_n$ and $d^{(\cdot)}_n$, are determined by the recursion relations which are derived by requiring that equations~\eqref{eq:h_expansions},~\eqref{eq:kappa_expansions} satisfy the governing equations~\eqref{eq:HomoEquation},~\eqref{eq:sourcedEquation}. Here we give the recursion relations used to generate the coefficients of the asymptotic expansions of
$h^\pm_{\ell m\omega}$ and $\kappa^{(0)\pm}_{\ell m\omega}$. The leading terms were given in reference~\cite{Dolan:2023enf}, where they were found by algebraically solving the field equations for the coefficients of truncated series expansions. For high $\ell$-modes and high precision calculations we must go to high order in the expansion, which requires a more efficient approach.
Throughout,
\begin{equation}
    p_* = \sqrt{M^2-a^2}, \qquad
    \Omega_+ = \frac{a}{2Mr_+}, \qquad
    k = \omega - m\Omega_+ , \qquad
    \gamma = \gamma^{a\omega}_{\ell;\ell m},
\end{equation}
and all coefficients with negative index vanish.

\subsection{Expansions at large $r$}
The coefficients $c^{(h)}_n$ and $c^{(0)}_n$ satisfy the same recursion
relation, up to a shift of index and a source term. Defining
\begin{equation}
    \nu \equiv
    \begin{cases}
        n+1, & X = h,\\
        n,   & X = 0,
    \end{cases}
\end{equation}
we have
\begin{multline}\label{eq:coeffRecursion}
    2i\omega(\nu-1)\, c^{(X)}_n
    = A_\nu\, c^{(X)}_{n-1} + B_\nu\, c^{(X)}_{n-2} + C_\nu\, c^{(X)}_{n-3}
      + D_\nu\, c^{(X)}_{n-4} + E_\nu\, c^{(X)}_{n-5} - T^{(X)}_n ,
\end{multline}
with
\begin{align}
    A_\nu &= (\nu-2)(\nu-1+4iM\omega) - \lambda - 2am\omega, \\
    B_\nu &= 2M\lambda - 2(2\nu-5)\bigl[M(\nu-2) + ia^2\omega\bigr], \\
    C_\nu &= 2(\nu-3)\bigl[(2M^2+a^2)(\nu-3) + 2iMa^2\omega\bigr]
        + a^2\bigl(m^2 - \lambda - 2am\omega\bigr), \\
    D_\nu &= -2a^2(\nu-4)\bigl[M(2\nu-7) + ia^2\omega\bigr], \\
    E_\nu &= a^4(\nu-4)(\nu-5),
\end{align}
and source terms
\begin{align}
    T^{(h)}_n &= 0, \\
    T^{(0)}_n &= c^{(h)}_n - 2M c^{(h)}_{n-1} + a^2(1+\gamma)\, c^{(h)}_{n-2}
        - 2Ma^2\gamma\, c^{(h)}_{n-3} + a^4\gamma\, c^{(h)}_{n-4}.
\end{align}
For $h$ the recursion is seeded by $c^{(h)}_0 = 1$ and holds for $n\geq1$.
For $\kappa^{(0)}$ it gives $c^{(0)}_0 = 1/(2i\omega)$ at $n=0$, while at
$n=1$ both sides vanish identically, so $c^{(0)}_1$ is unconstrained; we set
$c^{(0)}_1 = 0$, which fixes the freedom to add a multiple of $h^+$. The
recursion then determines $c^{(0)}_n$ for $n\geq2$.

\subsection{Expansions at the horizon}

Similarly, $d^{(h)}_n$ and $d^{(0)}_n$ satisfy a common recursion relation.
Defining
\begin{equation}
    \nu \equiv
    \begin{cases}
        n,   & X = h,\\
        n+1, & X = 0,
    \end{cases}
\end{equation}
we have
\begin{multline}\label{eq:coeffRecursionHorizon}
    4p_*\,\nu\,\bigl(p_*\nu - 2iMr_+k\bigr)\, d^{(X)}_n
    = S^{(X)}_n - \mathfrak{A}_\nu\, d^{(X)}_{n-1} - \mathfrak{B}_\nu\, d^{(X)}_{n-2}
      - \mathfrak{C}_\nu\, d^{(X)}_{n-3} - \bigl(\omega^2-k^2\bigr)\, d^{(X)}_{n-4},
\end{multline}
with
\begin{align}
    \mathfrak{A}_\nu &= 2p_*(\nu-1)(2\nu-1) - 4ikr_+(M+2p_*)(\nu-1)
        - 2p_*(\lambda+2ikr_+) + 8Mr_+^2k(\omega-k), \\
    \mathfrak{B}_\nu &= (\nu-1)(\nu-2) - 4ik(r_++p_*)(\nu-2) - \lambda - 2ik(r_++2p_*)
        \nonumber\\
      &\quad + 4r_+(\omega-k)\bigl[Mk + r_+(\omega+k)\bigr], \\
    \mathfrak{C}_\nu &= -2ik(\nu-2) + 4r_+\bigl(\omega^2-k^2\bigr),
\end{align}
and source terms
\begin{align}
    S^{(h)}_n &= 0, \\
    S^{(0)}_n &= 2p_*\bigl(r_+^2+a^2\gamma\bigr)\, d^{(h)}_n
        + \bigl(r_+^2 + a^2\gamma + 4p_*r_+\bigr)\, d^{(h)}_{n-1}
        + 2(r_++p_*)\, d^{(h)}_{n-2} + d^{(h)}_{n-3}.
\end{align}
For $h$ the recursion is seeded by $d^{(h)}_0=1$ and holds for $n\geq1$.
For $\kappa^{(0)}$ it holds for all $n\geq0$, giving
\begin{equation}
    d^{(0)}_0 = \frac{r_+^2+a^2\gamma}{2\bigl(p_*-2iMr_+k\bigr)} .
\end{equation}
\subsection{Numerically integrating the homogeneous solutions}
We use these series as boundary conditions when we solve equation~\eqref{eq:HomoEquation}, and equations~\eqref{eq:sourcedEquation}. We choose to solve these as a coupled system of equations, which ensures that $h^\pm$ is always sampled densely enough to accurately source $\kappa^{(0)\pm}$. The upper series are only valid asymptotically, and so depending the parameters of the system, and on the desired precision of the final results, we may need to adjust the location of the upper boundary. As a first pass, we apply the boundary condition at $r_{\rm BC} = (l+1/2)/|\omega|$, and calculate the sums until the sum either converges to the required precision, or begins to diverge. If the sum starts to diverge, we increase $r_{BC}$ by $10\%$ and begin the summation again. We do this as many times as required.
The horizon side series is convergent for $\delta = |r-r_+| < r_+ - r_-$, so we take $\delta_{\rm BC} = (r_+-r_-)/8$ as our boundary position.
    
To remove oscillations in the ``Up'' solutions at large-$r$ and in the ``In'' solutions at small $\delta$, we can rescale the homogeneous solutions like
\begin{align}
	\label{eq:hyperboloidalCoords}
	\tilde{h}_{\ell m\omega}^\pm = r e^{\mp i\omega\rstar - i m \phi_\text{reg}}h_{\ell m\omega}^{\pm},\\
    \tilde{\kappa}_{\ell m\omega}^\pm = e^{\mp i\omega\rstar - i m \phi_\text{reg}}\kappa_{\ell m\omega}^{\pm},
\end{align}
where
\begin{equation}
	\phi_\text{reg}(r) = \frac{a}{r_+-r_-}\ln\left(\frac{r-r_+}{r-r_-}\right).
\end{equation}

The rescaled equations are then solved from $r_{\rm BC}$ to $r_{\rm min}$ and $\delta_{\rm BC}$ to $r_{\rm max}$ , so that each solution covers the whole libration region of the particle. This is done using \texttt{Mathematica}'s \texttt{NDSolve} function, with \texttt{InterpolationOrder}$\rightarrow$\texttt{All}, and \texttt{StiffnessSwitching} with it's automatic submethods. The first setting tells \texttt{NDSolve} to keep higher order data from the numerical integration to improve the quality of the interpolating function~\cite{InterpolationOrder}, and the second applies stiff ODE solvers where necessary, usually near the horizon for near maximal $a$. With the \texttt{Automatic} setting of the \texttt{StiffnessSwitching} method \texttt{NDSolve} defaults to a ``ExplicitModifiedMidpoint'' method over non-stiff domains, and to the ``LinearlyImplicitEuler'' method over stiff domains~\cite{StiffnessSwitching}.
The homogeneous parts can then be integrated to get the mode amplitudes for $\hL$ and $\kappa$. We store the individual components of the $Z^{(h)}$ amplitudes, so that they can be used in the off-diagonal terms in $\kappa$.

We calculate $\gamma_{j;\ell m}^{a\omega}$ in batches, following the approach of reference~\cite{Dolan:2023enf}, by expanding spheroidal harmonics on a spherical harmonic basis~\cite{Hughes:1999bq}
\begin{equation}\label{eq:spherical expansion}
    S_{\ell m}^{a\omega}(\theta,\phi) = \sum_{i=|m|}b_{\ell m i}^{a\omega} Y_{im}(\theta, \phi).
\end{equation}
Equation~\eqref{eq:gamma_coupling} then becomes
\begin{equation}
    \gamma_{j ;\ell m}^{a\omega} = \sum_{i',i''}\bar{b}_{\ell m i'}^{a\omega}b_{j m i''}^{a\omega}\mathfrak{C}_{i'i''m},
\end{equation}
where we perform the integral over the 2-sphere analytically
\begin{equation}
    \mathfrak{C}_{i'i''m}=\oint \bar{Y}_{i' m}(\theta,\phi) \cos^2\theta Y_{i'' m}(\theta,\phi)\dd \Omega = \frac{1}{3}\delta_{i'i''} + \frac{2}{3}\sqrt{\frac{2i'' +1}{2 i'+1}}C(i''m,20;i'm)C(i''0,20;i'0),
\end{equation}
where $C$ is the Clebsch-Gordon coefficient in \texttt{Mathematica}'s convention. The $b$-coefficients are calculated using the \texttt{SpinWeightedSpheroidalHarmonics} package of the \texttt{Black Hole Perturbation Toolkit}. Finally, with these coefficients, the mode amplitudes and the homogeneous solutions, we have everything needed to numerically compute equations~\eqref{eq:final_kappa}, \eqref{eq:kappa_diag}, \eqref{eq:kappa_off_diag}.

\bibliography{refs}
\end{document}